\documentclass[10pt, aps,superscriptaddress, onecolumn,prd, showpacs,preprintnumbers,nofootinbib, amsmath,amssymb,
aps, superscriptaddress]{revtex4-1}

\usepackage{graphicx}
\usepackage{amsmath,amssymb}
\usepackage{amsfonts}
\usepackage{xspace} 
\usepackage[usenames]{color}
\usepackage{dcolumn}
\usepackage{bm}
\usepackage{mathrsfs}
\usepackage{multirow}
\usepackage{xcolor}
\definecolor{tocburgundy}{RGB}{128,80,80}
\usepackage[colorlinks=true]{hyperref}
\usepackage[all]{hypcap} 
\usepackage[utf8]{inputenc} 
\usepackage{lipsum}
\usepackage{etoolbox}
\usepackage{tikz}
\usepackage{url}
\usepackage{subfigure}
\usepackage{adjustbox}
\usepackage{caption}
\usepackage{slashed}
\usepackage{multirow}
\usepackage{array}
\usepackage{booktabs}
\usepackage{siunitx}
\usepackage{comment}
\usepackage{lineno}
\usepackage{orcidlink}
\usepackage{soul}
\usepackage{mathtools}
\usepackage{braket}

\def\be{\begin{equation}}
\def\ee{\end{equation}}
\def\bea{\begin{eqnarray}}
\def\eea{\end{eqnarray}}

\newcommand{\beq}{\begin{eqnarray}}
\newcommand{\eeq}{\end{eqnarray}}
\usepackage{calrsfs}
\DeclareMathAlphabet{\pazocal}{OMS}{zplm}{m}{n}

\usepackage{amsthm}

\theoremstyle{definition}
\newtheorem{definition}{Definition}[section]
\newtheorem{note}{Note}[section]
\newtheorem{theorem}{Theorem}[section]
\newtheorem{corollary}{Corollary}[section]
\newtheorem{lemma}{Lemma}[section]
\newtheorem{proposition}{Proposition}[section]
\newtheorem{example}{Example}[section]

\newcommand{\bef}{\begin{definition}}
\newcommand{\eef}{\end{definition}}
\newcommand{\ben}{\begin{note}}
\newcommand{\een}{\end{note}}
\newcommand{\bep}{\begin{proposition}}
\newcommand{\eep}{\end{proposition}}
\newcommand{\bet}{\begin{theorem}}
\newcommand{\eet}{\end{theorem}}
\newcommand{\bee}{\begin{example}}
\newcommand{\eee}{\end{example}}
\newcommand{\bec}{\begin{corollary}}
\newcommand{\eec}{\end{corollary}}
\newcommand{\bel}{\begin{lemma}}
\newcommand{\eel}{\end{lemma}}

\newcommand{\dd}{\mathrm d}
\newcommand{\ii}{\mathrm i}
\newcommand{\Lie}{\mathcal L}

\newcommand{\LN}{\mathrm{LN}}

\makeatletter
\patchcmd{\print@toc}
  {\expandafter\section\expandafter*\expandafter{\csname#1name\endcsname}}
  {}
  {}
  {\typeout{WARNING: TOC patch failed}}
\makeatother

\makeatletter
\patchcmd{\l@f@section}
  {\addvspace{1.0em plus\p@}}
  {\addvspace{0.5em plus\p@}}
  {}
  {\typeout{WARNING: Section spacing patch failed}}
\makeatother

\begin{document}

\title{Simulating Bianchi-I cosmological creation of entangled photon pairs\\ in an accelerating dielectric waveguide}

\author{Adri\'an del R\'{\i}o\,\orcidlink{0000-0002-9978-2211}}\email{adrian.rio@uv.es}
\affiliation{Instituto de F\'isica Corpuscular (IFIC) and Departament de F\'isica Te\`orica, CSIC-Universitat de Val\`encia, Spain.}
 \affiliation{Universidad Carlos III de Madrid, Departamento de Matem\'aticas.\\ Avenida de la Universidad 30 (edificio Sabatini), 28911 Legan\'es (Madrid), Spain.}

 \author{Dimitrios Kranas\,\orcidlink{}}\email{dimitrioskranas@gmail.com}
\affiliation{Instituto de F\'isica Corpuscular (IFIC) and Departament de F\'isica Te\`orica, CSIC-Universitat de Val\`encia, Spain.}
 \affiliation{Universidad Carlos III de Madrid, Departamento de Matem\'aticas.\\ Avenida de la Universidad 30 (edificio Sabatini), 28911 Legan\'es (Madrid), Spain.}

\begin{abstract}

We investigate photon pair creation and quantum entanglement generated in a cylindrical waveguide filled with an accelerating dielectric medium. Using the Gordon optical metric, we show that the dielectric motion  induces an effective anisotropic Bianchi type-I cosmological geometry for the Maxwell field.   Working with self-dual potentials and imposing suitable boundary conditions, we  obtain a complete basis of solutions of the Maxwell equations and show that the dynamics of the electromagnetic modes reduce to those of a scalar field in an effective (1+1)-dimensional expanding universe, with the dielectric acceleration playing the role of an effective Hubble expansion rate. We then develop a covariant variational formulation compatible with these boundary conditions, and identify the conserved symplectic structure required for quantization. For an analytically solvable acceleration profile, we  determine in closed form the Bogoliubov coefficients relating the asymptotic IN and OUT creation/annihilation operators, and characterize the resulting photon pair production. We finally employ the Gaussian-state formalism to investigate the quantum correlations generated by the evolution, quantifying the entanglement between opposite-helicity photon modes through logarithmic negativity.  We further quantify the effects of initial thermal fluctuations and squeezing on entanglement generation. Our results establish a  tractable framework for  cosmological particle creation and quantum entanglement in an optical analogue-gravity setting.

\vspace{0.8cm}
{\let\clearpage\relax  \let\sectionname\relax \tableofcontents}
\end{abstract}

\maketitle

%%%%%%%%%%%%%%%%%%%%%%%%%%%%
\section{Introduction} 
%%%%%%%%%%%%%%%%%%%%%%%%%%%%

One of the most remarkable predictions of quantum field theory in curved spacetime \cite{Birrell:1982ix, Fulling_1989, Wald:1995yp, Parker:2009uva, doi:10.1142/S0217751X13300238} is that the notion of particles is not absolute. This feature was first brought to light in the pioneering work of Parker on quantum fields in expanding universes, where he demonstrated that a time-dependent gravitational field can induce the spontaneous creation of particle pairs from an initial vacuum state \cite{parker2025creationparticlesexpandinguniverse, PhysRevLett.21.562, PhysRev.183.1057, PhysRevD.3.346}. The underlying mechanism is the mixing of positive- and negative-frequency field modes during the evolution of the background geometry, leading to inequivalent notions of particles in the asymptotic past and future. These early developments established gravitational-induced particle creation as a fundamental prediction of quantum field theory beyond flat Minkowski spacetime.

The subject acquired particular prominence with Hawking's discovery that black holes formed by gravitational collapse emit thermal radiation through this mechanism  \cite{Hawking:1974rv, cmp/1103899181, cmp/1103899393, PhysRevD.12.1519}. The Hawking effect revealed a profound connection between quantum theory, gravitation, and thermodynamics, and has played a central role in the development of our understanding of black hole physics and the quantum nature of gravity (see e.g. \cite{PhysRevLett.80.904, PhysRevLett.82.2828, doi.10.1142,   Wald:1999vt, Carlip_2000, PhysRevLett.100.211301, PhysRevD.83.104013} and references therein). In particular, the correlations between the emitted radiation and its inaccessible partners inside the horizon lie at the heart of the black hole information issue  \cite{PhysRevD.14.2460, Unruh_2017}. Despite its conceptual importance, however, the direct experimental observation of Hawking radiation from astrophysical black holes is extraordinarily challenging, owing to the extremely low luminosities expected for stellar-mass black holes \cite{PhysRevD.13.198, PhysRevD.14.3260, PhysRevD.16.2402}.

These difficulties have motivated the development of analogue gravity \cite{Barcel__2005, Jacquet:2020bar}, in which suitably engineered laboratory systems reproduce aspects of quantum field dynamics in effective curved geometries. Following Unruh's seminal proposal of acoustic black holes \cite{Unruh1981}, a wide variety of analogue systems have been investigated, including flowing fluids \cite{Visser1998,Weinfurtner2011}, Bose-Einstein condensates \cite{Garay2000,Steinhauer2016}, nonlinear optical media \cite{LeonhardtPiwnicki1999,Philbin2008,Belgiorno2010}, exciton-polariton condensates \cite{GeraceCarusotto2012,Nguyen2015}, superconducting circuits \cite{Nation2009,Shi2023}, and other condensed-matter platforms \cite{JacobsonVolovik1998}. Although such systems do not reproduce the gravitational dynamics of general relativity, they can provide access to the kinematical mechanisms underlying quantum particle creation, including mode conversion, vacuum amplification, and the generation of quantum correlations \cite{Steinhauer2016, Wilson:2011rsw}. In particular, correlations between spontaneously created Hawking quanta and their partners have been extensively investigated in acoustic black-hole analogues, providing a promising route to probing the quantum nature of the emission \cite{PhysRevA.78.021603,PhysRevD.87.124018,PhysRevD.102.105005,PhysRevLett.126.111301}. These systems therefore offer a complementary perspective on phenomena that are difficult to probe in genuinely gravitational settings.

In this work, we investigate a novel gravitational-analogue application based on electromagnetic propagation in an accelerating dielectric medium confined within a cylindrical waveguide. As originally observed by Gordon \cite{https://doi.org/10.1002/andp.19233772202}, Maxwell theory in a homogeneous, isotropic, nondispersive dielectric admits an exact geometrical description in terms of an effective optical metric. This correspondence has subsequently been explored in the context of analogue gravity, including investigations of the gravitational geometries that can be reproduced by moving dielectric media \cite{Schutzhold2002, Rosquist2004, Visser2013, Liberati2018Gordon, PhysRevD.99.044025}. We show here that a time-dependent  velocity of the dielectric gives rise to an effective anisotropic cosmological geometry of Bianchi type I. Unlike the conformally flat FLRW geometries in which the conformal invariance of Maxwell theory prevents cosmological photon creation \cite{PhysRevLett.21.562, PhysRev.183.1057}, this anisotropic effective geometry allows a nontrivial mixing of positive- and negative-frequency electromagnetic modes. The cylindrical confinement introduces a discrete transverse spectrum, while providing a setting more closely connected to laboratory waveguide configurations  \cite{kranas2025introductionnonlinearfiberoptics}.

Our analysis combines a covariant formulation of Maxwell theory and its quantization with a quantum-information characterization of the resulting photon pairs. For simplicity, we impose boundary conditions that preserve electric-magnetic duality, and formulate the corresponding variational principle in terms of self-dual and anti-self-dual fields, which naturally describe right- and left-handed circularly polarized photons. This variational framework is particularly useful in spacetimes with boundaries, as it determines a canonical conserved symplectic structure required for quantization \cite{PhysRevD.103.025011}. We then use a convenient Newman-Penrose basis to separate the Maxwell equations,  obtain the corresponding electromagnetic mode solutions, and show that their dynamics can be mapped onto the mode equation of a massive conformally coupled scalar field in an effective (1+1)-dimensional expanding universe, with the transverse waveguide momentum playing the role of an effective mass. This correspondence allows us to introduce an analytically solvable acceleration profile and determine the associated Bogoliubov coefficients. Finally, we investigate the quantum correlations generated by the evolution using Gaussian-state methods \cite{RevModPhys.84.621, Serafini2017Quantum,  PhysRevLett.128.091301, PhysRevD.106.105021}, focusing on the entanglement between the right- and left-handed photon sectors and its characterization through logarithmic negativity \cite{PhysRevLett.77.1413, Horodecki1996, Simon2000,PhysRevA.65.032314}.

The paper is organized as follows. In Sec. \ref{effectiveBianchi} we introduce the effective Gordon geometry of the accelerating dielectric and establish its relation to an anisotropic cosmological spacetime. Section \ref{variationalformulation} develops the variational formulation of Maxwell theory within the waveguide in self-dual variables, and the associated symplectic structure in the presence of the cylindrical self-dual boundary. In Sec. \ref{sec:classicalsolutions} we construct the classical electromagnetic modes and establish their correspondence with a cosmological mode equation. Section \ref{quantization} presents the IN and OUT quantizations and the Bogoliubov transformations, while Sec. \ref{entanglement} analyzes the resulting Gaussian entanglement for different input states. Our conclusions are presented in Sec. \ref{conclusions}. Throughout, we use units in which $c=k_B=1$ and the metric signature $(-,+,+,+)$.

%%%%%%%%%%%%%%%%%%%%%%%%%%%%
\section{Maxwell theory in an accelerating dielectric: a gravitational analogue}
\label{effectiveBianchi}
%%%%%%%%%%%%%%%%%%%%%%%%%%%%

We consider Minkowski spacetime $(\mathbb R^4, \eta_{ab})$ in cylindrical coordinates $(t,\rho,\phi,z)$, 
\bea
\dd s^2=-\dd t^2+\dd\rho^2+\rho^2\dd\phi^2+\dd z^2 \, ,
\eea
and introduce  a homogeneous, isotropic, source-free and nondispersive dielectric filling all space. The dielectric has constant refractive index $N>1$, permittivity $\epsilon$ and permeability $\mu$, with $N^2=\epsilon\mu$, and is assumed to move along the $z$  direction with laboratory velocity $v(t)$. The worldlines of the medium define the unit four-velocity
\bea
U^a(t)=\gamma(t)\left[(\partial_t)^a+v(t)(\partial_z)^a\right], \qquad \gamma(t)=\frac{1}{\sqrt{1-v^2(t)}}\, , \qquad U^aU_a=-1\, . \label{eq:Ua}
\eea
The macroscopic Maxwell equations in the absence of free charges  and currents in a dielectric medium  are  
\bea
dF=0, \qquad d^*G=0\, , \label{fieldequations}
\eea
where $F_{ab}$ is the electromagnetic field-strength tensor, $G_{ab}=G_{ab}[F]$ is the electromagnetic excitation tensor, $\dd$ denotes exterior differentiation, and $(^*G)_{ab}=\frac{1}{2}\epsilon_{abcd}G^{cd}$ denotes the Hodge dual associated with the physical Minkowski metric $\eta_{ab}$. The first equation can be solved by introducing a vector potential $A_a$ such that $F_{ab}=2\nabla_{[a}A_{b]}$, while the second equation determines its dynamics once the constitutive relation $G_{ab}=G_{ab}[F]$ is specified.

In vacuum one simply has $G_{ab}=F_{ab}$. In a material medium, however, the constitutive relation depends on the electromagnetic properties of light propagation and the motion of the medium. For a homogeneous and isotropic nondispersive dielectric, the  constitutive relation can be written in the  covariant Gordon form~\cite{https://doi.org/10.1002/andp.19233772202},
\bea
G^{ab}[F]=\frac{1}{\mu}\left[F^{ab}-(N^2-1)\left(U^bU_cF^{ac}-U^aU_cF^{bc}\right)\right]\, . \label{eq:G}
\eea
 In the instantaneous rest frame of the medium, Eq.~\eqref{eq:G} reduces to the usual isotropic constitutive relations
$\mathbf D=\epsilon\mathbf E$ and $\mathbf B=\mu\mathbf H$. Importantly, Eq.~\eqref{eq:G} is a local and algebraic relation in the four-velocity $U^a$ and does not involve derivatives of $U^a$. It therefore applies also when the velocity of the medium varies in spacetime, as in Eq.~\eqref{eq:Ua}. The time dependence of $v(t)$ enters the Maxwell equations when derivatives act on $G_{ab}[F,U(t)]$.

A convenient action for the electromagnetic theory in the dielectric medium is 
\bea
S[A]=-\frac{1}{4}\int d^4x \sqrt{-\eta}F_{ab}G^{ab}=-\frac{1}{4\mu}\int d^4x \sqrt{-\eta}\left[ F_{ab}F^{ab}-2(N^2-1)F_{ab}F^{ac}U^bU_c \right], \label{eq:lagrangian}
\eea
whose variation with respect to $A_a$ yields the second of Eqs.~\eqref{fieldequations}, while the first one follows identically from $F=\dd A$.

As first observed by Gordon~\cite{https://doi.org/10.1002/andp.19233772202}, the constitutive relation \eqref{eq:G} admits a geometrical reformulation in terms of an effective optical metric. This allows the macroscopic Maxwell theory in the moving dielectric to be mapped onto the vacuum Maxwell equations in an effective curved spacetime geometry.
To show this, let us define the effective (inverse) Gordon metric
\bea
g^{ab}=\eta^{ab}+(1-N^2)U^aU^b\, , \label{eq:Gamma}
\eea
whose inverse is
\bea
g_{ab}=\eta_{ab}+\left(1-\frac{1}{N^2}\right)U_aU_b\, ,
\label{eq:Gordonmetric}
\eea
with $g^{ab}g_{bc}=\delta^a_c$. In terms of  $g_{ab}$, the constitutive relation (\ref{eq:G}) takes the compact form
\bea
 G^{ab}[F]=\frac{1}{\mu}g^{ac}g^{bd}F_{cd}. \label{eq:Gcompact}
\eea
Moreover, let us consider  an orthonormal tetrad $\{e_a^I\}_{I=0}^3$ with respect to $\eta_{ab}$, with $e_a^0=U_a$. In terms of this tetrad the effective Gordon metric can be expressed as $g_{ab}=-\frac{1}{N^2}U_aU_b+ \sum_{i=1}^3 e_a^i e_{b}^i$, and therefore the associated volume 4-form reads 
\bea
\epsilon_{abcd}=\frac{1}{N}U_{[a} e^1_b e^2_c e^3_{d]}=\frac{1}{N}\epsilon_{abcd}^\eta\, . \label{volume4}
\eea
Consequently,
\bea
\sqrt{-g}=\frac{1}{N}\sqrt{-\eta}\, , \label{eq:Gordondeterminant}
\eea
and the dielectric action (\ref{eq:lagrangian}) becomes
\bea
S[A]=-\frac{N}{4\mu}\int \dd^4x\,\sqrt{-g}\,g^{ac}g^{bd}F_{ab}F_{cd}. \label{eq:Gordonaction}
\eea
Since $N/\mu$ is constant in our model, Eq.~\eqref{eq:Gordonaction} is, up to an overall normalization, precisely the usual Maxwell action on the effective curved spacetime $(\mathbb R^4,g_{ab})$. The dielectric equations (\ref{fieldequations}) are therefore equivalent to the vacuum Maxwell equations
\bea
\nabla_aF_G^{ab}=0, \qquad \nabla_{[a}F_{bc]}=0, \label{eq:GordonMaxwell}
\eea
where $F_G^{ab}:=g^{ac}g^{bd}F_{cd}$ and $\nabla_a$ is the Levi-Civita connection associated with $g_{ab}$. Notice that the second
equation follows identically from $F=\dd A$.  The correspondence \eqref{eq:Gordonaction}--\eqref{eq:GordonMaxwell} holds at the level of the full field theory and does not rely on a geometrical-optics approximation.

The field equations (\ref{eq:GordonMaxwell}) can be recast in a manifestly dual form. If $*_g$ denotes the Hodge dual operation associated with the effective metric $g_{ab}$, one can check
\bea
{^{*_g}}({^{*_g}}F)_{ab}=\frac{1}{2}\epsilon_{abcd}({^{*_g}}F_G^{cd})=\frac{1}{4}\epsilon_{abcd}\, \epsilon^{cdef}F_{ef}=\frac{1}{4}\frac{1}{N}\epsilon^{\eta}_{abcd}\, (N\epsilon^{\eta, cdef})F_{ef}=-F_{ab}\, ,
\eea
where the identity $ \epsilon^{cdef}=N\epsilon^{\eta, cdef}$ follows from (\ref{volume4}) after raising the 4 indices with the effective metric $g^{ab}=-N^2U^aU^b+ \sum_{i=1}^3 e^{i,a} e^{i,b}$. Thus, the field equations (\ref{eq:GordonMaxwell}) can also be written as
\bea
dF=0, \qquad  d\, {^{*_g}F}=0\, .
\eea
Since $\star_g^2=-1$ on two-forms in four-dimensional Lorentzian spacetime, we may introduce the self-dual $(+)$ and anti-self-dual $(-)$ components
\bea
F_{a b}^{ \pm}=\frac{1}{2}\left(F_{a b} \mp i\, {^{*_g} F}_{a b}\right)\, ,\qquad F_{ab}^-=\overline{F_{ab}^+}\, , \qquad {^{*_g} F^{\pm}}_{a b}=\pm i {F}^\pm_{a b}\, .
\eea
Working with these variables is particularly convenient since the dynamics of the two chirality sectors in the source-free Maxwell theory explicitly decouple. In particular, the self-dual field satisfies $dF_{a b}^{+}=0$, which can be solved in terms of a right-handed  potential $F^+=dA^+$, satisfying the self-duality condition
\bea
 {^{*_g}dA^R}=i dA^R\, .
\eea
This allows us to work directly with a first-order differential system for a complex potential, rather than the conventional second-order wave equation for a real-valued vector potential. 

Overall, the Gordon-metric  provides an exact and useful geometrical description of Maxwell theory in the moving dielectric. We  use this representation throughout the rest of the work and, unless otherwise stated, all geometrical quantities below will refer to the Gordon metric $g_{ab}$.

\subsection*{Bianchi-I form of the effective Gordon geometry}

The time dependence of the dielectric velocity admits a direct geometrical interpretation. For the longitudinal velocity field $U^a=\gamma[(\partial_t)^a+v(\partial_z)^a]$, the Gordon line element in laboratory coordinates takes the explicit form
\bea
\dd s^2=-\frac{1-N^2v^2}{N^2(1-v^2)}\dd t^2-\frac{2(N^2-1)v}{N^2(1-v^2)}\dd t\,\dd z +\frac{N^2-v^2}{N^2(1-v^2)}\dd z^2+\dd\rho^2+\rho^2\dd\phi^2. \label{eq:Gordonlabmetric}
\eea
For constant $v$ this metric is flat.  When $v=v(t)$, however, the effective geometry is generically curved. For example, its Ricci scalar is
\bea
 R=2(N^2-1)\frac{(1+3v^2)\dot v^{\,2}+v(1-v^2)\ddot v}{(1-v^2)^3}.
\eea
Despite the apparently complicated form of Eq.~\eqref{eq:Gordonlabmetric}, the effective geometry can be brought to a familiar cosmological form. For this, introduce the longitudinal coordinate
\bea
Z=z-\int^t\dd t'\,\frac{(N^2-1)v(t')}{N^2-v^2(t')}.\label{eq:Zcoordinate}
\eea
The cross term is then removed exactly.  Defining the optical variable
\bea
r(t)=\frac{1-v^2(t)}{N^2-v^2(t)}, \label{eq:rdefcosmo}
\eea
one obtains
\bea
\dd s^2=-r(t)\dd t^2+\frac{1}{N^2r(t)}\dd Z^2+\dd\rho^2+\rho^2\dd\phi^2.\label{eq:Gordondiagonal}
\eea
We next introduce the optical conformal time $\eta$ and the rescaled longitudinal coordinate $\hat Z$ according to
\bea
\frac{\dd\eta}{\dd t}=r(t), \qquad \hat Z=\frac{Z}{N}, \label{eq:rzeta}
\eea
and define the effective scalar factor
\bea
a^2(\eta)\equiv \frac{1}{r(\eta)} = \frac{N^2-v^2(\eta)}{1-v^2(\eta)}. \label{eq:cosmoscalefactor}
\eea
Writing the transverse plane in Cartesian coordinates $(X,Y)$, the same Gordon metric becomes
\bea
\dd s^2=a^2(\eta)(-\dd\eta^2+\dd \hat Z^2)+\dd X^2+\dd Y^2.\label{eq:GordonconformalBianchi}
\eea
Finally, with cosmological proper time $\tau_c$ defined by $\dd\tau_c=a(\eta)\dd\eta$, Eq.~\eqref{eq:GordonconformalBianchi} takes the standard anisotropic Bianchi-I form
\bea
\dd s^2=-\dd\tau_c^2+\dd X^2+\dd Y^2+a^2(\tau_c)\dd \hat Z^2\, , \label{eq:BianchiImetric}
\eea
which is the standard form of an axisymmetric Bianchi type-I spacetime \cite{EllisMacCallum1969}. Thus, the Gordon metric appearing directly in the Maxwell action plays the role of an effective cosmological geometry: acceleration of the dielectric generates expansion or contraction along the direction of motion, while the two transverse scale factors remain constant.  In particular, the conformal longitudinal Hubble rate is proportional to the derivative of the Lorentz  factor of the dielectric,
\bea
\mathcal H_{\parallel}\equiv\frac{a'}{a}=\frac{(N^2-1)v\dot v}{(1-v^2)^2}=\frac{N^2-1}{2}\frac{d}{dt}(1-v^2(t))^{-1}\, ,\qquad \mathcal H_{\perp}=0, \label{eq:Heff}
\eea
where a prime denotes $\dd/\dd\eta$ and a dot denotes $\dd/\dd t$. The resulting geometry is therefore anisotropic and, in general, not
conformally flat. This distinction is important for the quantum theory: unlike an exactly conformally flat $3+1$-dimensional FLRW spacetime,
for which the conformal invariance of Maxwell theory precludes  photon pair production \cite{PhysRevLett.21.562, PhysRev.183.1057}, the present Bianchi-I geometry is not protected by conformal flatness.

%%%%%%%%%%%%%%%%%%%%%%%%%%%%
\section{A variational  formulation  in a dielectric waveguide subject to self-dual boundary conditions}
\label{variationalformulation}
%%%%%%%%%%%%%%%%%%%%%%%%%%%%

We now confine the moving dielectric to the interior of an infinitely long cylindrical waveguide of radius $R$, providing a more experimentally accessible setting. In the Gordon description developed in the previous section, this amounts to formulating Maxwell theory on the effective curved spacetime $(M,g_{ab})$, but with a timelike boundary $\partial M$ at $\rho=R$. 

The presence of this boundary requires particular care when constructing the quantum theory. While the classical propagation problem can be  formulated directly in terms of Maxwell's equations supplemented by suitable boundary conditions, field quantization additionally requires a symplectic structure on the corresponding space of solutions. The problem is that, in presence of boundaries, the conservation of the  symplectic current $j^a$ derived from the action (\ref{eq:Gordonaction}), does not necessarily imply conservation of the associated symplectic form. Indeed, integrating $\nabla_a j^a=0$ over a spacetime region $V$ bounded by two Cauchy surfaces $\Sigma_1$, $\Sigma_2$, and the timelike boundary yields
\bea
0=\int_V\, dV\,\nabla_a j^a = \Omega^{\rm Bulk}_{\Sigma_2}- \Omega^{\rm Bulk}_{\Sigma_1} +\int_{\partial M\cap V} \rho_a j^a\, , 
\eea
where $\Omega^{\rm Bulk}_\Sigma=\int_\Sigma n^a j_a$. Thus, depending on the boundary conditions, additional boundary contributions may be required to really obtain a {\it conserved} symplectic structure, $ \Omega^{}_{\Sigma_2}=\Omega^{}_{\Sigma_1}$. A consistent variational formulation provides a systematic framework for addressing these questions. In particular, besides the bulk action (\ref{eq:Gordonaction}), a variational principle must also specify a boundary Lagrangian producing  admissible boundary conditions  \cite{PhysRevD.103.025011, PhysRevD.105.L101701}.

For the purposes of the present work, we shall impose boundary conditions that preserve electric-magnetic duality. Although different from the conventional perfect-conductor conditions, these boundary conditions admit a natural variational implementation and can, in principle, be realized using suitably engineered electromagnetic surfaces \cite{Kildal1988SoftHard, Kildal1990SoftHard, Lindell2009ZeroBackscattering, PhysRevE.79.026604, Lindell2017GSHDB, 5439929, Lindell2013SHDB,  Lindell2017GSHDB, Lindell2020SelfDual}. Furthermore, we adopt a covariant variational formulation in terms of self-dual variables \cite{PhysRevLett.118.111301, PhysRevD.98.125001}, closely related to the one introduced in Ref.~\cite{mq48-3qmz}. Here we summarize and adapt that construction to Maxwell theory on the effective Gordon geometry. Besides providing a variational implementation of the boundary conditions, this formulation determines the canonical {\it conserved} symplectic structure that will be used below to quantize the electromagnetic field. Readers primarily interested in the physical results may refer directly to Eq.~(\ref{symplecticfundamental}) and proceed to Sec.~\ref{sec:classicalsolutions}.

%%%%%%%%%%%%%%%%%%%%%%%%%%%%%%%%%%%%%%%%%%%%%%%%%%%%%%%%%%%%%%%%%%%%%%%%
\subsection*{Self-dual bulk action}
%%%%%%%%%%%%%%%%%%%%%%%%%%%%%%%%%%%%%%%%%%%%%%%%%%%%%%%%%%%%%%%%%%%%%%%%

We wish first to obtain a variational formulation equivalent to (\ref{eq:Gordonaction}) but written directly in terms of self-dual and anti-self-dual variables, as the source-free Maxwell theory is more naturally formulated in this language, and technical computations simplify considerably. For this, we introduce complex potentials $A^R$ and $A^L=\overline{A^R}$ and define
\bea
F^+=dA^R, \qquad F^-=dA^L=\overline{F^+}. \label{eq:Fpm-potentials}
\eea
At this stage $F^+$ and $F^-$ are not assumed to be self-dual and anti-self-dual, respectively. These properties will instead arise as equations of motion. Consider now the bulk Lagrangian four-form
\bea
L_{\rm SD}[A^R,A^L,\lambda^R,\lambda^L]=F^+\wedge\star F^-+\left(F^++ i\star F^+\right)\wedge\lambda^L+\left(F^- - i\star F^-\right)\wedge\lambda^R ,\label{eq:selfdual-bulk-L}
\eea
where $\lambda^R$ and $\lambda^L$ are complex two-form Lagrange multipliers. The bulk contribution to the physical action is then
\bea
S_{\rm bulk}=\frac{N}{\mu}\int_M L_{\rm SD}\label{eq:selfdual-bulk-action}\, .
\eea
The equations obtained by varying the multipliers are
\bea
\star F^+= iF^+,\qquad\star F^-=-iF^-.\label{eq:selfduality-constraints2}
\eea
Thus $F^+$ and $F^-$ describe the right- and left-handed sectors, respectively. Since both field strengths are exact, $dF^\pm=0$, the self-duality conditions immediately imply
\bea
d\star F^\pm=0.
\eea
Each chiral sector therefore satisfies the source-free Maxwell equations on the effective Gordon geometry. On the other hand, variation with respect to the potentials gives
\bea
E(A^R)&=-d\star F^--d\left(\lambda^L+i\star\lambda^L\right)=0,\nonumber\\
E(A^L)&=-d\star F^+-d\left(\lambda^R-i\star\lambda^R\right)=0.\label{eq:A-EOM-firstorder}
\eea
On the space of solutions these equations reduce to
\bea
d\left(\lambda^L+i\star\lambda^L\right)=0, \qquad d\left(\lambda^R-i\star\lambda^R\right)=0.
\eea
Since the region under consideration is simply connected, the closed combinations can locally be written as
\bea
\lambda^L+i\star\lambda^L=dV^L,\qquad \lambda^R-i\star\lambda^R=dV^R,
\eea
for suitable one-forms $V^L$ and $V^R$. This auxiliary freedom may be fixed by choosing $V^L=V^R=0$.

The variation of the bulk Lagrangian can be written in the covariant phase-space form
\bea
\delta L_{\rm SD}= E_I\,\wedge \delta\Phi^I+d\Theta_{\rm SD},
\eea
where $\Phi^I=(A^R,A^L,\lambda^R,\lambda^L)$. On shell, and after the above choice of auxiliary gauge, the symplectic potential reduces to
\bea
\Theta_{\rm SD}=\delta A^R\wedge\star F^-+\delta A^L\wedge\star F^+ . \label{eq:bulk-symplectic-potential}
\eea

%%%%%%%%%%%%%%%%%%%%%%%%%%%%%%%%%%%%%%%%%%%%%%%%%%%%%%%%%%%%%%%%%%%%%%%%
\subsection*{Variational implementation of the boundary conditions}
%%%%%%%%%%%%%%%%%%%%%%%%%%%%%%%%%%%%%%%%%%%%%%%%%%%%%%%%%%%%%%%%%%%%%%%%

A natural duality-preserving boundary condition is obtained by requiring
\bea
F^\pm_{tz}\big|_{\partial M}=0\, , \label{eq:selfdual-BC}
\eea
on the timelike cylindrical boundary $\partial M$ at $\rho=R$. To accommodate these conditions within the variational formulation, we introduce scalar Lagrange multipliers $\mu^R$ and $\mu^L$ on $\partial M$ and consider the boundary Lagrangian
\bea
\bar\ell_{\rm SD}[A^R,A^L,\mu^R,\mu^L] =\left[\mu^L\,\iota_{\partial_z}\iota_{\partial_t}dA^R+\mu^R\,\iota_{\partial_z}\iota_{\partial_t}dA^L\right]\bar\varepsilon_g . \label{eq:boundary-L}
\eea
Here the order of the interior products has been chosen such that $\iota_{\partial_z}\iota_{\partial_t}F=F_{tz}$. The induced three-dimensional volume form on $\partial M$ takes the particularly simple form\footnote{The outward unit normal to $\partial M$ is $(\partial_\rho)^a$. Moreover, the determinant of the $t$-$z$ block of the Gordon metric \eqref{eq:Gordonlabmetric} satisfies $g_{tt}g_{zz}-g_{tz}^2=-1/N^2$, from which one infers $\sqrt{-h}=R/N$ for the determinant of the induced metric.}
\bea
\bar\varepsilon_g=\frac{R}{N}\,dt\wedge d\phi\wedge dz .\label{eq:boundary-volume}
\eea
In particular, despite the time dependence of the effective geometry, the induced volume form is independent of $v(t)$ and therefore satisfies
\bea\mathcal L_{\partial_t}\bar\varepsilon_g=\mathcal L_{\partial_z}\bar\varepsilon_g=0. \label{eq:boundary-volume-invariance}
\eea
The complete bulk-plus-boundary action is
\bea
S=\frac{N}{\mu}\left[\int_M L_{\rm SD}-\int_{\partial M}\bar\ell_{\rm SD}\right].\label{eq:total-SD-action}
\eea

The variation of the boundary Lagrangian is
\bea
\delta\bar\ell_{\rm SD} = \Big[\delta\mu^L\,\iota_{\partial_z}\iota_{\partial_t}dA^R+\mu^L\,\iota_{\partial_z}\iota_{\partial_t}d(\delta A^R)+\delta\mu^R\,\iota_{\partial_z}\iota_{\partial_t}dA^L+\mu^R\,\iota_{\partial_z}\iota_{\partial_t}d(\delta A^L)\Big]\bar\varepsilon_g .\label{eq:boundary-variation-raw}
\eea
Variation with respect to $\mu^{L,R}$ immediately gives
\bea
F^+_{tz}\big|_{\partial M}=0, \qquad F^-_{tz}\big|_{\partial M}=0,
\eea
and hence reproduces the desired boundary conditions \eqref{eq:selfdual-BC}.

To determine the equations associated with variations of the potentials, we use the fact that $\partial_t$ and $\partial_z$ commute. Cartan's identity then gives
\bea
\iota_{\partial_z}\iota_{\partial_t}d(\delta A^{R/L})=\mathcal L_{\partial_t}\left(\iota_{\partial_z}\delta A^{R/L}\right)-\mathcal L_{\partial_z}\left(\iota_{\partial_t}\delta A^{R/L}\right) .\label{eq:boundary-Cartan}
\eea
Together with Eq.~\eqref{eq:boundary-volume-invariance}, this allows us to integrate by parts intrinsically on $\partial M$. For the right-handed sector, for instance, one obtains
\bea
\mu^L\,\iota_{\partial_z}\iota_{\partial_t}d(\delta A^R)\,\bar\varepsilon_g  =d\left[\frac{R}{N}\mu^L\left(\delta A_z^R\,d\phi\wedge dz-\delta A_t^R\,dt\wedge d\phi\right)\right]-\frac{R}{N}\,d\mu^L\wedge d\phi\wedge\delta\bar A^R ,
\label{eq:boundary-integration-parts}
\eea
where $\delta\bar A^R\equiv j^*(\delta A^R)$ denotes the pullback of the variation to the boundary. An analogous expression holds upon interchanging $R$ and $L$.

Combining the boundary variation with the pullback of the bulk symplectic potential, the total boundary contribution takes the standard form
\bea
\delta\bar\ell_{\rm SD}-j^*\Theta_{\rm SD}=b(\mu^L)\,\delta\mu^L+b(\mu^R)\,\delta\mu^R +b(A^R)\wedge\delta\bar A^R+b(A^L)\wedge\delta\bar A^L-d\bar\theta_{\rm SD},\label{boundaryvariationfinal}
\eea
where
\begin{align}
b(\mu^L)&= j^*(F^+_{tz})\,\bar\varepsilon_g, & b(\mu^R)  &=  j^*(F^-_{tz})\,\bar\varepsilon_g,\label{boundaryconditions}\\
b(A^R)&=-j^*\left(\frac{R}{N}d\mu^L\wedge d\phi+\star F^-\right), &b(A^L)&=-j^*\left(\frac{R}{N}d\mu^R\wedge d\phi+\star F^+\right),\label{eq:boundary-A-equations}
\end{align}
and the corresponding corner potential is
\bea
\bar\theta_{\rm SD}=\frac{R}{N}\left(\mu^L\,\delta\bar A^R+\mu^R\,\delta\bar A^L\right)\wedge d\phi . \label{eq:corner-potential}
\eea
The boundary Euler--Lagrange equations $b(A^R)=b(A^L)=0$ determine the auxiliary multipliers $\mu^{R,L}$ and do not impose additional restrictions on the physical Maxwell field. The physical solution space may therefore be represented by the right-handed sector as
\bea
{\rm Sol}(S)=\left\{A^R\in\Lambda^1(M)\ \middle|\ F^+=dA^R,\quad\star F^+=-iF^+,\quad F^+_{tz}\big|_{\partial M}=0\right\},\label{eq:solution-space}
\eea
with $A^L=\overline{A^R}$.

%%%%%%%%%%%%%%%%%%%%%%%%%%%%%%%%%%%%%%%%%%%%%%%%%%%%%%%%%%%%%%%%%%%%%%%%
\subsection*{Gauge fixing and reduced symplectic structure}
%%%%%%%%%%%%%%%%%%%%%%%%%%%%%%%%%%%%%%%%%%%%%%%%%%%%%%%%%%%%%%%%%%%%%%%%

Equation (\ref{eq:selfdual-BC}), together with $F^+=dA^R$, implies
\bea
\left(\partial_tA_z^R-\partial_zA_t^R\right)_{\partial M}=0. \label{eq:integrability-boundary}
\eea
This is precisely the integrability condition for the existence of a scalar function $\chi(t,\phi,z)$ on the boundary satisfying
\bea
\partial_t\chi=-A_t^R,\qquad\partial_z\chi=-A_z^R.
\eea
A gauge transformation
\bea
A^R\longrightarrow A^R+d\chi\, ,
\eea
can therefore be used to simultaneously impose
\bea
A_t^R\big|_{\partial M}=0,\qquad A_z^R\big|_{\partial M}=0. \label{eq:boundary-gauge-R}
\eea
The complex-conjugate conditions hold for $A^L$. In this case, variations tangent to the covariant phase space consequently satisfy
\bea
\delta A_t^R\big|_{\partial M}=\delta A_z^R\big|_{\partial M}=\delta A_t^L\big|_{\partial M}=\delta A_z^L\big|_{\partial M}=0.\label{eq:boundary-gauge-variations}
\eea
It follows immediately from Eq.~\eqref{eq:corner-potential} that
\bea
\bar\theta_{\rm SD}\big|_{\partial M}=0. \label{eq:corner-vanishes}
\eea

The boundary action therefore makes no contribution to the symplectic structure in this gauge. The physical symplectic form reduces to the bulk contribution,
\bea
\Omega=\frac{N}{\mu}\int_\Sigma\left[\delta A^R\wedge\delta(\star F^-)+\delta A^L\wedge\delta(\star F^+) \right], \label{eq:symplectic-form-forms}
\eea
where $\Sigma$ is a spacelike Cauchy hypersurface of the Gordon spacetime. Let $T^a$ denote now the future-directed unit normal to $\Sigma$, normalized with respect to $g_{ab}$, and define
\bea
\Pi_R^a\equiv T_bF^{+,ba},\qquad \Pi_L^a\equiv T_bF^{-,ba}=\overline{\Pi_R^a},\label{eq:Pi-RL}
\eea
where indices are raised with the Gordon metric. In components, Eq.~\eqref{eq:symplectic-form-forms} becomes
\bea
\Omega=\frac{N}{\mu}\int_\Sigma d\Sigma_g\,\left(\delta A_a^R\wedge\delta\Pi_L^a+\delta A_a^L\wedge\delta\Pi_R^a\right).\label{eq:symplectic-components}
\eea
Since $A^L=\overline{A^R}$, the symplectic product between two right-handed solutions on the reduced phase space can finally be expressed as
\begin{equation}
\boxed{\Omega(A_1^R,A_2^R)=\frac{N}{\mu}\int_\Sigma d\Sigma_g\,{\rm Re}\left[\overline{A_a^{R,1}}\,\Pi_R^{2a}-A_a^{R,2}\,\overline{\Pi_R^{1a}}\right]}. \label{symplecticfundamental}
\end{equation}
For solutions satisfying the above boundary conditions and suitable gauge, the associated symplectic flux through the cylindrical wall vanishes. Consequently, this symplectic product is independent of the choice of Cauchy hypersurface. Equation~\eqref{symplecticfundamental} will provide the canonical structure used below to normalize the modes and quantize the electromagnetic field.

%%%%%%%%%%%%%%%%%%%%%%%%%%%%
\section{Classical electromagnetic  solutions}
\label{sec:classicalsolutions}
%%%%%%%%%%%%%%%%%%%%%%%%%%%%

We now construct explicitly the elements of the covariant phase space defined in Eq.~\eqref{eq:solution-space}.  As discussed in the previous section, working with self-dual potentials rather than the conventional real electromagnetic potential considerably simplifies the source-free Maxwell equations, allowing their reduction to a decoupled scalar equation. We shall exploit this simplification throughout the rest of this work.

To solve the Maxwell equations, it is further useful to introduce an orthonormal frame adapted to the moving dielectric. In the coordinate order $(t,\rho,\phi,z)$ the covectors of this frame are
\begin{align}
 e^{(t)}_a&=\frac{1}{N\sqrt{1-v^2}}(-1,0,0,v),\\
 e^{(\rho)}_a&=(0,1,0,0),\\
 e^{(\phi)}_a&=(0,0,\rho,0),\\
 e^{(z)}_a&=\frac{1}{\sqrt{1-v^2}}(-v,0,0,1),
 \label{eq:orthobasis}
\end{align}
with $e_a^{(t)} e^{(t),a}=-1$ and the three spatial covectors have unit norm with respect to the Gordon metric. It is further convenient to introduce the associated cylindrical Newman-Penrose null tetrad \cite{10.1063/1.1724257, Torres2003},
\begin{align}
 m_a&=\frac{1}{\sqrt2}\left(e^{(\rho)}_a-\ii e^{(\phi)}_a\right),&
 \bar m_a&=\frac{1}{\sqrt2}\left(e^{(\rho)}_a+\ii e^{(\phi)}_a\right),\\
 n_a&=\frac{1}{\sqrt2}\left(e^{(t)}_a+e^{(z)}_a\right),&
 \ell_a&=\frac{1}{\sqrt2}\left(e^{(t)}_a-e^{(z)}_a\right),
 \label{eq:NPbasis}
\end{align}
which satisfies $m_a\bar m^a=1$, $n_a\ell^a=-1$, while $m_a m^a=\bar m_a \bar m^a=n_a n^a=\ell_a \ell^a=0$. 

\subsection*{Separability of Maxwell equations}

For a mode with longitudinal and azimuthal dependence $e^{-\ii(kz+m\phi)}$, we write the right-handed potential as
\bea
 A_{a,km}^R=e^{-\ii(kz+m\phi)}  \left[a_n^R(t,\rho)n_a+a^R_{\ell}(t,\rho)\ell_a  +a^R_+(t,\rho)m_a+a^R_-(t,\rho)\bar m_a\right].
 \label{eq:ansatz0}
\eea
This mode ansatz is particularly convenient because the four second-order Maxwell equations obtained from $\nabla_a\nabla^aA^R_b-R_{ba}A^{R,a}=0$ (in Lorenz gauge) separate into four decoupled equations for the four components appearing in Eq.~\eqref{eq:ansatz0}.  First, separation of the temporal and radial dependence 
\begin{align}
 a^R_{\ell}(t,\rho)&=a_{\ell 1}^R(t)a_{\ell 2}^R(\rho), &
 a_n^R(t,\rho)&=a_{n1}^R(t)a_{n2}^R(\rho),\nonumber\\
 a^R_-(t,\rho)&=a_{-1}^R(t)a_{-2}^R(\rho), &
 a^R_+(t,\rho)&=a_{+1}^R(t)a_{+2}^R(\rho),
 \label{eq:radial0}
\end{align}
produces the radial Bessel equations
\bea
\left(\frac{d^2}{d\rho^2}+\frac{1}{\rho}\frac{d}{d\rho}+q^2-\frac{(m\mp s)^2}{\rho^2}\right)a_{s,2}^R=0\, ,\quad s\in \{0,\pm 1\}\, ,
\eea
where $q$ is the separation constant and $a_{0, 2}^R=a_{n2}^R$ or $a_{\ell 2}^R$. For $q\neq 0$ the solutions that remain regular at the cylinder axis are the Bessel functions of the first kind:
\begin{align}
 a^R_{\ell 2}(\rho)&=J_m(q\rho), &
 a_{n 2}^R(\rho)&=J_m(q\rho),\nonumber\\
 a^R_{-2}(\rho)&=J_{m+1}(q\rho), &
 a^R_{+2}(\rho)&=J_{m-1}(q\rho),
 \label{eq:radial}
\end{align}
while for $q=0$ the regular solutions are the power-law functions
\begin{align}
 a^R_{\ell 2}(\rho)&=\rho^{|m|}, &
 a_{n 2}^R(\rho)&=\rho^{|m|},\nonumber\\
 a^R_{-2}(\rho)&=\rho^{|m+1|}, &
 a^R_{+2}(\rho)&=\rho^{|m-1|}\, .
 \label{eq:radial2}
\end{align}

After removing the corresponding radial dependence, the remaining four temporal Maxwell equations take the following form. 
For $a_{\ell 1}^R$,
\begin{align}
0={}&(v^2-1)\Big\{2\dot a_{\ell 1}^R\big[\ii k(N^2-1)v(v^2-1)
 +(N+v)(Nv-1)\dot v\big]
 +(v^2-1)(v^2-N^2)\ddot a_{\ell 1}^R\Big\}
 +C_\ell a_{\ell 1}^R,\label{eq:Ml}\\
C_\ell={}&-k^2-q^2+(k^2N^2+q^2)v^6+\dot v[\ii k(N^2-1)-N^2\dot v]+N\ddot v\nonumber\\
&+v^2[k^2(2+N^2)+3q^2+(3-2N^2)\dot v^2-2N\ddot v]\nonumber\\
&-v^4[k^2+2k^2N^2+3q^2+\ii k(N^2-1)\dot v-N\ddot v]\nonumber\\
&+v[2N\dot v^2-(N^2-1)\ddot v]
 +v^3[-2N\dot v^2+(N^2-1)\ddot v].
\end{align}
For $a_{n1}^R$,
\begin{align}
0={}&(v^2-1)\Big\{2\dot a_{n1}^R\big[\ii k(N^2-1)v(v^2-1)
 +(N-v)(1+Nv)\dot v\big]
 +(v^2-1)(v^2-N^2)\ddot a_{n1}^R\Big\}
 +C_n a_{n1}^R,\label{eq:Mn}\\
C_n={}&-k^2-q^2+(k^2N^2+q^2)v^6+\dot v[\ii k(N^2-1)-N^2\dot v]-N\ddot v\nonumber\\
&-v^4[k^2+2k^2N^2+3q^2+\ii k(N^2-1)\dot v+N\ddot v]\nonumber\\
&+v^2[k^2(2+N^2)+3q^2+(3-2N^2)\dot v^2+2N\ddot v]\nonumber\\
&+v[-2N\dot v^2-(N^2-1)\ddot v]
 +v^3[2N\dot v^2+(N^2-1)\ddot v].
\end{align}
Finally, the two transverse components obey the same equation.  Specifically, for $a_{\perp1}=a_{-1}^R$ or $a_{+1}^R$,
\begin{align}
0={}&-2\ii(N^2-1)v\dot a_{\perp1}\,[k(v^2-1)-\ii\dot v]\nonumber\\
&+a_{\perp1}\Big\{-(v^2-1)[-(k^2+q^2)+(k^2N^2+q^2)v^2]+\ii k(N^2-1)(1+v^2)\dot v\Big\}\nonumber\\
&+(N^2-v^2)(v^2-1)\ddot a_{\perp1}.
\label{eq:Mperp}
\end{align}
The apparent complexity of these equations is considerably reduced by the gauge and self-duality constraints discussed below. Notice already that there are only two distinct types of temporal equations: Eq.~\eqref{eq:Mperp} and either Eq.~\eqref{eq:Ml} or Eq.~\eqref{eq:Mn}. The latter two are mapped into one another by the formal replacement $N\rightarrow-N$, together with $a_{\ell1}^R\leftrightarrow a_{n1}^R$.

%%%%%%%%%%%%%%%%%%%%%%%%%%%%%%%%%
\subsection*{Gauge choice and self-duality condition}
%%%%%%%%%%%%%%%%%%%%%%%%%%%%%%%%%

{\bf For $q\neq 0$}, we impose the same gauge fixing strategy as in the vacuum-waveguide analysis of Ref. \cite{mq48-3qmz},
\bea
 \nabla_a A^{R,a}=0,  \qquad \bar m^aA_a^R=0. \label{eq:gauges}
\eea
As shown below, the resulting mode solutions automatically satisfy $A_t^R=A_z^R=0$ at $\rho=R$ with the  boundary conditions of our model. The gauge fixing (\ref{eq:gauges}) therefore belongs to the boundary gauge used in deriving the reduced symplectic structure \eqref{symplecticfundamental}. Using (\ref{eq:ansatz0}) with (\ref{eq:radial0}) and (\ref{eq:radial}), the Lorenz condition  separates as
\begin{align}
0=J_m(q\rho)&\Big\{(v^2-1)[q_{}(a_{-1}^R-a_{+1}^R)\sqrt{1-v^2} +(N-v)\dot a_{\ell 1}^R+(N+v)\dot a_{n1}^R] \nonumber\\
       & -\ii(1-Nv)[k(v^2-1)-\ii\dot v]a_{\ell 1}^R -\ii(1+Nv)[k(v^2-1)-\ii\dot v]a_{n1}^R\Big \}. \label{eq:LorenzTemporal}
\end{align}
Furthermore, the second condition in (\ref{eq:gauges}) immediately gives
\bea
 a_{+1}^R(t)=0.  \label{eq:aplus0}
\eea

The right-handed field strength associated with Eq.~\eqref{eq:ansatz0} must in addition satisfy the self-duality
condition
\bea
 F^R_{ab}=-\frac{\ii}{2}\epsilon_{ab}{}^{cd}F^R_{cd},  \label{eq:selfdual}
\eea
where the Levi-Civita tensor is that of the Gordon metric. After using Eq. (\ref{eq:radial}), the three independent component
conditions arising from (\ref{eq:selfdual}) become separable, 
\begin{align}
0=J_m(q\rho)&\Big\{(v^2-1)\Big[q_{}(a_{-1}^R+a_{+1}^R)\sqrt{1-v^2}+(N-v)\dot a_{\ell 1}^R-(N+v)\dot a_{n1}^R\Big] \nonumber\\ 
       & -\ii(Nv-1)[k(v^2-1)-\ii\dot v]a_{\ell 1}^R +(1+Nv)[\ii k(v^2-1)+\dot v]a_{n1}^R\Big\},\label{eq:SD1}\\[1mm] 
0=J_{m+1}(q\rho)&\Big\{ \ii k(1+Nv)a_{-1}^R+q_{}\sqrt{1-v^2}\,a_{\ell 1}^R-(N+v)\dot a_{-1}^R\Big\}, \label{eq:SD2}\\[1mm]
0=J_{m-1}(q\rho)&\Big\{ q_{}(v^2-1)a_{n1}^R +\sqrt{1-v^2}\Big[\ii k(Nv-1)a_{+1}^R+(v-N)\dot a_{+1}^R\Big]\Big\}. \label{eq:SD3}
\end{align}
Since $q_{}\neq0$  (and $|v|<1$), equation \eqref{eq:SD3} together with (\ref{eq:aplus0}) gives immediately
\bea
 a_{n1}^R(t)=0. \label{eq:an0}
\eea
Equation \eqref{eq:SD2} then fixes the remaining longitudinal component algebraically in terms of $a_{-1}^R$,
\bea
 a_{\ell 1}^R(t)=\frac{(N+v)\dot a_{-1}^R-\ii k(1+Nv)a_{-1}^R}{q_{}\sqrt{1-v^2}}. \label{eq:al}
\eea
Upon imposing Eqs.~\eqref{eq:aplus0}, \eqref{eq:an0}, and \eqref{eq:al}, the Lorenz condition \eqref{eq:LorenzTemporal}, the remaining self-duality condition \eqref{eq:SD1}, and the temporal Maxwell equations \eqref{eq:Ml}--\eqref{eq:Mperp} are all satisfied once the single second-order equation derived for $a_{-1}^R$  in (\ref{eq:Mperp}) is imposed. The constrained Maxwell system therefore reduces consistently to one independent complex mode function.

{\bf For $q=0$} the problem requires additional care. In this case Eq. (\ref{eq:gauges}) does not completely fix the  gauge freedom, so we need to impose another constraint that, in particular, recovers the boundary gauge $A_t(\rho=R)=A_z(\rho=R)=0$  required for the applicability of the bulk symplectic structure (\ref{symplecticfundamental}). A detailed analysis (see Appendix  \ref{residualgauge}) shows that 
\bea
 \nabla_a A^{R,a}=0\, ,\quad \ell^aA_a^R=n^a A_a^R=0\, , \label{gaugefixingq0}
\eea
completely fix the residual gauge freedom, ensure $A_t=A_z=0$ at the cylindrical boundary, and can be imposed without restricting the physical solution space.

The last two conditions in (\ref{gaugefixingq0}) produce
\bea
 a_{n1}^R(t)=a_{\ell 1}^R(t)=0. \label{eq:anaell}
\eea
After using this and Eq. (\ref{eq:radial2}), the Lorenz condition   yields
\bea
\left(1-m+|m-1|\right)a_{+1}^R(t)\rho^{|m-1|} +\left(1+m+|m+1|\right)a_{-1}^R(t)\rho^{|m+1|}=0\, ,
\eea
while the three independent self-duality conditions read
\bea
\left(1-m+|m-1|\right)a_{+1}^R(t)\rho^{|m-1|}-\left(1+m+|m+1|\right)a_{-1}^R(t)\rho^{|m+1|}&=&0\, ,\\
\rho^{|m+1|}\left[k(1+Nv)a_{-1}^R(t)+\ii(N+v)\dot a_{-1}^R(t)\right]&=&0\, ,\label{q0aminus1}\\
\rho^{|m-1|}\left[-\ii k(Nv-1)a_{+1}^R(t)+(N-v)\dot a_{+1}^R(t)\right]&=&0\, . \label{q0aplus1}
\eea
These relations immediately distinguish three sectors according to the sign of $m$.
For $m=0$ we just get the trivial solution, $a_{+1}^R(t)= a_{-1}^R(t)=0$. For $m\geq 1$ we get $a_{-1}^R(t)=0$ while $a_{+1}^R(t)$ satisfies the first-order differential equation (\ref{q0aplus1}), which can be formally integrated as
\bea
a^R_{+1}(t)=f^R_{km0}\exp\left[-ik\int^t\frac{1-Nv(t')}{N-v(t')}\,dt'\right]\, , \label{solq0aplus1}
\eea
with $f^R_{km0}$ an arbitrary constant. With this expression  the  remaining Maxwell equation \eqref{eq:Mperp} is identically satisfied.  By contrast, for $m\leq -1$ we get $a_{+1}^R(t)=0$ and $a_{-1}^R(t)$ satisfies (\ref{q0aminus1}), whose direct integration gives
\bea
a^R_{-1}(t)=f^R_{km0}\exp\left[ik\int^t\frac{1+Nv(t')}{N+v(t')}\,dt'\right]\, . \label{solq0aminus1}
\eea
Similarly, the  remaining Maxwell equation \eqref{eq:Mperp} is  verified.

%%%%%%%%%%%%%%%%%%%%%%%%%%%%%%%%%
\subsection*{Boundary condition and transverse spectrum}
%%%%%%%%%%%%%%%%%%%%%%%%%%%%%%%%%

The cylindrical wall is located at $\rho=R$. The duality-preserving boundary condition introduced in Eq.~\eqref{eq:selfdual-BC} may equivalently be written as 
\bea
 \left.F^R_{ab}\,e^{(t),a} e^{(z),b}\right|_{\rho=R}=0,  \label{eq:BC}
\eea
where the orthonormal frame is defined in Eq.~\eqref{eq:orthobasis}. Indeed, the temporal-longitudinal component in this frame differs from $F^R_{tz}$ only by a nonvanishing multiplicative factor. 

{\bf For $q\neq 0$}, substitution of the separated ansatz Eqs.~\eqref{eq:ansatz0}--\eqref{eq:radial} gives $J_m(qR)F_{BC}(t)=0$, where
\bea
F_{BC}(t)\equiv \Big\{\left[v^2(t)-1\right]\Big[ik\,a^R_{\ell 1}(t)\left(Nv(t)-1\right)-ik\,a^R_{n1}(t)\left(1+Nv(t)\right)
+\left[v(t)-N\right]\dot a^R_{\ell 1}(t)+\left[N+v(t)\right]\dot a^R_{n1}(t)\Big]\nonumber\\
+\Big[a_{\ell 1}^R(t)\left[Nv(t)-1\right]-a^R_{n1}(t)\left[1+Nv(t)\right]\Big]\dot v(t)\Big\}\, . \label{reducedBC}
\eea
After using (\ref{eq:an0}), (\ref{eq:al}) and (\ref{eq:Mperp}), this boundary condition reduces to
\bea
\frac{q}{\sqrt{2}} a^R_{-1}(t)J_m(qR)=0.
\eea
If $a^R_{-1}(t)=0$ then from (\ref{eq:al}) one  gets $a_{1\ell}^R=0$ and we end up with the trivial solution, $A_{a,km}^R=0$. Therefore, for $q\neq 0$ one has $J_m(qR)=0$. If $j_{mn}$ denotes the $n$th positive zero of $J_m$ with $n=1,2,\cdots$, the allowed transverse momenta are therefore
\bea
 q=q_{mn}=\frac{j_{mn}}{R}>0.  \label{eq:qspec}
\eea
The same $q_{mn}$ enters the $J_m$, $J_{m+1}$ and $J_{m-1}$ pieces because their relative radial dependence is fixed by Maxwell's equations and the Bessel recurrences.

{\bf For $q=0$}, the ansatz \eqref{eq:ansatz0} with \eqref{eq:radial0} and \eqref{eq:radial2}  gives $\rho^{|m|}F_{BC}(t)=0$, with $F_{BC}(t)$ given again in (\ref{reducedBC}). For the gauge fixing (\ref{gaugefixingq0}), $F_{BC}(t)=0$ identically. Hence, there are no restrictions on the $q=0$ modes.

%%%%%%%%%%%%%%%%%%%%%%%%%%%%%%%%
\subsection*{Closed form expression for the right-handed modes}
%%%%%%%%%%%%%%%%%%%%%%%%%%%%%%%%

{\bf For $q\neq 0$} let us redefine $f^R_{kmn}(t)\equiv a_{-1}^R(t)$. Combining \eqref{eq:radial}, \eqref{eq:aplus0}, \eqref{eq:an0}, and \eqref{eq:al}, the right-handed potential takes the compact form
\bea
 \boxed{ A_{a,kmn}^R=e^{-\ii(kz+m\phi)} \left[ f^R_{kmn}(t)J_{m+1}(q_{mn}\rho)\,\bar m_a +\frac{(N+v)\dot f_{kmn}^R-\ii k(1+Nv)f_{kmn}^R}{q_{mn}\sqrt{1-v^2}} J_m(q_{mn}\rho)\,\ell_a \right],} \label{eq:ARfinal}
\eea
up to an overall normalization and with the tetrad convention specified above.  Equation \eqref{eq:ARfinal} is the direct moving-dielectric counterpart of Eq.~(74) of \cite{mq48-3qmz}: the physical transverse degrees of freedom are carried by the $J_{m+1}\bar m_a$ term, while the $J_m\ell_a$ contribution is an artifact  of imposing the Lorentz condition, with no physical content. Specifically, this term can be written as $ \ell_a\, \mathcal L_n\phi $, where $\phi\sim f^R_{kmn}(t)e^{-\ii(kz+m\phi)}J_{m}(q_{mn}\rho)$ satisfies the Klein-Gordon equation $\Box\phi=0$.  A detailed calculation shows that this term vanishes in the symplectic structure \cite{mq48-3qmz}.

Notice also that the  $J_m\ell_a$ term is the only contribution to the temporal and longitudinal components of the potential. Since $J_m(q_{mn}R)=0$, Eq.~\eqref{eq:ARfinal} therefore satisfies  $A_t^R\big|_{\rho=R} =A_z^R\big|_{\rho=R}=0$, as anticipated above. The modes thus lie automatically in the boundary gauge (\ref{eq:boundary-gauge-R}) used in the construction and simplification of the symplectic structure.

The  remaining independent Maxwell equation  determines the evolution of $f_{kmn}^R(t)$:
\begin{align}
 \ddot f_{kmn}^R={1\over(N^2-v^2)(v^2-1)}\Big\{& (v^2-1)\big[-(k^2+q_{mn}^2)+(k^2N^2+q_{mn}^2)v^2\big]f_{kmn}^R \nonumber\\  &+2\ii k(N^2-1)v(v^2-1)\dot f_{kmn}^R -\ii(N^2-1)\big[kf_{kmn}^R(1+v^2)+2\ii v\dot f_{kmn}^R\big]\dot v \Big\}. \label{eq:fraw}
\end{align}
Equivalently,
\bea
 \ddot f_{kmn}^R+P(t)\dot f_{kmn}^R+Q(t)f_{kmn}^R=0,\label{eq:PQ}
\eea
with
\begin{align}
 P(t)&=-\frac{2(N^2-1)v}{N^2-v^2} \left(\ii k-\frac{\dot v}{1-v^2}\right),\label{eq:P}\\
 Q(t)&=\frac{(k^2+q_{mn}^2)-(k^2N^2+q_{mn}^2)v^2}{N^2-v^2} -\ii k\frac{(N^2-1)(1+v^2)\dot v}{(N^2-v^2)(1-v^2)}.\label{eq:Q}
\end{align}

At early times, when the dielectric is at rest, $v=0$, this equation reduces to
\bea
 \ddot f_{kmn}^R+\frac{k^2+q_{mn}^2}{N^2}f_{kmn}^R=0,  \qquad \omega_{h kmn}^{\rm in}=\frac{h\sqrt{k^2+q_{mn}^2}}{N}, \quad h=\pm 1, \label{inmodes}
\eea
with two linearly independent solutions $f_{hkmn}^R\sim e^{-i \omega_{h kmn}^{\rm in} t}$ labelled by $h=\pm 1$. The $q_{mn}\neq 0$ term can therefore be regarded as an effective mass for the modes confined in the waveguide. These stationary solutions satisfy
\bea
\mathcal L_{\partial_t} A_{a,hkmn}^R=-i \omega^{\rm in}_{hkmn}A_{a,hkmn}^R \label{indefinitionmodes}
\eea
 with respect to the laboratory frame's 4-velocity $\partial_t$. This will be used below to define the IN vacuum. 

At late times, when $v$ approaches a constant value, stationary
solutions $f\propto e^{-\ii\omega t}$ obey
\bea
 (N^2-v^2)\omega^2+2k(N^2-1)v\omega -k^2(1-N^2v^2)-q_{mn}^2(1-v^2)=0. \label{eq:disp}
\eea
Solving the quadratic equation gives the two branches
\bea
  \omega^{\rm out}_{hkmn}= \frac{-k(N^2-1)v +h\sqrt{(1-v^2)\left[N^2(1-v^2)k^2+(N^2-v^2)q_{mn}^2\right]}} {N^2-v^2}, \qquad h=\pm1 .\label{eq:omega-explicit}
\eea
The sign of the laboratory frequency $\omega^{\rm out}_{hkmn}$ need not coincide with $h$, because of the
Doppler shift associated with the motion of the dielectric. However, the frequency measured by observers comoving with the dielectric is instead
determined by $\omega^{\rm out}_{hkmn}+kv$. Specifically, on the corresponding stationary modes $f^R_{hkmn}\propto e^{-\ii\omega^{\rm out}_{hkmn} t}$, the Lie derivative with respect to the dielectric's 4-velocity reads 
\bea
\mathcal L_u A_{a,hkmn}^R=-i\gamma( \omega^{\rm out}_{hkmn}+k v)A_{a,hkmn}^R, \label{outdefinitionmodes}
\eea
and, for $q_{mn}>0$ and $|v|<1$, one finds ${\rm sign}\left( \omega^{\rm out}_{hkmn}+kv \right) =h$.  The label $h=\pm1$ therefore distinguishes positive- and negative-frequency OUT solutions with respect to the dielectric rest frame. This observation will be used below in defining the OUT vacuum.

As a last remark, the right-handed modes (\ref{eq:ARfinal}) satisfy the useful orthogonality relation
\bea \label{ortho}
\int_{\mathbb{R}} d z \int_{0}^{2 \pi} d \phi \int_{0}^{R} d \rho\,  \rho\,  \overline{A_{k m n}^{R,a}} A_{a,  k^{\prime} m^{\prime} n^{\prime}}^{R}=2 \pi^{2} R^2 J_{m+1}\left(j_{m n}\right)^{2} \delta_{n, n^{\prime}} \delta_{m, m^{\prime}} \delta\left(k-k^{\prime}\right)|f_{kmn}^R(t)|^2\, ,
\eea
which follows from the Bessel  identity $\int_{0}^{1} d x\, x\, J_{m \pm 1}\left(j_{m n} x\right) J_{m \pm 1}\left(j_{m n^{\prime}} x\right)=\delta_{n n^{\prime}} \frac{J_{m+1}^{2}\left(j_{m n}\right)}{2}$ together with the Fourier orthogonality relations in $z$ and $\phi$. This identity will be useful below when evaluating the symplectic product and fixing the normalization of the field modes.

{\bf For $q=0$},  we combine \eqref{eq:radial0} and \eqref{eq:radial2} with the solution found in \eqref{solq0aplus1} and  \eqref{solq0aminus1}, to write the right-handed potential (\ref{eq:ansatz0}) as
\bea
 \boxed{ A_{a,km0}^R= f^R_{km0}(t)e^{-\ii(kz+m\phi)}(\rho/R)^{|m|-1}\left[   \Theta(-m)\, \bar m_a +   \Theta(m)\, m_a\right]}\, , \label{eq:ARfinalq0}
\eea
where $\Theta(x)$ is the Heaviside Theta function, and we defined 
\bea
\boxed{f^R_{km0}(t):=N^R_{km0}e^{-i \,{\rm sign}\, (mk)\, |k|\int^t\frac{1-{\rm sign}\, m\, Nv(t')}{N-{\rm sign}\, m\,v(t')}\,dt'}\, .}
\eea
Notice that, for $m<0$, this $f^R_{km0}(t)$ makes the second term in (\ref{eq:ARfinal}) to vanish. Since $\lim_{q\to 0} J_{m+1}(q\rho)/q^{-m-1}\sim \rho^{-m-1}$, (\ref{eq:ARfinalq0})  for $m<0$ can be regarded as  Eq. (\ref{eq:ARfinal}) in the massless $q\to 0$ limit. 

For constant velocity, the oscillation frequency of these modes coincides with the $h={\rm sign}\, (km)$ branch of (\ref{eq:omega-explicit}) if $q_{mn}$ taken to  $0$. This solution can then be regarded as a ``massless'' mode with linear dispersion relation $\omega(k)\propto k$. By defining the two linearly independent modes 
\bea
A_{a,h|k|m0}^R&\sim& e^{-\ii \int^t \omega_{hkm0}(t')dt'} e^{-\ii (h \,{\rm sign}\, m\, |k|z+m\phi)}(\rho/R)^{|m|-1}\left[   \Theta(-m)\, \bar m_a +   \Theta(m)\, m_a\right] \, , \quad  h=\pm 1\, ,\nonumber \\
&& \omega_{hkm0}(t)=h|k|\frac{1-{\rm sign}\, m\, Nv(t')}{N-{\rm sign}\, m\,v(t')}\, , \label{ARq0minus}
\eea
with $\omega^{\rm in}_{hkm0}:=h\frac{|k|}{N}$ at early times and $\omega^{\rm out}_{hkm0}:=h|k|\frac{1-{\rm sign}\, m\, Nv}{N-{\rm sign}\, m\,v}$ at late times, equations (\ref{indefinitionmodes}) and (\ref{outdefinitionmodes}) can be extended to include (\ref{eq:ARfinalq0}) for the label $n=0$.   We also have the properties  ${\rm sign}\, \omega^{\rm in}_{hkm0} =h$ and ${\rm sign}\left( \omega^{\rm out}_{hkm0}+h \, {\rm sign}\, m \, |k|v \right) =h$.

Let us denote by $A_{k m n}^{R,a}$  the modes (\ref{eq:ARfinal}) for $n>0$ and the modes (\ref{eq:ARfinalq0}) for $n=0$,  and similarly with the function $f^R_{kmn}(t)$. Taking into account the Bessel identity  $\int_{0}^{1} d x\, x\, J_{m + 1}\left(j_{m n} x\right)x^{-m-1} =\frac{q^m2^{-m}\Gamma(m+1)^{-1} -J_m(j_{m n})}{j_{m n}}=0$ for $m\leq -1$, the orthogonality property (\ref{ortho}) also admits a natural generalization to
\bea \label{ortho2}
\int_{\mathbb{R}} d z \int_{0}^{2 \pi} d \phi \int_{0}^{R} d \rho\,  \rho\,  \overline{A_{k m n}^{R,a}} A_{a,  k^{\prime} m^{\prime} n^{\prime}}^{R}&=&2 \pi^{2} R^2  |\tilde f_{kmn}^R(t)|^2 \delta_{n, n^{\prime}} \delta_{m, m^{\prime}} \delta\left(k-k^{\prime}\right)\, ,
\eea
where $\tilde f_{kmn}^R(t)=f_{kmn}^R(t) J_{m+1}({ j}_{m n})$ for $n>0$ and $\tilde f_{km0}^R(t)=f^R_{km0}(t)\frac{1}{\sqrt{|m|}}$.

%%%%%%%%%%%%%%%%%%%%%%%%%%%%%%%%%
\subsection*{Mapping to a cosmological mode equation}
%%%%%%%%%%%%%%%%%%%%%%%%%%%%%%%%%

The dynamical equation \eqref{eq:PQ} admits a much more transparent form. We first eliminate its first-derivative term through the Liouville transformation
\bea
 f_{kmn}^R(t)=\exp\left[-\frac12\int^t P(t')\dd t'\right]\psi_{kmn}^R(t).
\eea
The required integral is
\bea
 \int^tP\dd t' =-2\ii k(N^2-1)\int^t\frac{v(t')}{N^2-v(t')^2}\dd t' -\log\!\left(\frac{1-v^2}{N^2-v^2}\right)+\mathrm{const},
\eea
so that the irrelevant constant may be absorbed into the normalization and
\bea
 f_{kmn}^R=\sqrt{\frac{1-v^2}{N^2-v^2}}\exp\left[\ii k(N^2-1)\int^t\frac{v(t')}{N^2-v(t')^2}\dd t'\right]\psi_{kmn}^R.\label{eq:liouville}
\eea
Then equation  (\ref{eq:PQ}) reduces to
\bea
 \ddot\psi_{kmn}^R+\Omega_{\rm eff}^2(t)\psi_{kmn}^R=0, \label{neweq}
\eea
where all imaginary terms cancel and
\bea
 \Omega_{\rm eff}^2= \frac{N^2(1-v^2)^2}{(N^2-v^2)^2}k^2+\frac{1-v^2}{N^2-v^2}q_{mn}^2 -\frac{(N^2-1)v}{(N^2-v^2)(1-v^2)}\ddot v+\frac{(N^2-1)\left[3v^4-N^2(1+2v^2)\right]} {(N^2-v^2)^2(1-v^2)^2}\dot v^{\,2}. \label{eq:OmegaV}
\eea
To  simplify the structure of $ \Omega_{\rm eff}^2$, it is convenient to introduce the optical variable of  Equation (\ref{eq:rdefcosmo}). A direct substitution gives the compact identity
\bea
 \Omega_{\rm eff}^2=N^2k^2r^2+q_{mn}^2r +\frac{\ddot r}{2r}-\frac34\left(\frac{\dot r}{r}\right)^2. \label{eq:OmegaR}
\eea
The connection with the effective cosmological geometry discussed in Sec.~\ref{effectiveBianchi} now becomes manifest. Introducing the optical conformal time $\eta$ by (\ref{eq:rzeta})  and rescaling the mode variable as
\bea
 \psi_{kmn}^R=r^{-1/2}\chi_{kmn}^R\, ,
\eea
all derivative terms in Eq.~\eqref{eq:OmegaR} cancel. Denoting derivatives with respect to $\eta$ by primes, the mode equation (\ref{neweq}) becomes
\bea
  \chi''^R_{kmn}+\left[N^2k^2+\frac{q_{mn}^2}{r(\eta)}\right]\chi_{kmn}^R=0. \label{eq:FLRWmode}
\eea
In terms of the effective scale factor introduced in Eq.~\eqref{eq:cosmoscalefactor}, this takes the particularly simple form
\bea
 \boxed{\chi''^R_{kmn}+\big[(Nk)^2+q_{mn}^2a^2(\eta)\big]\chi_{kmn}^R=0.} \label{eq:scalar}
\eea
This is formally identical to the conformal-time mode equation of a massive conformally coupled scalar field in a spatially flat $1+1$-dimensional FLRW spacetime, under the identifications
\bea
 K\leftrightarrow Nk,\qquad m_{\rm eff}/\hbar \leftrightarrow q_{mn}.
\eea
The discrete transverse waveguide momentum therefore plays the role of an effective scalar mass. This correspondence makes the exactly solvable models familiar from cosmological particle creation directly applicable to the present dielectric problem.

The successive field redefinitions simplify further when combined. From Eq.~\eqref{eq:liouville},
\bea
 f_{kmn}^R(t)=\sqrt{r(t)}\,e^{\ii\Theta_k(t)}\psi_{kmn}^R(t), \qquad \Theta_k(t)=k(N^2-1)\int^t\frac{v(t')}{N^2-v(t')^2}\dd t',
\eea
while the FLRW redefinition is $\psi_{kmn}^R=r^{-1/2}\chi_{kmn}^R$. The two real prefactors therefore cancel exactly, leaving the particularly simple relation
\bea
 \boxed{f_{kmn}^R(t)=e^{\ii\Theta_k(t)}\,\chi_{kmn}^R \big(\eta(t)\big), \qquad \eta(t)=\int^t r(t')\dd t'.} \label{eq:fchi}
\eea
Equivalently, using $\dd\eta=r\,\dd t$ and $r=(1-v^2)/(N^2-v^2)$, the phase can be written directly in conformal time as
\bea
  \Theta_k(\eta)=k(N^2-1)\int^{\eta}\frac{v(\eta')}{1-v(\eta')^2}\dd\eta'. \label{eq:ThetaEta}
\eea

%%%%%%%%%%%%%%%%%%%%%%%%%%%%%%%%%
\subsection*{Closed form expression for the left-handed modes}
%%%%%%%%%%%%%%%%%%%%%%%%%%%%%%%%%

Given a right-handed solution $A_a^R$ of the Maxwell equations, the corresponding left-handed solution is simply obtained by complex conjugation. The reality condition for the electromagnetic field, $\overline{A^L_a(x)}=A_a^R(x)$, implies, at the level of the modes (\ref{eq:ARfinal}):
\bea
\overline{A_{a,-k-mn}^L}=A_{a,kmn}^R \label{realitycondition}\, .
\eea

Using the Bessel identity $J_{-p}(x)=(-1)^pJ_p(x)$ for integer $p$,  the left-handed mode with definite longitudinal and angular momenta $k$ and $m$ can therefore be written as
\bea
 \boxed{ A_{a,kmn}^L=e^{-\ii(kz+m\phi)} \left[ f^L_{kmn}(t)J_{m-1}(q_{mn}\rho)\, m_a -\frac{(N+v)\dot f^L_{kmn}-\ii k(1+Nv)f^L_{kmn}}{q_{mn}\sqrt{1-v^2}} J_m(q_{mn}\rho)\,\ell_a \right],} \label{eq:ALfinal}
\eea
where $f^L_{kmn}=(-1)^{m-1}\overline{f^R_{-k-mn}}$. Equation~\eqref{eq:ALfinal} solves the source-free Maxwell equations $\nabla_a\nabla^aA^L_b-R_{ba}A^{L,a}-\nabla_b\nabla_a A^{L,a}=0$ in the gauge $ \nabla_a A^{L,a}=0$, $m^aA_a^L=0$, and its field strength satisfies the anti-self-duality condition $ F^L_{ab}=\frac{\ii}{2}\epsilon_{ab}{}^{cd}F^L_{cd}$. The remaining scalar admits the same reduction as in the right-handed sector,
\bea
f^L_{kmn}(t)=e^{\ii\Theta_k(t)}\,\chi^L_{kmn} \big(\eta(t)\big)\, ,
\eea
where $\chi^L_{kmn}=(-1)^{m-1}\overline{\chi^R_{-k-mn}}$ satisfies the same evolution equation (\ref{eq:scalar}). Thus the two chiral sectors have identical scalar dynamics and are related entirely by the reality condition.

{\bf For $q=0$} the right-handed  modes given by (\ref{eq:ARfinalq0}) become the left-handed  modes 
\bea
 \boxed{  A_{a,km0}^L= f^L_{km0}(t)e^{-\ii(kz+m\phi)}(\rho/R)^{|m|-1}\left[   \Theta(-m)\, \bar m_a +   \Theta(m)\, m_a\right]}\, , \label{solALq0}
\eea
with $f^L_{km0}(t)=\overline{f^R_{-k,-m,0}(t)}$. Again, the extra  $m>0$ modes can be regarded as the massless limit $q\to 0$ of Eq. (\ref{eq:ALfinal}). The two linearly independent modes can be taken as
\bea
A_{a,h|k|m0}^L&\sim& e^{-\ii \int^t \omega^L_{hkm0}(t')dt'} e^{-\ii (h \,{\rm sign}\, m\, |k|z+m\phi)}(\rho/R)^{|m|-1}\left[   \Theta(-m)\, \bar m_a +   \Theta(m)\, m_a\right] \, , \quad  h=\pm 1\, ,\nonumber \\
&& \omega^L_{hkm0}(t)=-h|k|\frac{1+{\rm sign}\, m\, Nv(t')}{N+{\rm sign}\, m\,v(t')}\, , \label{ALq0minus}
\eea
which satisfy $\overline{A_{a,-h,-|k|,-m,0}^L}=A_{a,h|k|m0}^R$ and $\omega^L_{-h,-|k|,-m,0}=- \omega_{hkm0}$ given in (\ref{ARq0minus}).

Using (\ref{realitycondition}), the left-handed modes (\ref{eq:ALfinal}) and (\ref{solALq0}) satisfy the analogous orthogonality relation to (\ref{ortho2}),
\bea \label{orthoL}
\int_{\mathbb{R}} d z \int_{0}^{2 \pi} d \phi \int_{0}^{R} d \rho\,  \rho\,  \overline{A_{k m n}^{L,a}} A_{a,  k^{\prime} m^{\prime} n^{\prime}}^{L}=2 \pi^{2} R^2  \delta_{n, n^{\prime}} \delta_{m, m^{\prime}} \delta\left(k-k^{\prime}\right)|\tilde f_{kmn}^L(t)|^2\, ,
\eea
where $\tilde f_{kmn}^L(t)=f_{kmn}^L J_{m-1}( j_{m n})$ for $n>0$ and $\tilde f_{km0}^L(t)=\frac{f^L_{km0}(t)}{\sqrt{|m|}}$.

%%%%%%%%%%%%%%%%%%%%%
\subsection*{An analytically solvable model}
%%%%%%%%%%%%%%%%%%%%%

To study later the phenomenon of photon pair creation, we assume the dielectric waveguide is asymptotically inertial:
\bea
v(t)\longrightarrow0 \quad (t\to-\infty), \qquad v(t)\longrightarrow v_1 \quad (t\to+\infty). \label{eq:asymptoticv}
\eea
In the geometric Gordon description, this is equivalent to assuming that the spacetime background is asymptotically flat at both early and late times, which ensures a well-defined notion of particles asymptotically. 

A particularly convenient choice is to prescribe the effective scale factor rather than $v(t)$ directly:
\bea
 a^2(\eta)=A+B\tanh(\sigma\eta), \label{eq:tanhA}
\eea
where $\sigma>0$. For an interpolation from rest to a final velocity $v_1$, the asymptotic values of Eq.~\eqref{eq:cosmoscalefactor} are 
\begin{align}
 a_{\rm in}^2&=N^2,\\
 a_{\rm out}^2&=\frac{N^2-v_1^2}{1-v_1^2},
 \end{align}
 and hence
 \begin{align}
 A&=\frac{a_{\rm in}^2+a_{\rm out}^2}{2},\qquad
 B=\frac{a_{\rm out}^2-a_{\rm in}^2}{2}=\frac{v_1^2(N^2-1)}{2(1-v_1^2)}.
\end{align}
The velocity profile is then obtained parametrically by inverting (\ref{eq:cosmoscalefactor}),
\bea
  v^2(\eta)=\frac{a^2(\eta)-N^2}{a^2(\eta)-1},\label{eq:veta}
\eea
and, since $\dd t=a^2\dd\eta$, one can find
\bea
  t(\eta)=A\eta+\frac{B}{\sigma}\log\cosh(\sigma\eta)+\mathrm{const}. \label{eq:teta}
\eea
For $N>1$, $1>v_1>0$, one has $B>0$, $\dd t/\dd\eta=a^2>A-B=a_{\rm in}^2>0$, and $\dd(v^2)/\dd(a^2)=(N^2-1)/(a^2-1)^2>0$.  Hence the resulting physical profile $v(t)$ is smooth and monotonic, with
\bea
 v(-\infty)=0,\qquad v(+\infty)=v_1.
\eea
With the choice \eqref{eq:tanhA}, Eq.~\eqref{eq:scalar} has frequency squared linear in $\tanh(\sigma\eta)$,
\bea
 \chi''^R_{kmn}+\left[(Nk)^2+q_{mn}^2A+q_{mn}^2B\tanh(\sigma\eta)\right]\chi_{kmn}^R=0\, . \label{conformaleq}
\eea
Its asymptotic conformal-time frequencies at early and late times are, respectively,
\bea
\Omega_{kmn}^{\rm in}=\sqrt{N^2k^2+q_{mn}^2(A-B)}, \qquad \Omega_{kmn}^{\rm out}=\sqrt{N^2k^2+q_{mn}^2(A+B)}. \label{effectivefrequencies}
\eea
For brevity, let us consider the shorthand notation $I=(k,m,n)\in \mathbb R\times \mathbb Z\times \mathbb N$. Introducing the auxiliary variables
\bea
z=\frac{1+\tanh(\sigma\eta)}{2},\qquad\lambda_I=-\frac{\ii\Omega_{I}^{\rm in}}{2\sigma},\qquad\nu_I=+\frac{\ii\Omega_{I}^{\rm out}}{2\sigma}, \label{eq:zlamnu}
\eea
and writing
\bea
\chi_{I}^R=z^{\lambda_I}(1-z)^{\nu_I}F_{I}^R,
\eea
reduces Eq.~\eqref{conformaleq} to the Gauss hypergeometric equation  \cite{Birrell:1982ix},
\bea
z(1-z)F''^R_{I}+\left[ 1+2\lambda_I -2(\lambda_I+\nu_I+1)z \right]F'^R_{I} -(\lambda_I+\nu_I)(\lambda_I+\nu_I+1)F^R_{I}=0. \label{eq:hypereq}
\eea
For each $I=(k,m,n)$ this equation admits two linearly independent solutions. The solution that behaves as a positive-frequency IN mode, i.e. $\chi_{I}^R(\eta)\sim e^{-i \Omega_{I}^{\rm in} \eta}$ at early times $\eta\to -\infty$, can be written, up to an overall normalization, as
\bea
\chi_{I}^R(\eta) =N^{\rm in}_{I} z(\eta)^{\lambda_I}(1-z(\eta))^{\nu_I}\,{}_2F_1\left(\lambda_I+\nu_I,\,\lambda_I+\nu_I+1;\,1+2\lambda_I;\, z(\eta)\right). \label{eq:hyperinsolution}
\eea
The asymptotic value can be checked by noticing $z(\eta)=\frac{1}{1+e^{-2\sigma \eta}}$ and therefore $\log z \sim 2\sigma \eta$ for $\eta\to -\infty$; while $(1-z)^{\nu_I}\rightarrow1$ and the hypergeometric function approaches unity. The normalization $N^{\rm in}$ will be fixed below using the symplectic product.

%%%%%%%%%%%%%%%%%%%%%%%%%%%%
\section{Quantization and particle creation}
\label{quantization}
%%%%%%%%%%%%%%%%%%%%%%%%%%%%

The time-dependent motion of the dielectric introduces two asymptotically stationary regimes, each providing a natural notion of positive frequency for the electromagnetic field. In this section, we construct the corresponding IN and OUT Fock representations within the covariant phase space of self-dual Maxwell solutions satisfying the waveguide boundary conditions. This requires identifying a suitable space of admissible classical configurations and introducing complex structures compatible with the symplectic form \cite{Ashtekar1975zn}. Although the underlying symplectic structure is preserved by the evolution, the two asymptotic frequency splittings need not coincide, leading to particle creation.

%%%%%%%%%%%%%%
\subsection*{Covariant phase space}
%%%%%%%%%%%%%%

After  gauge fixing, the  right-handed covariant phase space (\ref{eq:solution-space}) reduces to\footnote{This gauge choice provides a unified, mode-independent formulation of the gauge conditions introduced in Sec. \ref{sec:classicalsolutions} (see Appendix \ref{residualgauge}).}
\bea
 \Gamma_R=\left\{A^R\in\Lambda^1(M)\ \middle|\ F^+=dA^R,\quad\star F^+=-iF^+,\quad F^+_{tz}\big|_{\partial M}=0, \quad \nabla_{a} A^{R, a}=\ell^a A_a^R=\left. n^a A_a^R\right |_{\partial M}=0, \quad E[A^R]<\infty \right\},  \label{GammaR}
\eea
where $E[A^R]=\int_{\Sigma_0} T_{a b} e^{(t),a} e^{(t),b} d \Sigma$, with $T_{a b}=F_{(a \mid c}^{+} \overline{F_{b)}^{+, c}}=\frac{1}{2}\left[F_{a c} F_{b}^{c}+{ }^{*} F_{a c}{ }^{*} F_{b}^{c}\right]$ the electromagnetic stress-energy tensor  and $\Sigma_0$  a Cauchy hypersurface in the asymptotic early-time region, where the dielectric is at rest. The condition $E[A^R]<\infty$ restricts the phase space to finite-energy classical configurations propagating inside the waveguide. In particular, it excludes infinitely extended monochromatic solutions as individual phase-space elements, while allowing their use as generalized basis modes in wave-packet expansions.

Any self-dual  solution $A_a^R\in \Gamma_R$  can be expanded in the basis (\ref{eq:ARfinal}) and (\ref{ARq0minus}). For fixed $I=(k,m,n)$ with $n>0$, let $\chi^R_{1I}$ and $\chi^R_{-1I}$ denote two linearly independent solutions of (\ref{eq:scalar}), and let the corresponding vector solutions obtained through  (\ref{eq:fchi}) be $A^R_{a,hI}$. Then 
\bea
A^R_a&=& \sum_{h=\pm 1}\sum_I  \, z_{h I}^{R}A_{a,hI}^R=\sum_I\left[ z_{1 I}^{R}A_{a,1I}^R+ \overline{ z_{1 I}^{L}} \, \overline{ A_{a,1I}^L} \right]   \label{ARb2}\, ,
\eea
where 
\bea
\sum_I\equiv \sum_{n=1}^{\infty} \sum_{m=-\infty}^{\infty}\int_{-\infty}^{\infty} dk+ \sum_{m=-\infty}^{\infty}\int_{-\infty}^{\infty} d|k|\, , \quad  I=(k,m,n)\in \mathbb R\times \mathbb Z\times \mathbb N \, \cup \mathbb R^+\times \mathbb Z\times \{0\}\, .
\eea
In this expansion $z^R_{hI}$ are complex mode amplitudes, with $z^R_{hkm0}\propto\Theta(|k|)$.  The last equality in (\ref{ARb2}) follows from the relation between the right- and left-handed modes  (\ref{realitycondition}) together with the  convention $\chi^L_{hI}=\overline{\chi_{-h\tilde I}^R}$ with  $\tilde I=(-k,-m,n)$ for $n>0$ and $\tilde I=(-|k|,-m,0)$. We have also introduced the new coefficients  $z_{h I}^{L}:=\overline{z_{-h \tilde I}^{R}}$. The label ``L'' is a convenient parametrization of the amplitudes associated with the opposite frequency sector. In particular, the anti-self-dual potential, obtained by complex conjugating $A_a^R$, takes the form
\bea\label{ALb2}
A^L_a=\sum_I\left[ z_{1 I}^{L}A_{a,1I}^L+ \overline{ z_{1 I}^{R}} \, \overline{ A_{a,1I}^R} \right]  = \sum_{h=\pm 1}\sum_I  \, z_{h I}^{L}A_{a,hI}^L \, .
\eea
Consequently, any classical electromagnetic configuration in our model is completely determined by the right-handed amplitudes $z^R_{hI}$, with the left-handed ones fixed by complex conjugation.

The right-handed phase space (\ref{GammaR}) can therefore be identified with the real vector space spanned by the (complex) basis elements $\left\{A^{R}_{a,hI}(x)\right\}$. As shown in (\ref{ARb2}), each element is parametrized by the Bargmann-Segal coordinates $\{z^R_{1I},z^L_{1I}\}_{I\in\mathbb  R\times \mathbb Z \times \mathbb N^*}$, assumed to decay sufficiently fast for large $|k|, |m|, n$. More precisely, the finite-energy condition imposes a weighted integrability requirement on these coefficients:
 \bea
 \Gamma_R=\left\{ (\{ z_{1I}^R\}, \{z_{1I}^L\}) \, /\, \sum_I  C_{I}(|z_{1I}^R|^2 + |z_{1I}^L|^2)<\infty \right\}\, , \label{GammaR2}
\eea
where the positive weights $C_{I}$  depend on the normalization of the basis modes, and will be fixed below. The condition $E[A^R]<\infty$ in (\ref{GammaR}) will be good enough to ensure sufficient rapid decay of  the Fourier coefficients $(\{z_{1I}^R\}, \{z_{1I}^L\})$ for the convergence of sums and integrals.

The reduced phase space $\Gamma_R$ is endowed with the symplectic structure derived in Eq.~(\ref{symplecticfundamental}) of Sec. II:
\bea \label{sympR}
\Omega(A^R_1,A^R_2)  =\frac{N}{\mu} \int_\Sigma d\Sigma \, {\rm Re} \, (\overline{A_1^R}  H^R_2-A_2^R  \overline{H^R_1})\in \mathbb R\, , 
\eea
where $H^R_a=T^bF^+_{ba}$ and $n^a$ denotes the future-directed unit normal to the Cauchy hypersurface $\Sigma$. This bilinear form is real, antisymmetric ($\Omega(A^R_1,A^R_2)=-\Omega(A^R_2,A^R_1)$)  and independent of the Cauchy hypersurface. On the reduced phase space, the expression can be simplified using Cartan's identity:
\bea
 \overline{A^{R,a}_1} n^bF^+_{2, ba}- A^{R,a}_2 n^b \overline{F^+_{1, ba}}&=&-\overline{A^{R,a}_1} \nabla_a(n\cdot A^R_2)+\overline{A^{R,a}_1} \Lie_n A^R_{2, a}+ {A^{R,a}_2} \nabla_a(n\cdot \overline{A^R_1})-{A^{R,a}_2} \Lie_n \overline{A^R_{1, a}} \nonumber\\
&=& -\nabla_a( \overline{A^{R,a}_1} n\cdot A^R_2-{A^{R,a}_2}n\cdot \overline{A^R_1})+\overline{A^{R,a}_1} \Lie_n A^R_{2, a} -{A^{R,a}_2} \Lie_n \overline{A^R_{1, a}}\, ,
\eea
where in the second line we applied the Lorenz gauge condition (\ref{eq:gauges}). The first contribution is just a total (spatial) divergence. On the other hand, the unit normal in our problem can be written as
\begin{equation}
 n^a=\alpha(\partial_t)^a+\beta(\partial_z)^a,
\end{equation}
with time-dependent $\alpha,\beta$.  Hence $n\cdot A^R=\alpha A^R_t+\beta A^R_z$, which vanishes at the cylindrical boundary (recall the discussion below Eq. (\ref{eq:ARfinal})).  Therefore,  the symplectic form yields
\bea
\Omega(A^R_1,A^R_2)  =\frac{N}{\mu} \int_\Sigma d\Sigma \, {\rm Re} \, (\overline{A^{R,a}_1} \Lie_n A^R_{2, a} -{A^{R,a}_2} \Lie_n \overline{A^R_{1, a}}) \label{finalOmega}\, .
\eea

The construction of a Fock representation requires choosing a real-linear complex structure $J:\Gamma_R\to\Gamma_R$ satisfying $J^2=-\mathbb I$, together with the compatibility and positivity conditions
\bea
\Omega(JA^R_1,JA^R_2)=\Omega(A^R_1,A^R_2),\qquad\Omega(A^R,JA^R)>0\quad(A^R\neq0).\label{eq:Jcompatibility}
\eea
Such a structure equips the covariant phase space $(\Gamma_R,\Omega)$ with the positive Hermitian inner product
\bea
\langle A^R_1,A^R_2\rangle_J=\frac{1}{2\hbar}[\Omega(A^R_1,JA^R_2)+i\Omega(A^R_1,A^R_2)]\, ,
\label{eq:HermitianJ}
\eea
Indeed, the conditions (\ref{eq:Jcompatibility}) imply $\langle A^R_1,A^R_2\rangle_J =\overline{ \langle A^R_2,A^R_1\rangle_J}$, $\langle A^R,A^R\rangle_J >0$ and 
\bea
\langle  A^R_1,  (a+b J)A^R_2 \rangle_J  = a \langle A^R_1, A^R_2\rangle + i b \langle A^R_1, A^R_2\rangle \, ,\label{antilinearity}
\eea
for any pair of real numbers $a,b$.  The completion with respect to this inner product defines the corresponding one-particle Hilbert space.  
 
A standard recipe to get such $J$ is to split each solution of our covariant phase space into a positive and negative-frequency part.  In the present setting, the two asymptotically stationary regions provide two natural positive-frequency decompositions and, accordingly, two distinguished choices of complex structure.

%%%%%%%%%%%%%%
\subsection*{Early time quantization}
%%%%%%%%%%%%%%

In the asymptotic past the dielectric is at rest and the Gordon metric (\ref{eq:Gordonlabmetric})  reduces essentially to the flat Minkowski metric in standard coordinates,
\bea
\dd s^2|_{t\to -\infty}\sim -\frac{1}{N^2}\dd t^2+\dd z^2+\dd\rho^2+\rho^2\dd\phi^2\, . \label{earlytimemetric}
\eea
The natural spacelike Cauchy slices  in (\ref{finalOmega}) are $\Sigma_{t_0}=\{t=t_0\}$, which have future-directed unit normal $T^b=-\frac{g^{bc}}{\sqrt{-\nabla_a t\nabla^a t}}\nabla_c t=N(\partial_t)^b$. This is a killing vector field (KVF) in this stationary region. For each $A_a^R\in \Gamma_R$, we   can decompose  $A^R=A_{+}^R+A_{-}^R$ as in (\ref{ARb2}),  with
\bea
A_{+}^R&=&\sum_I  z_{1 I}^{R, \rm in}A_{a,1I}^{R, \rm in}\, , \label{positivepart}\\
A_-^R&=&\sum_I z_{-1 I}^{R, \rm in}A_{a,-1I}^{R, \rm in} \, ,\label{negativepart}
\eea
and choose the IN basis of vectors such that
\bea
\left. \mathcal L_{\partial_t} A_{a,hI}^{R,\rm in}\right|_{t\to -\infty}&\sim &-i\omega^{\rm in}_{hI} \left. A_{a,hI}^{R,\rm in}\right |_{t\to -\infty} \label{indefinition}\, ,
\eea
where $\omega^{\rm in}_{hI}$ for $I=(k,m,n>0)$ is given in (\ref{inmodes}) and  its extension to $I=(k,m,0)$ is below Eq. (\ref{ARq0minus}).  The label $h=\pm1$   distinguishes then positive- and negative-frequency IN solutions with respect to the laboratory rest frame.   

This splitting defines the real-linear map  $J_{\rm in}: \Gamma_R \to \Gamma_R$  by $J_{\rm in}A^R_\pm=\pm i A^R_\pm$, so that $J_{\rm in}A^R=i A^R_+-i A^R_-$ and $J_{\rm in}^2=-\mathbb I$. Hence, (\ref{indefinition}) endows the phase space $\Gamma_R$ with a natural complex structure. Its compatibility with $\Omega$ follows from the symplectic orthogonality of the two frequency sectors. Indeed, evaluating (\ref{finalOmega}) in the stationary IN region using (\ref{indefinition}) gives
\bea 
\Omega( A^R_{1,+}, A^R_{2,-}) = \frac{N}{2\mu} \sum_{I} \sum_{I'}{\rm Re}\, \overline{z_{1,1I}^{R, \rm in}}z^{R, \rm in}_{2,-1I'}\int_\Sigma d\Sigma \,  i (\omega^{\rm in}_{-1I'}+\omega^{\rm in}_{1I})\overline{A_{a, 1I}^{R, \rm in}}A^{a,R, \rm in}_{-1I'} \, , \label{crossterm}
\eea 
which vanishes when using the orthogonality identity in Eq.  (\ref{ortho})  and the property $\omega^{\rm in}_{-1  I}=-\omega^{\rm in}_{1I}$. Consequently,
\bea
\Omega(J_{\rm in}A^R_1,J_{\rm in}A^R_2)&=&\Omega(i A^R_{1,+},i A^R_{2,+})+\Omega(i A^R_{1,+},-i A^R_{2,-})+\Omega(-i A^R_{1,-},i A^R_{2,+})+\Omega(-i A^R_{1,-},-i A^R_{2,-})\nonumber\\
&=&\Omega( A^R_{1,+}, A^R_{2,+})-\Omega(A^R_{1,+},A^R_{2,-})-\Omega(A^R_{1,-},A^R_{2,+})+\Omega(A^R_{1,-}, A^R_{2,-})\nonumber\\
&=&\Omega(A^R_{1,+},A^R_{2,+})+\Omega(A^R_{1,-},A^R_{2,-})=\Omega(A^R_1,A^R_2).
\eea 
where the second equality follows directly from the properties of the symplectic structure (\ref{sympR}).

To establish positivity and fix the mode normalization, we now evaluate the Hermitian product (\ref{eq:HermitianJ}) explicitly. The symplectic orthogonality of the two frequency sectors, Eq. (\ref{crossterm}), gives
\bea
\Omega(A^R_1,A^R_2)&=&\Omega( A^R_{1,+},A^R_{2,+})+\Omega(A^R_{1,+}, A^R_{2,-})+\Omega(A^R_{1,-}, A^R_{2,+})+\Omega( A^R_{1,-}, A^R_{2,-})\nonumber\\
&=&\Omega( A^R_{1,+},A^R_{2,+})+\Omega( A^R_{1,-}, A^R_{2,-})\, .
\eea
Similarly,
\bea
\Omega(A^R_1,J_{\rm in}A^R_2)&=&\Omega( A^R_{1,+},i A^R_{2,+})+\Omega( A^R_{1,+},-i A^R_{2,-})+\Omega(A^R_{1,-},i A^R_{2,+})+\Omega( A^R_{1,-},-i A^R_{2,-})\nonumber\\
&=&\Omega( A^R_{1,+},i A^R_{2,+})+\Omega( A^R_{1,-},-i A^R_{2,-})\, ,
\eea
where the cross terms are again zero (an explicit formula can be obtained from (\ref{crossterm}) replacing the real by the imaginary part). Combining these two results we can get
\bea
\langle A^R_1,A^R_2\rangle_{J_{\rm in}}&=&\frac{i}{2\hbar}\frac{N}{\mu} \int_\Sigma d\Sigma \,  (\overline{A^{R,a}_{1,+}} \Lie_n A^R_{2,+, a} -{A^{R,a}_{2,+}} \Lie_n \overline{A^R_{1, a,+}}+{A^{R,a}_{1,-}} \Lie_n \overline{A^R_{2,-, a}} -\overline{A^{R,a}_{2,-}} \Lie_n {A^R_{1, a,-}}) \, .
\eea 
Since the symplectic structure is independent of $\Sigma$, the integral can be evaluated in the early-time stationary region, where (\ref{indefinition}) holds. Using (\ref{positivepart}), (\ref{negativepart}) and (\ref{indefinition}), this yields
\bea \label{aux10}
\langle A^R_1,A^R_2\rangle_{J_{\rm in}}&=& \frac{1}{2\hbar}\frac{N^2}{\mu}\sum_{I}\sum_{I'}\int_\Sigma d\Sigma\left[ \overline{z_{1,1 I}^{R, \rm in}}z_{2,1 I'}^{R, \rm in}   \overline{A_{1I}^{R,a, \rm in}}A_{a,1I'}^{R, \rm in} (\omega^{\rm in}_{1I}+\omega^{\rm in}_{1I'})- {z_{1,-1 I}^{R, \rm in}}\overline{z_{2,-1 I'}^{R, \rm in}}   {A_{-1I}^{R,a, \rm in}}\overline{A_{a,-1I'}^{R, \rm in}} (\omega^{\rm in}_{-1I}+\omega^{\rm in}_{-1I'}) \right]\, .
\eea
Using now  $h={\rm sign}\, h={\rm sign}\,\omega^{\rm in}_{hI}$, and the orthogonality property (\ref{ortho2}) evaluated at early times, where $\left . f_{hI}^R(t)\right |_{t\to -\infty}\sim N^{\rm in}_{hI}e^{-i\omega^{\rm in}_{hI} t}$ satisfies the condition (\ref{indefinition}) (recall Eq. \eqref{inmodes}), we obtain,
\bea
\langle A^R_1,A^R_2\rangle_{J_{\rm in}}&=& \frac{2 \pi^{2} R^2}{\hbar}\frac{N^2}{\mu}\sum_{I}\,\overline{z_{1,1 I}^{R, \rm in}}z_{2,1 I}^{R, \rm in}  |\tilde N^{\rm in}_{1I} |^2 |\omega^{\rm in}_{1I}|+{z_{1,-1 I}^{R, \rm in}}\overline{z_{2,-1 I}^{R, \rm in}}  |\tilde N^{\rm in}_{-1I} |^2 |\omega^{\rm in}_{-1I}|  \nonumber\, ,
\eea
 for $\tilde N^{\rm in}_{hkmn} =J_{m}^{\prime}\left(j_{m n}\right) N^{\rm in}_{hkmn}$ with $n>0$ and $\tilde N^{\rm in}_{hkm0}=N^{\rm in}_{hkm0}/(\sqrt{|m|})$. This is manifestly positive. Choosing the normalization factor
\bea
N^{\rm in}_{hkmn} =\frac{\sqrt{\hbar\mu}}{\pi N\sqrt{ 2|\omega^{\rm in}_{hkmn}|R}} \frac{1}{{J'}_m(j_{mn})}\, ,  n>0, \quad {\rm and} \quad   N^{\rm in}_{hkm0} =\frac{\sqrt{\hbar\mu |m|}}{\pi N\sqrt{2 |\omega^{\rm in}_{hkm0}|R}}  \label{normalization} \, ,
\eea
we finally get
\bea \label{inner2}
\langle A^R_1,A^R_2\rangle_{J_{\rm in}}&=&R\sum_{X=R,L}\sum_I\,\overline{z^{X, \rm in}_{1,1I}} z^{X, \rm in}_{2,1I} \, .
\eea
This inner product is independent of  time for any  $A^R_1, A^R_2\in \Gamma_R$ because both $\Omega$ and $J_{\rm in}$ entering in the definition (\ref{eq:HermitianJ}) are defined on the space of  classical solutions. Moreover, with the normalization (\ref{normalization}), the weights in (\ref{GammaR2}) are $C_{I}=2\hbar\,\mu\,\omega^{\rm in}_{1I}$. The finite-energy condition gives fall-off conditions that ensure  $\langle A^R_1,A^R_2\rangle_{J_{\rm in}}<\infty$, for every  $A^R_1, A^R_2\in \Gamma_R$.

With this construction, the Fock space is built in the standard way. The right-handed quantum potential admits the mode expansion
\bea
\hat A^R_a =\sum_I\left[ \hat a_{I}^{R,\rm in}A_{a,1I}^{R,\rm in}+ \hat a_{I}^{L,\rm in, \dagger} \, \overline{ A_{a,1I}^{L,\rm in}} \right]  \nonumber \, ,
\eea
where the sum is understood to include only the allowed mode labels, with the massless sector restricted as discussed in Sec.~IV. The right-handed IN vacuum is defined as
\bea
\hat a_{I}^{R,\mathrm{in}}|0\rangle_{R,\rm in}=0\, ,\quad  \forall I=(k,m,n)\, . \label{Rinvacuum}
\eea
 The left-handed quantum potential follows from the reality condition \(\hat A_a^L=(\hat A_a^R)^\dagger\). The creation and annihilation operators satisfy the canonical commutation relations
\bea
[\hat a_{kmn}^{X,\rm in}, \hat a_{k'm'n'}^{Y,\rm in, \dagger}]=R^{-1}\delta(k-k')\delta_{mm'}\delta_{nn'}\delta_{XY}, \qquad X,Y\in\{R,L\},
\eea  
with all other commutators vanishing.

%%%%%%%%%%%%%%
\subsection*{Late time quantization}
%%%%%%%%%%%%%%

In the asymptotic future the dielectric moves with constant velocity $v_1$, and the Gordon metric (\ref{eq:Gordonlabmetric}) approaches  
\bea
\dd s^2|_{t\to +\infty}=-\frac{1-N^2v_1^2}{N^2(1-v_1^2)}\dd t^2-\frac{2(N^2-1)v_1}{N^2(1-v_1^2)}\dd t\,\dd z +\frac{N^2-v_1^2}{N^2(1-v_1^2)}\dd z^2+\dd\rho^2+\rho^2\dd\phi^2, \label{latetimemetric}
\eea
which can be recast in the usual  Minkowski form with the comoving coordinates $T=\gamma_1(t-v_1 z)$ and $Z=\gamma_1(z-v_1 t)$:
\bea
\dd s^2|_{t\to +\infty}=-\frac{\dd T^2}{N^2}+\dd Z^2+\dd\rho^2+\rho^2\dd\phi^2.
\eea
The natural late-time  Cauchy hypersurface  in (\ref{finalOmega}) are therefore $\Sigma_{T_0}=\{T=T_0\}$, with future-directed unit normal $T^b=-\frac{g^{bc}}{\sqrt{-\nabla_a T\nabla^a T}}\nabla_c T=N(\partial_T)^b=NU^b$. This is a killing vector field  at late times. As in the IN construction, each $A_a^R\in \Gamma_R$ admits an OUT decomposition $A^R=A_{+}^R+A_{-}^R$, with  
\bea
A_{+}^R&=&\sum_I  z_{1 I}^{R, \rm out}A_{a,1I}^{R, \rm out}\, , \label{OUTpositivepart}\\
A_-^R&=&\sum_I z_{-1 I}^{R, \rm out}A_{a,-1I}^{R, \rm out}\, , \label{OUTnegativepart}
\eea
but the OUT basis is selected by the asymptotic frequency condition
\bea
\left. \mathcal L_{u} A_{a,hI}^{R,\rm out}\right|_{t\to +\infty}&\sim &-i\gamma_1(\omega^{\rm out}_{hI}+k v_1) \left. A_{a,hI}^{R,\rm out}\right |_{t\to +\infty} \label{outdefinition}\, ,
\eea
where $\omega^{\rm out}_{hI}$ for $I=(k,m,n>0)$ is given by (\ref{eq:omega-explicit}) and  its extension to $I=(k,m,0)$ is below Eq. (\ref{ARq0minus}). As remarked above,  ${\rm sign}\left( \omega^{\rm out}_{hI}+kv_1 \right) =h$.  The label $h=\pm1$ again distinguishes  positive- and negative-frequency OUT solutions, now with respect to the comoving rest frame of the dielectric.

This splitting defines a second complex structure on $\Gamma_R$, $J_{\rm out}: \Gamma_R \to \Gamma_R$,  through $J_{\rm out}A^R_\pm=\pm i A^R_\pm$.  
%The proof of compatibility with the symplectic structure proceeds exactly as in the IN construction: on $\Sigma_{T_0}$ the positive- and negative-frequency OUT sectors are symplectically orthogonal, and hence $\Omega(J_{\rm out}A^R_1,J_{\rm out}A^R_2)=\Omega(A^R_1,A^R_2)$.
To establish compatibility with the symplectic structure, we proceed as in the IN construction. Introducing the comoving frequency and longitudinal momentum $W_{hI}:=\gamma_1(\omega_{hI}^{\rm out}+v_1 k)$, $K_{hI}:=\gamma_1(k+v_1\omega_{hI}^{\rm out})$, the analogue of Eq.~\eqref{crossterm} reads
\bea
\Omega(A_{1,+}^R,A_{2,-}^R) =\frac{N}{2\mu}\sum_{I,I'}{\rm Re}\left[ \overline{z_{1,1I}^{R,\rm out}}z_{2,-1I'}^{R,\rm out} \int_{\Sigma_{T_0}}d\Sigma\, i(W_{-1I'}+W_{1I}) \overline{A_{a,1I}^{R,\rm out}} A_{-1I'}^{a,R,\rm out} \right]. \label{OUTcrossterm}
\eea
The spatial integral yields the orthogonality factors $\delta_{mm'}\delta_{nn'}\delta(K_{1I}-K_{-1I'})$. On the other hand, the dispersion relation (\ref{eq:disp}) can be rewritten in terms of the comoving quantities as $W_{hI}=\frac{h}{N}\sqrt{K_{hI}^2+q_{mn}^2}$ for $q>0$ and $W_{hkm0}=\frac{h}{N} |K_{hkm0}|$ for $q=0$. Hence, $W_{1I}+W_{-1I'}=0$ on the support of the orthogonality factors, and (\ref{OUTcrossterm}) vanishes. Consequently, $\Omega(J_{\rm out}A_1^R,J_{\rm out}A_2^R) =\Omega(A_1^R,A_2^R)$.

The rest of computations follow essentially  as in the previous subsection. The only technical difference is that, on a constant-$T$ hypersurface the longitudinal integral in (\ref{aux10}) instead gives
\bea
\int_{-\infty}^{\infty}dZ\, e^{i(K_{hkmn}-K_{hk'mn})Z} = 2\pi\delta(K_{hkmn}-K_{hk'mn})\, .
\eea
For each fixed $(h,m,n)$ the map $k\mapsto K_{hmn}(k)$ is monotonic, so
\bea
\delta(K_{hmn}(k)-K_{hmn}(k'))=\frac{\delta(k-k')}{\mathcal J_{hmn}(k)},\qquad\mathcal J_{hmn}(k):=\left|\frac{dK_{hmn}}{dk}\right|=\gamma_1\left|1+v_1\frac{d\omega_{hkmn}^{\rm out}}{dk}\right|.\label{Jacobianout}
\eea
The final formula for the OUT inner product (\ref{eq:HermitianJ})  takes the same canonical form as the IN product:
\bea \label{innerout}
\langle A^R_1,A^R_2\rangle_{J_{\rm out}}&=&\sum_{X= R,L}\sum_{I}\,\overline{z^{X, \rm out}_{1,1I}} z^{X, \rm out}_{2,1I}\, ,
\eea
after choosing the normalization factor
\bea
 N^{\rm out}_{hkmn}&=&\frac{\sqrt{\hbar\mu}}{\pi\sqrt{2R}\,J'_m(j_{mn})}\left[\frac{1-v_1^2}{N^2(1-v_1^2)k^2+(N^2-v_1^2)q_{mn}^2} \right]^{1/4}\, , \quad n>0\, ,\label{normalizationout}\\
 N^{\rm out}_{hkm0} &=&\frac{\sqrt{\hbar\mu|m|}}{\pi \sqrt{2R |k| N}}\, .\label{normalizationout2}
\eea
Notice that this expression reduces to (\ref{normalization}) when $v_1\to0$.

The late-time Fock space can be constructed analogously using the OUT mode basis. In particular, the right-handed quantum potential admits the expansion
\bea
\hat A^R_a=\sum_{n=0}^{\infty}\sum_{m=-\infty}^{\infty}\int_{-\infty}^{\infty}dk\,\left[\hat a_{I}^{R,\mathrm{out}}A_{a,1I}^{R,\mathrm{out}}+\hat a_{I}^{L,\mathrm{out}\dagger}\overline{A_{a,1I}^{L,\mathrm{out}}}\right],
\eea
where, as in the IN construction, the sum runs only over the allowed mode labels, and the right-handed OUT vacuum is defined via $\hat a_{I}^{R,\mathrm{out}}|0\rangle_{R,\rm out}=0$. The left-handed quantum potential follows from $\hat A_a^L=(\hat A_a^R)^\dagger$. The corresponding operators satisfy
\bea
[\hat a_{kmn}^{X,\rm out}, \hat a_{k'm'n'}^{Y,\rm out, \dagger}]=R^{-1}\delta(k-k')\delta_{mm'}\delta_{nn'}\delta_{XY}, \qquad X,Y\in\{R,L\},
\eea
with all other commutators vanishing.

Thus the IN and OUT quantizations are constructed from the same real covariant phase space and the same conserved symplectic structure, but from two different complex structures, $J_{\rm in}$ and $J_{\rm out}$. The corresponding positive-frequency decompositions are related by a Bogoliubov transformation, to which we now turn.

%%%%%%%%%%%%%%
\subsection*{Bogoliubov transformation}
%%%%%%%%%%%%%%

The IN and OUT mode bases provide two different frequency decompositions of the same classical solution vector space. Consequently, each IN mode can be expressed as a linear combination of OUT modes, and vice versa. These expansions define the Bogoliubov transformation between the two asymptotic quantizations.

More precisely, a positive- or negative-frequency IN mode, $A^{R,{\rm in}}_{1I}$ and $A^{R,{\rm in}}_{-1I}$ respectively, can be expanded as
\bea
A^{R,{\rm in}}_{1I}&=& \sum_{I'} \alpha^R_{1I\atop I'} A^{R,{\rm out}}_{1I'}+ \beta^R_{1I\atop I'} A^{R,{\rm out}}_{-1I'} \label{in1} \, ,\\
A^{R,{\rm in}}_{-1I}&=& \sum_{I'} \alpha^R_{-1I\atop I'} A^{R,{\rm out}}_{-1I'}+\beta^R_{-1I\atop I'} A^{R,{\rm out}}_{1I'}  \label{in2}\, .
\eea
The longitudinal translational and axial symmetries of the background preserve the quantum numbers $k$ and $m$, respectively. Furthermore, the separated evolution equations preserve each radial eigenspace labelled by $n$. Consequently, the Bogoliubov transformation is expected to be diagonal in $I=(k,m,n)$, in which case both equations above reduce to
\bea
A^{R,{\rm in}}_{hI}&=&  \alpha^R_{hI} A^{R,{\rm out}}_{hI}+ \beta^R_{hI} A^{R,{\rm out}}_{-hI} \label{in3} \, , \quad h=\pm 1\, .
\eea
The coefficients $\alpha^R_{hI}$ and $\beta^R_{hI}$ characterize the mixing between the two asymptotic frequency splittings. In particular, $\beta^R_{1I}$ measures the negative-frequency OUT contribution to an IN mode of positive frequency. Substituting (\ref{in3}) into the expansion (\ref{ARb2}) for the IN modes and comparing with the corresponding OUT expansion gives the corresponding relation between the classical mode amplitudes:
\bea
z^{R,{\rm out}}_{hI} &=&  \alpha^R_{hI}  z^{R,{\rm in}}_{hI} +  \beta^R_{-hI} z^{R,{\rm in}}_{-hI}\,  ,  \quad h=\pm 1. \label{B1}
\eea

Conversely, the OUT modes can be expanded in the IN basis:
\bea
A^{R,{\rm out}}_{a, 1I}&=& \gamma^R_{1I} A^{R,{\rm in}}_{a, 1I}+ \delta^R_{1I} A^{R,{\rm in}}_{a,-1I}\, , \label{out1}\\
A^{R,{\rm out}}_{a, -1I}&=& \gamma^R_{-1I} A^{R,{\rm in}}_{a, -1I}+ \delta^R_{-1I} A^{R,{\rm in}}_{a, 1I}\, . \label{out2}
\eea
The coefficients of this inverse transformation are however not independent. Their relations to $\alpha^R$ and $\beta^R$ follow from the conservation of the symplectic structure. To establish these relations, recall that the mode normalizations introduced in the preceding subsections imply, from (\ref{inner2}) and (\ref{innerout}),
\bea
\langle A^{R,{\rm in}}_{hI},A^{R,{\rm in}}_{h'I'}\rangle_{\rm in}& =&\delta_{h,h'} \delta_{I,I'}\, ,\label{11}\\
\langle A^{R,{\rm out}}_{hI},A^{R,{\rm out}}_{h'I'}\rangle_{\rm out}& =&\delta_{h,h'} \delta_{I,I'}\, .\label{12}
\eea
This allows us to identify the Bogoliubov coefficients as\footnote{Notice that $\langle A^{R,{\rm in/out}}_{hI},i A^{R,{\rm in/out}}_{h' I'}\rangle_{\rm in/out}=h'i \langle A^{R,{\rm in/out}}_{hI}, A^{R,{\rm in/out}}_{h'I'}\rangle_{\rm in/out}$, while $\langle i A^{R,{\rm in/out}}_{hI},A^{R,{\rm in/out}}_{h' I'}\rangle_{\rm in/out}=-hi \langle A^{R,{\rm in/out}}_{hI}, A^{R,{\rm in/out}}_{h' I'}\rangle_{\rm in/out}$, as one can infer directly from the structure of  (\ref{eq:HermitianJ}) and (\ref{definitions}).}
\bea
\alpha^R_{1I} = \langle  A^{R,{\rm out}}_{1I}, A^{R,{\rm in}}_{1I}\rangle_{\rm out}\, ,&\quad&  \alpha^R_{-1I} = \overline{\langle  A^{R,{\rm out}}_{-1I}, A^{R,{\rm in}}_{-1I}\rangle_{\rm out}}\,,\\
\beta^R_{1I} = \overline{\langle  A^{R,{\rm out}}_{-1I}, A^{R,{\rm in}}_{1I}\rangle_{\rm out}}\, ,&\quad&  \beta^R_{-1I} = {\langle  A^{R,{\rm out}}_{1I}, A^{R,{\rm in}}_{-1I}\rangle_{\rm out}}\,, \\
\gamma^R_{1I} = \langle  A^{R,{\rm in}}_{1I}, A^{R,{\rm out}}_{1I}\rangle_{\rm in}\, ,&\quad&  \gamma^R_{-1I} = \overline{\langle  A^{R,{\rm in}}_{-1I}, A^{R,{\rm out}}_{-1I}\rangle_{\rm in}}\, ,\\
\delta^R_{1I} = \overline{\langle  A^{R,{\rm in}}_{-1I}, A^{R,{\rm out}}_{1I}\rangle_{\rm in}}\, , &\quad&  \delta^R_{-1I} = {\langle  A^{R,{\rm in}}_{1I}, A^{R,{\rm out}}_{-1I}\rangle_{\rm in}}\, .
\eea
Using the definition of the IN and OUT modes, 
\bea
J_{\rm in}A^{R,{\rm in}}_{hI}= ihA^{R,{\rm in}}_{hI}, \qquad J_{\rm out}A^{R,{\rm out}}_{hI} = ihA^{R,{\rm out}}_{hI}\, , \label{definitions}
\eea
we can then infer, for $s\in \{1,-1\}$,
\bea
\langle A^{R,{\rm in}}_{hI}, A^{R,{\rm out}}_{s hI}\rangle_{\rm out}&=&\frac{1}{2\hbar}\left[\Omega(A^{R,{\rm in}}_{hI},J_{\rm out}A^{R,{\rm out}}_{s hI})+i\Omega(A^{R,{\rm in}}_{hI},A^{R,{\rm out}}_{s hI}) \right]\nonumber\\
&=&\frac{1}{2\hbar}\left[\Omega(A^{R,{\rm in}}_{hI},s ihA^{R,{\rm out}}_{s hI})+i\Omega(A^{R,{\rm in}}_{hI},A^{R,{\rm out}}_{s hI}) \right]\nonumber\\
&=&\frac{1}{2\hbar}\left[\Omega(-s ihA^{R,{\rm in}}_{hI},A^{R,{\rm out}}_{s hI})-i\Omega(A^{R,{\rm out}}_{s hI}, A^{R,{\rm in}}_{hI}) \right]\nonumber\\
&=&\frac{1}{2\hbar}\left[\Omega(-s J_{\rm in}A^{R,{\rm in}}_{hI},A^{R,{\rm out}}_{s hI})-i\Omega(A^{R,{\rm out}}_{s hI}, A^{R,{\rm in}}_{hI}) \right]\nonumber\\
&=&\frac{1}{2\hbar}\left[\Omega(A^{R,{\rm out}}_{s hI}, s J_{\rm in}A^{R,{\rm in}}_{hI})-i\Omega(A^{R,{\rm out}}_{s hI}, A^{R,{\rm in}}_{hI}) \right]\nonumber\\
&=&\delta_{s,1}\overline{\langle A^{R,{\rm out}}_{ hI}, A^{R,{\rm in}}_{hI}\rangle_{\rm in}}-\delta_{s,-1}\langle A^{R,{\rm out}}_{-hI}, A^{R,{\rm in}}_{hI}\rangle_{\rm in}\, ,
\eea
which implies
\bea
\overline{\alpha^R_{1I}} =\gamma^R_{1I}\, , \quad \overline{\alpha^R_{-1I}} =\gamma^R_{-1I}\, ,\quad \overline{\beta^R_{1I}}=- \delta^R_{-1I}\, ,\quad \overline{\beta^R_{-1I}}=- \delta^R_{1I}\, .
\eea
Therefore the inverse Bogoliubov transformations  (\ref{out1})-(\ref{out2}) can be compactly written as
\bea
A^{R,{\rm out}}_{a, hI}&=&\overline{\alpha^R_{hI}} A^{R,{\rm in}}_{a, hI}- \overline{\beta^R_{-hI}} A^{R,{\rm in}}_{a,-hI}\, , \label{inverseBogo}
\eea
which, after substituting  into the expansion (\ref{ARb2}) for the OUT modes and comparing with the  IN expansion, produces the inverse transformation of (\ref{B1}):
\bea
z^{R,{\rm in}}_{hI} &=&  \overline{\alpha^R_{hI}}  z^{R,{\rm out}}_{hI} -  \overline{\beta^R_{hI}} z^{R,{\rm out}}_{-hI}\,  ,  \quad h=\pm 1. \label{B2}
\eea

Conservation of the symplectic form imposes further constraints on the Bogoliubov coefficients. To see this, let us evaluate $\Omega( A^{R,{\rm in}}_{hI}, i A^{R,{\rm in}}_{hI})$ by expanding the IN modes as in (\ref{in3}). This yields
\bea
\Omega( A^{R,{\rm in}}_{hI}, i A^{R,{\rm in}}_{hI}) =|\alpha^R_{hI}|^2  \Omega( A^{R,{\rm out}}_{hI}, i A^{R,{\rm out}}_{hI})+|\beta^R_{hI}|^2  \Omega( A^{R,{\rm out}}_{-hI}, i A^{R,{\rm out}}_{-hI})\, . \label{partial1}
\eea
The normalization conditions (\ref{11})-(\ref{12}) together with (\ref{definitions}) further imply
\bea
\Omega(A^{R,{\rm in}}_{hI},iA^{R,{\rm in}}_{h'I'})&=&2\hbar \,h\,\delta_{hh'}\delta_{II'},\label{sympnormin}\\
\Omega(A^{R,{\rm out}}_{hI},iA^{R,{\rm out}}_{h'I'})&=&2\hbar \,h\,\delta_{hh'}\delta_{II'}.\label{sympnormout}
\eea
Thus,  (\ref{partial1}) yields
\bea
1&=&   |\alpha^R_{hI}|^2- |\beta^R_{hI}|^2\, ,\quad h=\pm 1\, . \label{sum1}
\eea

A similar computation for $\Omega( A^{R,{\rm out}}_{hI}, iA^{R,{\rm out}}_{hI})$ with the expansion (\ref{inverseBogo}) gives
\bea
\Omega( A^{R,{\rm out}}_{hI}, i A^{R,{\rm out}}_{hI}) =|\alpha^R_{hI}|^2  \Omega( A^{R,{\rm in}}_{hI}, i A^{R,{\rm in}}_{hI})+|\beta^R_{-hI}|^2  \Omega( A^{R,{\rm in}}_{-hI}, i A^{R,{\rm in}}_{-hI})\, .
\eea
Using again  (\ref{sympnormin}) and (\ref{sympnormout}),
\bea
1&=&   |\alpha^R_{hI}|^2- |\beta^R_{-hI}|^2\, ,\quad h=\pm 1\, . \label{sum2}
\eea
Combining (\ref{sum1}) and (\ref{sum2}) produces 
\bea
|\beta^R_{-1I}|= |\beta^R_{1I}|.  \label{Bogomoduli}
\eea
and using this result back in the equations further yields  $|\alpha^R_{-1I}|= |\alpha^R_{1I}|$. Since their complex phases need not coincide,  we  retain the frequency label $h$ in the coefficients themselves.

This last result admits a natural physical interpretation. The coefficients $\beta^R_{hI}$ describe the mixing between the positive- and negative-frequency subspaces associated with the IN and OUT complex structures. Such mixing is responsible for the appearance of OUT particles in the IN vacuum. To distinguish the two physical photon helicities, it is also convenient to  use the relation between the self-dual and anti-self-dual solutions. From the reality condition (\ref{realitycondition}), the corresponding left-handed modes satisfy
\bea
A^{L,{\rm in}}_{a,1I} = \overline{\alpha^R_{-1\tilde I}}\, A^{L,{\rm out}}_{a,1I} + \overline{\beta^R_{-1\tilde I}}\, A^{L,{\rm out}}_{a,-1I}.
\label{leftBogo}
\eea
derived from the $h=-1$ equation in  (\ref{in3}). Thus the particle-production coefficients for the right- and left-handed sectors are related to $\beta^R_{1I}$ and $\beta^R_{-1\tilde I}$, respectively.

Although (\ref{Bogomoduli}) does not establish equality between these two quantities at identical values of $I=(k,m,n)$, it does imply equality after integration over the full longitudinal and azimuthal spectra. Indeed, changing the summation and integration variables according to $(k,m)\mapsto(-k,-m)$ gives
\bea
\sum_{m,n}\int_{-\infty}^{\infty}dk\, |\beta^R_{-1,-k,-m,n}|^2 &=& \sum_{m,n}\int_{-\infty}^{\infty}dk\, |\beta^R_{-1,k,m,n}|^2 = \sum_{m,n}\int_{-\infty}^{\infty}dk\, |\beta^R_{1,k,m,n}|^2. \label{equalhelicityproduction}
\eea
Consequently, the total production of right- and left-handed photons is equal, provided the particle numbers are defined with the same spectral normalization and regularization. 

This result shows that, despite the nontrivial mixing between the asymptotic frequency sectors induced by the time-dependent motion of the dielectric, the evolution does not generate a net integrated photon helicity asymmetry. Ultimately, this is a consequence of the chiral symmetry of the background.

A final useful identity can be obtained by computing the combinations $\Omega(A_{-1I}^{R,\rm in}, A_{1I}^{R,\rm in})=0$ and $\Omega(A_{-1I}^{R,\rm in}, i A_{1I}^{R,\rm in})=0$. Using the Bogoliubov transformation (\ref{in3}) yields, respectively,
\bea
{\rm Im}\, (\alpha^R_{-1I}\overline{\beta_{1I}^R}-\overline{\alpha_{1I}^R}\beta_{-1I}^R)=0\,, \quad {\rm Re}\, (\alpha_{-1I}^R\overline{\beta_{1I}^R}-\overline{\alpha_{1I}^R}\beta_{-1I}^R)=0\, .\label{ortoidentity1}
\eea
Similarly, the two symplectic-orthogonal conditions  $\Omega(A_{-1I}^{R,\rm out}, A_{1I}^{R,\rm out})=0$ and $\Omega(A_{-1I}^{R,\rm out}, i A_{1I}^{R,\rm out})=0$ produce, after inserting the inverse Bogoliubov transformation (\ref{inverseBogo}),
\bea
{\rm Im}\, (\overline{\alpha_{-1I}^R}\beta_{-1I}^R-{\alpha_{1I}^R}\overline{\beta_{1I}^R})=0\,, \quad {\rm Re}\, (\overline{\alpha_{-1I}^R}\beta_{-1I}^R-{\alpha_{1I}}\overline{\beta_{1I}^R})=0\, .\label{ortoidentity2}
\eea
These conditions, together with (\ref{Bogomoduli}) and   $|\alpha^R_{-1I}|= |\alpha^R_{1I}|$, lead to ${\rm Arg}\, \alpha^R_{-1I}={\rm Arg}\, \beta^R_{1I}+{\rm Arg}\, \beta^R_{-1I}-{\rm Arg}\, \alpha^R_{1I}$.

%%%%%%%%%%%%%%%%%%%%%%%%%%%%
\subsection*{Analytically solvable model}
%%%%%%%%%%%%%%%%%%%%%%%%%%%%

For the analytically solvable model introduced earlier in (\ref{eq:tanhA}) the solutions obtained in  (\ref{eq:hyperinsolution}) satisfy the condition (\ref{indefinition}) for $h=1$, and can therefore be regarded as the  basis  of positive-frequency IN modes. The complex conjugates of these solutions (\ref{eq:hyperinsolution}) provide the corresponding negative-frequency IN modes.

To determine their late-time behavior, we employ the hypergeometric connection formula to rewrite Eq. (\ref{eq:hyperinsolution}) as 
\bea
 \chi_{1I}^{R}(\eta)&=&N^{\rm in}_{1I} z^{\lambda_{I}}  {\Big[\frac{\Gamma\left(1+2 \lambda_{I}\right) \Gamma\left(-2 \nu_{I}\right)}{\Gamma\left(1+\lambda_{I}-\nu_{I}\right) \Gamma\left(\lambda_{I}-\nu_{I}\right)}(1-z)^{\nu_{I}}{ }_{2} F_{1}\left(\lambda_{I}+\nu_{I}, \lambda_{I}+\nu_{I}+1 ; 1+2 \nu_{I} ; 1-z\right)} \nonumber\\ 
 && +\frac{\Gamma\left(1+2 \lambda_{I}\right) \Gamma\left(2 \nu_{I}\right)}{\Gamma\left(\lambda_{I}+\nu_{I}\right) \Gamma\left(1+\lambda_{I}+\nu_{I}\right)}(1-z)^{-\nu_{I}}{ }_{2} F_{1}\left(1+\lambda_{I}-\nu_{I}, \lambda_{I}-\nu_{I} ; 1-2 \nu_{I} ; 1-z\right)\Big]\, , \label{connectionformula}
\eea
where $N^{\rm in}_{1I}$ is fixed by the normalization condition (\ref{normalization}), and $\lambda_I$ and $\nu_I$ are defined in Eq. (\ref{eq:zlamnu}). Since  $z(\eta)=\frac{1}{1+e^{-2\sigma \eta}}$ we infer $z(\eta\to\infty)\to 1$, while $1-z(\eta)=\frac{1}{1+e^{2\sigma \eta}}$ gives  $\log (1-z) \sim -2\sigma \eta$ for $\eta\to \infty$. Therefore, the two terms in Eq. (\ref{connectionformula}) acquire positive- and negative-frequency asymptotic behaviors:
\bea
 \chi_{1I}^{R}(\eta\to \infty)\sim N^{\rm in}_{1I} \left[\frac{\Gamma\left(1+2 \lambda_{I}\right) \Gamma\left(-2 \nu_{I}\right)}{\Gamma\left(1+\lambda_{I}-\nu_{I}\right) \Gamma\left(\lambda_{I}-\nu_{I}\right)}e^{-i\Omega^{\rm out}_{I}\eta} +\frac{\Gamma\left(1+2 \lambda_{I}\right) \Gamma\left(2 \nu_{I}\right)}{\Gamma\left(\lambda_{I}+\nu_{I}\right) \Gamma\left(1+\lambda_{I}+\nu_{I}\right)}e^{i\Omega^{\rm out}_{I}\eta} \right]\, .\nonumber
\eea
Comparing this expression with the Bogoliubov decomposition (\ref{in3}) for $h=1$, and using the linearity of the relations (\ref{eq:ARfinal}) and (\ref{eq:fchi}), we identify
\bea
\alpha^R_{1I}&=&\frac{ N^{\rm in}_{1I}}{ N^{\rm out}_{1I}} \frac{\Gamma\left(1+2 \lambda_{I}\right) \Gamma\left(-2 \nu_{I}\right)}{\Gamma\left(1+\lambda_{I}-\nu_{I}\right) \Gamma\left(\lambda_{I}-\nu_{I}\right)}=\sqrt{\frac{\Omega^{\rm out}_{I}}{\Omega^{\rm in}_{I}}}\frac{\Gamma\left(1+2 \lambda_{I}\right) \Gamma\left(-2 \nu_{I}\right)}{\Gamma\left(1+\lambda_{I}-\nu_{I}\right) \Gamma\left(\lambda_{I}-\nu_{I}\right)}\, ,\\
\beta^R_{1I} &=&  \frac{ N^{\rm in}_{1I}}{ N^{\rm out}_{1I}}  \frac{\Gamma\left(1+2 \lambda_{I}\right) \Gamma\left(2 \nu_{I}\right)}{\Gamma\left(\lambda_{I}+\nu_{I}\right) \Gamma\left(1+\lambda_{I}+\nu_{I}\right)}= \sqrt{\frac{\Omega^{\rm out}_{I}}{\Omega^{\rm in}_{I}}} \frac{\Gamma\left(1+2 \lambda_{I}\right) \Gamma\left(2 \nu_{I}\right)}{\Gamma\left(\lambda_{I}+\nu_{I}\right) \Gamma\left(1+\lambda_{I}+\nu_{I}\right)}\, .
\eea

Taking the complex conjugate in (\ref{connectionformula}) to get $ \chi_{-1I}^{R}(\eta)$, and using $\bar \lambda_I=-\lambda_I$, $\bar \nu_I=-\nu_I$ we obtain the asymptotic behaviour
\bea
 \chi_{-1I}^{R}(\eta\to \infty)\sim N^{\rm in}_{1I} \left[\frac{\Gamma\left(1-2 \lambda_{I}\right) \Gamma\left(-2 \nu_{I}\right)}{\Gamma\left(-\lambda_{I}-\nu_{I}\right) \Gamma\left(1-\lambda_{I}-\nu_{I}\right)}e^{-i\Omega^{\rm out}_{I}\eta}+\frac{\Gamma\left(1-2 \lambda_{I}\right) \Gamma\left(2 \nu_{I}\right)}{\Gamma\left(1-\lambda_{I}+\nu_{I}\right) \Gamma\left(-\lambda_{I}+\nu_{I}\right)}e^{i\Omega^{\rm out}_{I}\eta} \right]\, ,\nonumber
\eea
and comparing with (\ref{in3}) for $h=-1$ yields
\bea
\alpha^R_{-1I}&=&\sqrt{\frac{\Omega^{\rm out}_{I}}{\Omega^{\rm in}_{I}}}\frac{\Gamma\left(1-2 \lambda_{I}\right) \Gamma\left(2 \nu_{I}\right)}{\Gamma\left(1-\lambda_{I}+\nu_{I}\right) \Gamma\left(-\lambda_{I}+\nu_{I}\right)}=\overline{\alpha^R_{1I}}\, ,\\
\beta^R_{-1I} &=& \sqrt{\frac{\Omega^{\rm out}_{I}}{\Omega^{\rm in}_{I}}} \frac{\Gamma\left(1-2 \lambda_{I}\right) \Gamma\left(-2 \nu_{I}\right)}{\Gamma\left(-\lambda_{I}-\nu_{I}\right) \Gamma\left(1-\lambda_{I}-\nu_{I}\right)}=\overline{\beta^R_{1I}}\, .
\eea
These expressions provide the exact photon production spectrum for the analytically solvable acceleration profile and will be used in the subsequent analysis of the quantum correlations generated by the evolution.

%%%%%%%%%%%%%%%%%%%%%%%%%%%%
\section{Entanglement analysis}
\label{entanglement}
%%%%%%%%%%%%%%%%%%%%%%%%%%%%

For $h=1$, the Bogoliubov relations in Eqs.~\eqref{in3} show that the evolution of the IN right-handed modes with $I=(k,m,n)$ decomposes into independent blocks of two OUT modes, $\mathcal B^{R}(I)=(A^R_{1,I},\overline{A^L_{1,\widetilde I}})$. Similarly, for IN modes with $h=-1$, the evolution decomposes into independent blocks $\mathcal B^{L}(I)=(A^L_{1,I},\overline{A^R_{1,\widetilde I}})$.  Upon quantization, these relations become two-mode Bogoliubov transformations between the corresponding creation and annihilation operators, which can be interpreted in terms of  creation of entangled photons. Specifically, for the block $\mathcal B^{R}(I)=(A^R_{1,I},\overline{A^L_{1, \widetilde I}})$ the quantum version of (\ref{B1}) is
\bea
\hat a^{R,{\rm out}}_{I} &=&  \alpha^R_{1,I}  \hat a^{R,{\rm in}}_{I} +  \beta^R_{-1,I} \hat a^{L,{\rm in}, \dagger}_{\tilde I} \,  ,\label{BQ1}\\
\hat a^{L,{\rm out}}_{\tilde I} &=& \overline{ \alpha^R_{-1,  I}} \hat  a^{L,{\rm in}}_{\tilde I} + \overline{ \beta^R_{1, I}}\hat  a^{R,{\rm in}, \dagger}_{ I} \,  , \label{BQ11}
\eea
while for the block with opposite chirality, $\mathcal B^{L}( I)=(A^L_{1,  I},\overline{A^R_{1,  \tilde I}})$, is
\bea
\hat a^{L,{\rm out}}_{ I} &=& \overline{ \alpha^R_{-1, \tilde I}} \hat  a^{L,{\rm in}}_{ I} + \overline{ \beta^R_{1,\tilde I}}\hat  a^{R,{\rm in}, \dagger}_{\tilde I} \,  , \label{BQ2}\\
\hat a^{R,{\rm out}}_{\tilde I} &=&  \alpha^R_{1,\tilde I}  \hat a^{R,{\rm in}}_{\tilde I} +  \beta^R_{-1,\tilde I} \hat a^{L,{\rm in}, \dagger}_{ I} \,  . \label{BQ22}
\eea
Equations~\eqref{BQ1}--\eqref{BQ22} make explicit  the instability of the IN vacuum: $\hat{a}_I^{\lambda,\text{out}}\ket{0}_{\rm in}\neq 0$. In particular, using (\ref{BQ2}) and (\ref{BQ22}) the accelerating dielectric excites $\bra{0}\hat{a}^{R,\text{out}\dagger}_I\hat{a}^{R,\text{out}}_I\ket{0}=|\beta^R_{-1,I}|^2$ entangled particles produced in the $\mathcal B^{R}(I)$ block and, similarly, $\bra{0}\hat{a}^{L,\text{out}\dagger}_I\hat{a}^{L,\text{out}}_I\ket{0}=|{\beta}^R_{1,\tilde {I}}|^2$ photons in the $\mathcal B^{L}(I)$ block. Since each block couples right- and left-handed photon OUT modes, particle creation occurs in pairs of opposite helicity, giving rise to potential quantum entanglement between them.

The goal of this section is to quantify the  entanglement generated by  the time-dependent dielectric background, evaluate its dependence on the parameters controlling the dynamics, and examine the influence of different initial quantum states. First, we present the formalism of Gaussian continuous variable systems, which makes these computations quite straightforward, and have already been employed in a series of particle creation processes to quantify entanglement \cite{PhysRevLett.128.091301, PhysRevD.106.105021, doi:10.1142/S0218271822420081, PhysRevD.107.085009, PhysRevD.110.025021, PhysRevA.109.013305, PhysRevD.109.105024, p4hy-cw4l}.

\subsection*{Continuous variables and gaussian states}

Besides creation and annihilation operators, a single  photon mode can be, equivalently, described by  the real-valued operators
\bea
\hat x^\lambda_{I}=\frac{\hat a^\lambda_{I}+\hat a^{\lambda\dagger}_{I}}{\sqrt{2}},\qquad\hat p^\lambda_{I}=-\frac{\ii}{\sqrt{2}}\left(\hat a^\lambda_{I}-\hat a^{\lambda\dagger}_{I}\right)\, ,\label{eq:quadratures}
\eea
with $\lambda\in \{R,L\}$. These are also referred to as the dimensionless  quadratures of the electromagnetic field, and  satisfy the canonical commutation relations $[\hat{x}^{\lambda}_I,\hat{p}^{\lambda'}_{I'}]=i\delta_{\lambda \lambda'}\delta_{II'}$, with $\delta_{II'}\equiv R^{-1}\delta(k-k')\delta_{mm'}\delta_{nn'}$. Given that the dynamics decouple to pairwise mode interactions in each block $\mathcal{B}^\lambda (I)$, it is convenient to define the vector of operators
\bea
\hat{\bm r}^{\lambda}_{I\tilde{I}}=\left(\hat x^\lambda_{I},\hat p^\lambda_{I},\hat x^{\bar\lambda}_{\widetilde I},\hat p^{\bar\lambda}_{\widetilde I}
\right)^{\top}\, , \label{eq:rvector}
\eea
with the notation $\bar R=L$ and $\bar L=R$. The commutation relations can then be expressed by
\begin{equation}
[\hat{\bm{r}}^\lambda_{I\tilde{I}},(\hat{\bm{r}}^\lambda_{I\tilde{I}})^\top]=i\bm\Omega_4, \quad \bm\Omega_4=
\begin{pmatrix}
0&1&0&0\\
-1&0&0&0\\
0&0&0&1\\
0&0&-1&0
\end{pmatrix}.
\end{equation}

Using (\ref{eq:rvector}) with  Eqs. (\ref{BQ1})-(\ref{BQ11}) for $\lambda=R$ and  Eqs. (\ref{BQ2})-(\ref{BQ22}) for $\lambda=L$, all the relevant Bogoliubov transformations   are represented in the compact form
\bea
\hat{\bm r}^{\lambda, \rm out}_{I\tilde{I}}=\bm S^\lambda_{I}\hat{\bm r}^{\lambda, \rm in}_{I\tilde{I}}, \label{eq:realS}
\eea
where
\begin{equation}
\bm S^\lambda_{I}=\begin{pmatrix}
{\rm Re}\,   \alpha^\lambda_{1,I} & -{\rm Im}\,   \alpha^\lambda_{1,I} & {\rm Re}\,   \beta^\lambda_{-1,I} & {\rm Im}\,   \beta^\lambda_{-1,I}\\
{\rm Im}\,   \alpha^\lambda_{1,I} & {\rm Re}\,   \alpha^\lambda_{1,I} & {\rm Im}\,   \beta^\lambda_{-1,I} & -{\rm Re}\,   \beta^\lambda_{-1,I}\\
{\rm Re}\,   \beta^\lambda_{1,I} & -{\rm Im}\,   \beta^\lambda_{1,I} & {\rm Re}\,   \alpha^\lambda_{-1,I} & {\rm Im}\,   \alpha^\lambda_{-1,I}\\
-{\rm Im}\,   \beta^\lambda_{1,I} & -{\rm Re}\,   \beta^\lambda_{1,I} & -{\rm Im}\,   \alpha^\lambda_{-1,I} & {\rm Re}\,   \alpha^\lambda_{-1,I}
\end{pmatrix}\, ,
\label{eq:Srealmatrix}
\end{equation}
is a real symplectic matrix, i.e.
\begin{equation}
\bm S^\lambda_{I}\bm\Omega_4(\bm S^\lambda_{I})^\top=\bm\Omega_4\, ,
\label{eq:symplecticmatrix}
\end{equation} 
and it therefore leaves the canonical commutation relations invariant. In (\ref{eq:Srealmatrix}) we have introduced the compact notation $\alpha^L_{\pm 1,I}:=\overline{\alpha^R_{\mp 1,\tilde I}}$, $\beta^L_{\pm 1,I}:=\overline{\beta^R_{\mp 1,\tilde I}}$.

A complete characterization of entanglement generally requires knowledge of the full density matrix, which can, in principle, be reconstructed from the statistical moments of the canonical operators $\hat{\bm r}^{\lambda}_{I\tilde{I}}$. For Gaussian states, however, the first and second moments suffice to characterize the state completely. For each  subsystem $\mathcal{B}^\lambda(I)$, the first moments can be collected in the vector
\begin{equation}
\langle \bm{\mu}^\lambda_{I\tilde{I}}\rangle:=\langle \hat{\bm r}^\lambda_{I\tilde{I}} \rangle . \label{eq:first_moments}
\end{equation}
The second moments are organized in a $4\times 4$ matrix containing average products of the components of $\hat{r}^\lambda_{I\tilde{I}}$. Equivalently, one can work with the covariance matrix defined by
\bea
\bm\sigma^\lambda_{I\tilde{I}}:=\left\langle\left\{\hat{\bm r}^\lambda_{I\tilde{I}}-\bm\mu^\lambda_{I\tilde{I}},(\hat{\bm r}^\lambda_{I\tilde{I}}-\bm\mu^\lambda_{I\tilde{I}})^\top\right\}\right\rangle\, . \label{eq:covdef}
\eea
In the latter, the first moments $\bm{\mu}^\lambda_{I\tilde{I}}$ are subtracted to remove repeated information of, while the antisymmetrizations $\{\cdot,\cdot\}$ remove the state-independent contributions of the commutator $[\bm{r},\bm{r}^\top]$. The duplet $(\bm{\mu}^\lambda_{I\tilde{I}}, \bm{\sigma}^\lambda_{I\tilde{I}})$ fully characterizes the quantum state of a two-mode subsystem of the block $\mathcal{B}^\lambda(I)$, as any property of the state can be extracted from this pair. For example, the purity of  an \(n\)-mode Gaussian state is determined by its covariance matrix through $\gamma^{\lambda}_{I\tilde{I}}=\operatorname{Tr}((\hat{\rho}^\lambda_{I\tilde{I}})^2)=1/\sqrt{\det(\bm{\sigma}^\lambda_{I\tilde{I}})}$. Furthermore, we can use this duplet to define Gaussian states. For instance, if the initial state is the quantum vacuum, then $\bm{\mu}^{\lambda,\text{in}}_{I\tilde{I},\text{vac}}=\bm{0}$, $\bm{\sigma}^{\lambda,\text{in}}_{I\tilde{I},\text{vac}}=\mathbb{I}_4$. These can be straightforwardly obtained by the definitions (\ref{eq:first_moments}) and (\ref{eq:covdef}). Note that, for the family of quantum states and dynamics considered in this work, we will always have vanishing first moments $\bm{\mu}^\lambda_{I\tilde{I}}=\bm{0}$. Hence, the central object containing the information about the quantum states is the covariance matrix. 

The OUT covariance matrix for the two-mode state $\mathcal B^\lambda(I)$  is
\begin{equation}
\bm{\sigma}^{\lambda,\text{out}}_{I\tilde{I},\text{vac}}=\bm{S}^\lambda_{I}\bm{\sigma}^{\lambda,\text{in}}_{I\tilde{I},\text{vac}}(\bm{S}^\lambda_{I})^\top \label{eq:sigma_out_from_sigma_in}\, .
\end{equation}
Considering that both modes are in their vacuum state initially, i.e. $\bm{\sigma}^{\lambda,\text{in}}_{I\tilde{I},\text{vac}}=\mathbb{I}_4$, the final state reads 
\begin{equation}
\bm{\sigma}^{\lambda,\text{out}}_{I\tilde{I},\text{vac}}=\begin{pmatrix}
\bm{\sigma}^{\lambda,\text{out}}_{I,\text{vac}} & \bm{C}^{\lambda,\text{out}}_{I\tilde{I},\text{vac}}\\
(\bm{C}^{\lambda,\text{out}}_{I\tilde{I},\text{vac}})^\top & \bm{\sigma}^{\lambda,\text{out}}_{\tilde{I},\text{vac}}
\end{pmatrix}, \label{eq:sigma_out}
\end{equation}
where
\begin{equation}
\bm{\sigma}^{\lambda,\text{out}}_{I,\text{vac}}=\bm{\sigma}^{\lambda,\text{out}}_{\tilde{I},\text{vac}}=(1+2|\beta^\lambda_{1,I}|^2)\mathbb{I}_2 \label{singlemodestate}\, ,
\end{equation}
are covariance matrices describing the local fluctuations of the single photon modes $(\lambda,I)$ and $(\lambda,\tilde{I})$, respectively, associated with their reduced density matrices.  On the other hand, 
\begin{equation}
\bm{C}^{\lambda,\text{out}}_{I\tilde{I},\text{vac}}
=2\begin{pmatrix}
\mathrm{Re}(\alpha^\lambda_{1,I}\bar{\beta}^\lambda_{1,I}) &
\mathrm{Im}(\alpha^\lambda_{1,I}\bar{\beta}^\lambda_{1,I})\\
\mathrm{Im}(\alpha^\lambda_{1,I}\bar{\beta}^\lambda_{1,I}) &
-\mathrm{Re}(\alpha^\lambda_{1,I}\bar{\beta}^\lambda_{1,I})
\end{pmatrix} \label{eq:C_matrix} \, ,
\end{equation}
is the matrix containing the cross-correlations between opposite-helicity  modes $I$ and $\tilde{I}$. The ``vac" subscript in $\bm{\sigma}^{\lambda,\text{out}}_{I\tilde{I},\text{vac}}$, and its constituent matrices, is kept as a reminder of the initial state of the modes before evolution. 

Since $|\beta^\lambda_{1,I}|>0$, we have that $\gamma^{\lambda,\text{out}}_I=\gamma^{\lambda,\text{out}}_{\tilde{I}}=\left(1+2|\beta^\lambda_{1,I}|^2\right)^{-1}<1$. Hence, both $(\lambda,I)$ and $(\lambda, \tilde{I})$ single-modes are in a mixed quantum state. In fact, Eq. (\ref{singlemodestate}) is precisely the covariance matrix of a thermal oscillator with mean occupation number $|\beta^\lambda_{1,I}|^2$, with  effective temperature  depending on the mode label $I$. However, their joint state remains pure since, using (\ref{sum1}) and (\ref{Bogomoduli}),
\bea
\det{\bm{\sigma}^{\lambda,\text{out}}_{I\tilde{I},\text{vac}}}&=&\det\left\{(1+2|\beta^\lambda_{1,I}|^2)^2\mathbb{I}_2 -(\bm{C}^{\lambda,\text{out}}_{I\tilde{I},\text{vac}})^\top\bm{C}^{\lambda,\text{out}}_{I\tilde{I},\text{vac}}\right \}=(1+4|\beta^\lambda_{1,I}|^4+4|\beta^\lambda_{1,I}|^2-4|\alpha^\lambda_{1,I}|^2|\beta^\lambda_{1,I}|^2)^2=1\, , 
\eea
which is expected since the modes in each block $\mathcal{B}^\lambda (I)$ evolve separately from the rest of the modes. Consequently, starting from a pure state $\hat{\sigma}^{\lambda,\text{in}}_{I\tilde{I}}$, such as the vacuum, the joint system remains pure. The fact that the reduced state of each mode transitions from a pure to a mixed signals the generation of entanglement in the partition $(I|\tilde{I})$. Our goal is  to quantify the amount of their entanglement. 

\subsection*{Entanglement quantification}
Given that their joint state is pure, one can use the von-Neumann entropy of either reduced state to quantify the amount of entanglement. The von-Neumann entropy of a single-mode Gaussian state is given by \cite{Serafini2017Quantum} 
\bea
S^{\lambda,\text{out}}_{V,I}=\frac{\nu^{\lambda,\text{out}}_{I}+1}{2}\log_2\frac{\nu^{\lambda,\text{out}}_{I}+1}{2}-\frac{\nu^{\lambda,\text{out}}_{I}-1}{2}\log_2\frac{\nu^{\lambda,\text{out}}_{I}-1}{2}, \label{eq:SV}
\eea
where $\nu^{\lambda,\text{out}}_{I,\text{vac}}$ is the positive symplectic eigenvalue of the $\bm{\sigma}^{\lambda, \text{out}}_{I,\text{vac}}$, i.e. the positive eigenvalue of the matrix $i\bm{\Omega}_2\bm{\sigma}^{\lambda,\text{out}}_{I,\text{vac}}$, which is $(1+2|\beta^\lambda_{1,I}|^2)$. We therefore find
\bea
S^{\lambda,\text{out}}_{V,I}=(1+|\beta^\lambda_{1,I}|^2)\log_2(1+|\beta^\lambda_{1,I}|^2)-|\beta^\lambda_{1,I}|^2\log_2 |\beta^\lambda_{1,I}|^2.\label{eq:entropy}
\eea
Because the two-mode state is pure, this reduced von Neumann entropy is also its bipartite entanglement entropy. In particular, the apparent thermality of each individual OUT mode arises from discarding its correlated partner, not from assuming a thermal IN state. However, the von-Neumann entropy does not properly estimate the entanglement if the initial two-mode state is not pure. Since we are interested in extending our analysis for initially mixed states, we employ \textit{logarithmic negativity} \cite{PhysRevLett.95.090503}; a faithful quantifier of entanglement even when the joint state is mixed, and which is based on the the \textit{Peres-Horodecki} or \textit{positivity of the partial transposition} (PPT) criterion \cite{PhysRevLett.77.1413,Horodecki1996} for bosonic systems.

For a two-mode Gaussian state, such as those in our setup, partial transposition with respect to the second mode acts in phase space as a reversal of its momentum quadrature, and is therefore implemented by the transformation
\begin{equation}
\widetilde{\bm\sigma}^{\lambda, \rm out}_{I,\text{vac}}=\bm T\bm\sigma^{\lambda, \rm out}_{I,\text{vac}}\bm T^\top,\qquad\bm T=\mathrm{diag}(1,1,1,-1).\label{eq:PT}
\end{equation}
Then, logarithmic negativity can be computed through
\begin{equation}
\text{LN}^{\lambda,\text{out}}_{I,\text{vac}}=\text{max}\left[0,-\log_2\tilde{\nu}^{\lambda}_{I,\text{vac}}\right], \label{eq:LN_Gaussian}
\end{equation}
where $\tilde{\nu}^{\lambda,\text{out}}_{I,\text{vac}}$ is the lowest (positive) symplectic eigenvalue of $\bm{\tilde\sigma}^{\lambda,\text{out}}_{I,\text{vac}}$. Using (\ref{eq:sigma_out}) and (\ref{eq:PT}), a straightforward calculation gives $\tilde{\nu}^{\lambda,\text{out}}_{I,\text{vac}}=(\sqrt{1+|\beta^\lambda_{1I}|^2}-|\beta^\lambda_{1I}|)^2$. From  (\ref{eq:LN_Gaussian}), one then finds
\begin{equation}
\LN^{\lambda,\text{out}}_{I,\text{vac}}=2\log_2\left(\sqrt{1+|\beta^\lambda_{1I}|^2}+|\beta^\lambda_{1I}|\right)=\frac{2}{\log 2}{\rm arcsinh}\, |\beta^\lambda_{1I}|. \label{eq:LN_beta}
\end{equation}
Notice that both the reduced von-Neumann entropy and the logarithmic negativity increase monotonically with the mean particle creation $|\beta^\lambda_{1I}|$, although they are distinct entanglement measures.

The logarithmic negativity $\LN^{R,\text{out}}_{I,\text{vac}}$ measures entanglement between $A^R_{1,I}$ and $\overline{A^L_{1,\widetilde I}}$, while $\LN^{L,\text{out}}_{I,\text{vac}}$ measures entanglement between $A^L_{1,I}$ and $\overline{A^R_{1,\widetilde I}}$. For the analytically soluble profile, which is parity even, the two chiral sectors have equal squeezing strengths  $|\beta^R_{1,I}|=|\beta^R_{-1,\tilde I}|=|\beta^L_{1,I}|$, and we obtain $\LN^{R,\text{out}}_{I,\text{vac}}=\LN^{L,\text{out}}_{I,\text{vac}}, \, \forall \, I$. Specifically, the exact Bogoliubov coefficients yield
\bea
\LN^{\lambda,\text{out}}_{I,\text{vac}}=\log_2\left[\frac{\tanh\!\left(\frac{\pi\Omega_{\rm out}}{2\sigma}\right)}{\tanh\!\left(\frac{\pi\Omega_{\rm in}}{2\sigma}\right)}\right]\, ,\label{eq:LNexact}
\eea
where we recall the expressions in (\ref{effectivefrequencies}). For $N>1$, $q_{mn}\neq0$ and $0<|v_1|<1$, one has $\Omega_{\rm out}>\Omega_{\rm in}$ and hence nonzero entanglement.   The equality of the two chiral-sector entanglement  reflects the symmetry of this background, rather than a general requirement of quantum field theory in moving media.
 
\begin{figure}[t]
\centering
\includegraphics[width=0.5\linewidth]{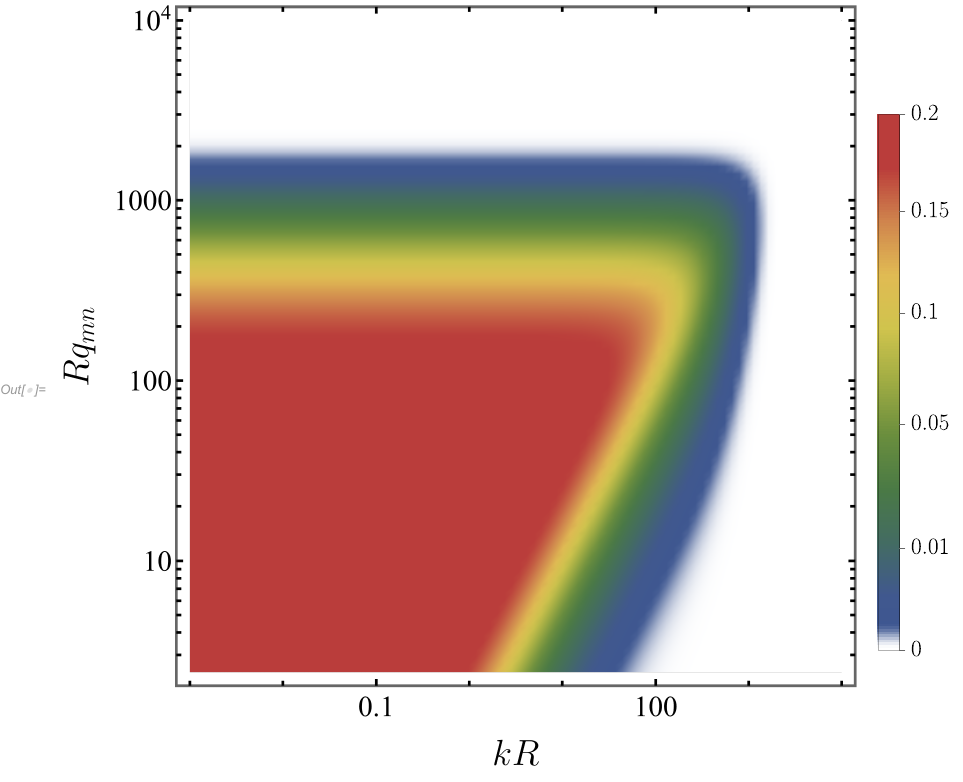}
\caption{Logarithmic negativity (\ref{eq:LNexact}) as a function of the longitudinal and transverse momenta $(k,q_{mn})$ for the   acceleration profile (\ref{eq:tanhA}), with  $N=1.5$, $v_1=0.6$ and $\sigma=1000R^{-1}$.  Entanglement is strongest in the infrared region $k< q_{mn}<\sigma$, where it approaches a maximum plateau, and is rapidly suppressed for $k\gtrsim q_{mn}$ or $q_{mn}\gtrsim\sigma$. The transverse momentum $q_{mn}$ is treated as continuous for visualization, although only discrete values are allowed.}
\label{fig:LNk}
\end{figure}

 Figure~\ref{fig:LNk} shows the logarithmic negativity as a function of the longitudinal and transverse momenta $(k,q_{mn})$, for $N=1.5$, $v_1=0.6$, and $\sigma=1000R^{-1}$. While the longitudinal momentum $k$ is continuous, the transverse momentum $q_{mn}$ takes discrete values determined by  $q_{mn}R=j_{mn}$, corresponding to discrete horizontal lines in the figure. The entanglement is concentrated in a bounded region of momentum space, exhibiting a constant maximum plateau in the infrared regime $k\ll q_{mn}\ll \sigma$.  Two distinct scales govern its suppression, each with a simple physical interpretation. For $k\gg q_{mn}$, the effective mass associated with transverse confinement becomes negligible compared with the longitudinal momentum. In this limit, the modes approach the behavior of massless fields in $(1+1)$ dimensions, where conformal invariance suppresses particle creation. On the other hand, for $q_{mn}\gg\sigma$, the characteristic frequency of the modes greatly exceeds the rate of variation of the background. Their evolution becomes approximately adiabatic, strongly suppressing particle creation and, consequently, entanglement generation. This behavior is consistent with Eq.~\eqref{eq:LNexact}, which depends on the dimensionless ratios $k/\sigma$ and $q_{mn}/\sigma$. Consequently, increasing $\sigma$ extends the region of appreciable entanglement to larger physical momenta, while preserving the same profile in terms of the rescaled momenta.

For fixed background parameters ($R$, $\sigma$, $N$, $v_1$), the maximum entanglement that can be generated between OUT modes can be inferred analytically. Using the inequality $\frac{\tanh y}{\tanh x}\leq \frac{y}{x}$ for $y\geq x>0$, we obtain
\bea
\LN^{\lambda,\text{out}}_{I,\text{vac}}(k,m,n) \leq \log_2\frac{\Omega_{\rm out}}{\Omega_{\rm in}}=\frac12\log_2\left[\frac{k^{2}+\frac{N^2-v_1^2}{N^2(1-v_1^2)} q_{mn}^{2}}{k^{2}+q_{mn}^{2}}\right]\leq \frac12\log_2\left(\frac{N^2-v_1^2}{N^2(1-v_1^2)}\right)\, .\label{eq:LNglobalmax}
\eea
The second inequality follows from $(N^2-v_1^2)/[N^2(1-v_1^2)]>1$ and the monotonicity of the logarithm, and is saturated for $k=0$ and $q_{mn}\neq0$. The first inequality is strict for any finite, nonzero transverse momentum $q_{mn}$, although it becomes asymptotically saturated in the  limit $q_{mn}\to 0$. Consequently, the global upper bound in Eq.~\eqref{eq:LNglobalmax} is not attained by any nontrivial mode, but can be approached as $q_{mn}\to0$ with $k/q_{mn}\to0$. However, the logarithmic negativity (\ref{eq:LNexact}) is only non-zero if $q_{mn}\neq 0$, with a minimum value $q_{01}=j_{01}/R$. Furthermore, it decreases monotonically with $|k|$ for fixed $q_{mn}>0$, and with $q_{mn}$ at $k=0$. Therefore, the maximum entanglement among the allowed modes is attained at $k=0$, $m=0$, and $n=1$, yielding
\bea
\LN^{\lambda,\text{out}}_{I,\text{vac}}(k,m,n)\leq \LN^{\lambda,\text{out}}_{I,\text{vac}}(0,0,1)=\log_2\left[\frac{\tanh\!\left( \frac{\pi j_{01}}{2R\sigma } \sqrt{\frac{N^2-v_1^2}{1-v_1^2}}\right)}{\tanh\!\left(\frac{\pi N j_{01}}{2 R \sigma}\right)}\right]\, ,
\eea
which approaches the global supremum (\ref{eq:LNglobalmax}) as $j_{01}/(R\sigma)\to 0$. 

This result also allows us to identify the background parameters that optimize entanglement generation in a potential experimental realization. The maximum logarithmic negativity increases monotonically with either $\sigma$ or $R$, approaching the global supremum (\ref{eq:LNglobalmax}) as $R\sigma\to\infty$. It also increases with the final dielectric velocity $v_1$, approaching $-\log_2 \tanh\left(\frac{\pi N j_{01}}{2 R \sigma}\right)$ as $v_1\to 1$, while  exhibiting quadratic suppression, $\LN_{\max}\propto v_1^2$, at low velocities. By contrast, the maximum entanglement vanishes both at $N=1$ and in the limit $N\to\infty$, implying the existence of an optimal refractive index $N_*>1$. For the  plateau region, $q_{01}\lesssim \sigma$, this can be estimated as
\bea
N_{*} \simeq v_{1}\sqrt{\frac{1+\sqrt{1+\frac{24 R^{2} \sigma^{2}\left(1-v_{1}^{2}\right)}{v_{1}^{4}\pi^{2} j_{01}^{2}}}}{2}}\, .
\eea
This expression provides an approximate prescription for selecting the refractive index that maximizes the entanglement generated between the lowest transverse modes.

\subsection*{Non-vacuum IN states}
In a realistic experimental setup, the quantum state of light will not be exactly the vacuum due to interactions with other systems. To minimally account for this type of noise, let us consider the situation that the initial quantum state is a thermal state at equilibrium temperature $T_{\text{E}}$. 

The Bogoliubov coefficients, and consequently, the scattering matrix (\ref{eq:Srealmatrix}) carrying the evolution remain the same as in the vacuum IN state. To obtain the new OUT state we just need to replace the vacuum IN covariance matrix in (\ref{eq:sigma_out_from_sigma_in}) with the covariance matrix of a thermal state
\bea
\bm{\sigma}^{\lambda,\text{in}}_{I\tilde{I},\text{th}}=(2\bar{n}_{\text{E},I}+1)\mathbb{I}_4, \label{eq:sigma_thermal}
\eea
where 
\bea
\bar{n}_{\text{E},I}=(e^{\hbar\, \omega^{\rm in}_{1I}/T_{\text{E}}}-1)^{-1}\, ,
\eea
is the mean photon number in modes $I$ and $\tilde{I}$ before the acceleration of the dielectric. Indeed, from (\ref{eq:quadratures}) and (\ref{eq:covdef}) the average number of  quanta with $I$ and $\tilde I$ can be computed as
\bea
\langle \hat N^{\lambda, \rm in}_{I}\rangle_{\rm th}=\langle \hat a^{\lambda\dagger}_{I}\hat a^{\lambda}_{I}\rangle_{\rm th}=\frac{1}{4}{\rm Tr}_I\, \bm{\sigma}^{\lambda,\text{in}}_{I\tilde{I},\text{th}}- \frac{1}{2}=n_{E,I} ,\label{eq:thermalNin}\\ 
\langle \hat N^{\lambda, \rm in}_{\tilde I}\rangle_{\rm th}=\langle \hat a^{\lambda\dagger}_{\tilde I}\hat a^{\lambda}_{\tilde I}\rangle_{\rm th}=\frac{1}{4}{\rm Tr}_{\tilde I}\, \bm{\sigma}^{\lambda,\text{in}}_{I\tilde{I},\text{th}}- \frac{1}{2}=n_{E,I} .\label{eq:thermalNin2}
\eea

Using  (\ref{eq:sigma_out_from_sigma_in}) the OUT covariance matrix can be written then as
\bea
\bm{\sigma}^{\lambda,\text{out}}_{I\tilde{I},\text{th}}=(2\bar{n}_{\text{E}}+1)\bm{\sigma}^{\lambda,\text{out}}_{I\tilde{I},\text{vac}}\, ,\label{eq:sigma_th}
\eea
in terms of the OUT covariance matrix of the initial vacuum given in (\ref{eq:sigma_out}).  The average number of OUT quanta increases to
\bea
\langle \hat N^{\lambda, \rm out}_{I}\rangle_{\rm th}=\frac{1}{4}{\rm Tr}_I\, \bm{\sigma}^{\lambda,\text{out}}_{I\tilde{I},\text{th}}- \frac{1}{2}=n_{E,I}+\left(2n_{E,I}+1\right)|\beta^\lambda_{I}|^2\, ,\label{eq:thermalNout}
\eea
where $2n_{E,I}+1$ is the familiar bosonic stimulation factor. From (\ref{eq:LN_Gaussian}), the  logarithmic negativity of the OUT state reads
\bea
\mathrm{LN}^{\lambda,\mathrm{out}}_{I,\mathrm{th}}=\max\left\{0,\,\mathrm{LN}^{\lambda,\mathrm{out}}_{I,\mathrm{vac}}-\log_2(2\bar{n}_E+1)\right\}\, ,\label{eq:LN_th} 
\eea
where $\mathrm{LN}^{\lambda,\mathrm{out}}_{I,\mathrm{vac}}$ is the logarithmic negativity in the case of the vacuum IN state, given by (\ref{eq:LN_beta}). For the exactly soluble model, Eq.~\eqref{eq:LNexact} yields the fully analytic result
\bea
\LN^{\lambda,\rm th}_{I}=\max\left\{0,\log_2\left[\frac{\tanh\!\left(\pi\Omega_{\rm out}/2\sigma\right)}{\tanh\!\left(\pi\Omega_{\rm in}/2\sigma\right)}\tanh\!\left(\frac{\hbar \omega_{1I}^{\rm in}}{2T_E}\right)\right]\right\}.\label{eq:LNthermalexact}
\eea

We notice that, contrary to $\mathrm{LN}^{\lambda,\mathrm{out}}_{I,\mathrm{vac}}$, the new $\mathrm{LN}^{\lambda,\mathrm{out}}_{I,\mathrm{th}}$ is not positive-definite for all $|\beta^\lambda_{I,\mathrm{th}}|>0$, i.e. there can be particle production without the generation of entanglement if thermal noise is sufficiently big. From (\ref{eq:LN_th}), the condition for entanglement to be produced when the initial state is thermal is $\mathrm{LN}^{\lambda,\mathrm{out}}_{I,\mathrm{th}}>0$, leading to
\bea
|\beta^\lambda_{1,I}|^2>\frac{\bar{n}_E^2}{2\bar{n}_E+1},
\eea
where the RHS indicates a threshold for entanglement generation. Equivalently, using (\ref{eq:LNexact}),
\bea
\frac{\tanh\left(\frac{\pi\Omega_{\mathrm{out}}}{2\sigma}\right)}{\tanh\left(\frac{\pi\Omega_{\mathrm{in}}}{2\sigma}\right)}>2\bar{n}_E+1\, .
\eea
In summary, the effect of noise, leading to mixed initial quantum states, is to suppress entanglement, and even eliminated completely if the particle creation process is not strong enough.

Not all non-vacuum initial states have a negative impact on the production of entanglement. It is known that initial squeezing can amplify the amount of entanglement in a two-mode squeezing process, even when the initial state is unentangled. This idea has already been introduced in the analogue Hawking effect \cite{PhysRevLett.128.091301, PhysRevD.106.105021}, superradiance \cite{PhysRevD.107.085009}, analogue cosmological particle production \cite{PhysRevA.109.013305}, and in the Schwinger effect \cite{p4hy-cw4l}.

To illustrate this idea, we apply a single-mode squeezing operator to each of the two modes $I$ and $\tilde{I}$, choosing identical squeezing strengths and phases for simplicity. The squeezing operator is defined as
\bea
\hat{S}_J^{\lambda,\text{in}}(\xi,\theta)=\exp\left[\frac{\xi}{2}\left(e^{-i\theta}(\hat{a}_J^{\lambda,\text{in}})^2-e^{i\theta}(\hat{a}_J^{\lambda,\text{in}\dagger})^2\right)\right],
\eea
where $J\in \{I,\tilde{I}\}$,  $\xi\geq 0$ denotes the squeezing strength, and $\theta$ the squeezing phase. Choosing $\theta=\pi$ for both modes, the resulting initial state is a tensor product of two single-mode squeezed thermal states and is therefore separable. Its covariance matrix reads
\bea
\bm{\sigma}^{\lambda,\text{in}}_{I\tilde{I},\text{sq+th}}=(2\bar{n}_E+1)\,\operatorname{diag}\left(e^{2\xi},e^{-2\xi},e^{2\xi},e^{-2\xi}\right)\, . 
\label{nonvacuumIN}
\eea
For $\theta\neq \pi$ we have  $\bm{\sigma}^{\lambda,\text{in}}_{I\tilde{I},\text{sq+th}}(\theta)=\mathcal{R}\left(\frac{\theta-\pi}{2}\right) \bm{\sigma}^{\lambda,\text{in}}_{I\tilde{I},\text{sq+th}}(\pi) \mathcal{R}^{T}\left(\frac{\theta-\pi}{2}\right)$, where $\mathcal R(\varphi)=R(\varphi)\oplus R(\varphi)$, with $R(\varphi)$ denoting the two-dimensional rotation matrix. Consequently, the effect of an arbitrary squeezing phase $\theta\neq \pi$ in (\ref{eq:sigma_out_from_sigma_in}) can be absorbed into a redefinition of the symplectic transformation, $\bm S^\lambda_{I}\to \bm S^\lambda_{I} \mathcal{R}(\frac{\theta-\pi}{2})$. Equivalently, from  (\ref{eq:Srealmatrix}) this amounts to a phase redefinition of the Bogoliubov coefficients, 
\bea
\{\alpha^\lambda_{h,I},\beta^\lambda_{h,I} \}\to \{\alpha^\lambda_{h,I}e^{ih\frac{\theta-\pi}{2}},\beta^\lambda_{h,I}e^{ih\frac{\theta-\pi}{2}}\}\, , \label{angle}
\eea
which can be implemented after performing the calculation for $\theta=\pi$. We therefore restrict the following derivation to this choice, without loss of generality for the subsequent extension to arbitrary squeezing phases.

Inserting Eq. (\ref{nonvacuumIN}) in (\ref{eq:sigma_out_from_sigma_in}), we find that the OUT state has a covariance matrix given by
\begin{equation}
\bm{\sigma}^{\lambda,\text{out}}_{I\tilde{I},\text{sq+th}}=(2\bar{n}_E+1)
\begin{pmatrix}
\bm{A}^\lambda_I & \bm{C}^\lambda_I\\
(\bm{C}^\lambda_I)^\top & \bm{B}^\lambda_I
\end{pmatrix},
\end{equation}
where
\begin{align}
\bm{A}^\lambda_I &=(1+2|\beta^\lambda_{1,I}|^2) \cosh(2\xi)\mathbb{I}_2+\sinh(2\xi)\,\bm{K}\left((\alpha^\lambda_{1,I})^2+(\beta^\lambda_{-1,I})^2\right), \label{matrixA}\\
\bm{B}^\lambda_I&=(1+2|\beta^\lambda_{1,I}|^2)\cosh(2\xi)\mathbb{I}_2+\sinh(2\xi)\,\bm{K}\left((\bar{\beta}^\lambda_{1,I})^2+(\bar{\alpha}^\lambda_{-1,I})^2\right), \label{matrixB}\\
\bm{C}^\lambda_I&=2\cosh(2\xi)\,\bm{K}(\alpha^\lambda_{1,I}\bar{\beta}^\lambda_{1,I})+\sinh(2\xi)\,\bm{R}(\alpha^\lambda_{1,I}\beta^\lambda_{1,I}+\beta^\lambda_{-1,I}\alpha^\lambda_{-1,I})\, , \label{matrixC}
\end{align}
and the matrices $\bm{K}$ and $\bm{R}$ are defined as
\begin{equation}
\bm{K}(z)=\begin{pmatrix}
\operatorname{Re}(z) & \operatorname{Im}(z)\\
\operatorname{Im}(z) & -\operatorname{Re}(z)
\end{pmatrix},
\qquad
\bm{R}(z)=\begin{pmatrix}
\operatorname{Re}(z) & -\operatorname{Im}(z)\\
\operatorname{Im}(z) & \operatorname{Re}(z)
\end{pmatrix}\, .
\end{equation}
 Using (\ref{eq:PT}) we obtain the partial transpose of  $\bm{\sigma}^{\lambda,\text{out}}_{I\tilde{I},\text{sq+th}}$, which produces
\begin{equation}
\bm{\tilde \sigma}^{\lambda,\text{out}}_{I\tilde{I},\text{sq+th}}=(2\bar{n}_E+1)
\begin{pmatrix}
\bm{A}^\lambda_I & \bm{C}^\lambda_IZ\\
Z(\bm{C}^\lambda_I)^\top & Z\bm{B}^\lambda_I Z
\end{pmatrix}, \label{PToutnonvacuum}
\end{equation}
with $Z={\rm diag}\{1,-1\}$. To obtain the symplectic eigenvalues of $\bm{\tilde \sigma}^{\lambda,\text{out}}_{I\tilde{I},\text{sq+th}}$, we need to solve the polynomic equation
\bea
\det(\lambda \mathbb I_4-i\Omega_4 \bm{\tilde \sigma}^{\lambda,\text{out}}_{I\tilde{I},\text{sq+th}})&=&(\lambda^2-\tilde\nu^2_+)(\lambda^2-\tilde\nu^2_-)=\lambda^4+\frac{1}{2}{\rm Tr}\, ((\Omega_4 \bm{\tilde \sigma}^{\lambda,\text{out}}_{I\tilde{I},\text{sq+th}})^2)\lambda^2+\det(i\Omega_4 \bm{\tilde \sigma}^{\lambda,\text{out}}_{I\tilde{I},\text{sq+th}})=0\, . \label{roots}
\eea
First, we note that 
\bea
\det(i\Omega_4 \bm{\tilde \sigma}^{\lambda,\text{out}}_{I\tilde{I},\text{sq+th}})=\det(\bm{\tilde \sigma}^{\lambda,\text{out}}_{I\tilde{I},\text{sq+th}})=\det(\bm{ \sigma}^{\lambda,\text{out}}_{I\tilde{I},\text{sq+th}})=\det(\bm{ \sigma}^{\lambda,\text{in}}_{I\tilde{I},\text{sq+th}})=(2\bar{n}_E+1)^4\, ,
\eea
where in the first equality we used $\det(i\Omega_4)=1$;  in the second we used (\ref{eq:PT});  in the third we used (\ref{eq:sigma_out_from_sigma_in}) and  the identity $\det S_I^\lambda=1$ inferred from (\ref{eq:symplecticmatrix}); and in the fourth equality we used (\ref{nonvacuumIN}). Second, taking into account $\Omega_4=\Omega_2 \oplus \Omega_2$, from (\ref{PToutnonvacuum}) we obtain 
\bea
{\rm Tr}\, ((\Omega_4 \bm{\tilde \sigma}^{\lambda,\text{out}}_{I\tilde{I},\text{sq+th}})^2)&=&(2\bar{n}_E+1)^2 \left[{\rm Tr}\, ((\Omega_2\bm{A}^\lambda_I)^2 )+{\rm Tr}\, ((\Omega_2Z\bm{B}^\lambda_IZ)^2 )+2{\rm Tr}\, (\Omega_2\bm{C}^\lambda_IZ \Omega_2Z(\bm{C}^\lambda_I)^T  )\right]\nonumber \, .
\eea
Using the  identity $X\Omega_2 X^T=\det X \Omega_2$ for a  $2\times 2$ matrix $X$, we get ${\rm Tr}\, ((\Omega_2\bm{A}^\lambda_I)^2 )=-2 \det \bm{A}^\lambda_I$, ${\rm Tr}\, ((\Omega_2Z\bm{B}^\lambda_IZ)^2 )=-2 \det \bm{B}^\lambda_I$, and ${\rm Tr}\, (\Omega_2\bm{C}^\lambda_IZ \Omega_2Z(\bm{C}^\lambda_I)^T  )=2\det \bm{C}^\lambda_I$. From (\ref{matrixA})-(\ref{matrixC}) and the Bogoliubov identities (\ref{sum2}), (\ref{ortoidentity1}) and (\ref{ortoidentity2}), a straightforward but long calculation eventually yields
\bea
{\rm Tr}\, ((\Omega_4 \bm{\tilde \sigma}^{\lambda,\text{out}}_{I\tilde{I},\text{sq+th}})^2)&=&-2(2\bar{n}_E+1)^2 \left(2+16X^2\right)\, ,
\eea
with 
\bea
X= |\beta_{1I}^\lambda|\sqrt{1+|\beta_{1I}^\lambda |^{2}}\sqrt{1+\sinh ^{2}(2 \xi) \sin ^{2}\delta_I^\lambda}\, ,
\eea
and $\delta_I^\lambda=(\arg \beta_{1I}^{\lambda}+\arg \alpha_{1I}^{\lambda})$. The lowest positive root of (\ref{roots}) is $\tilde \nu_{I,\rm sq+th}^\lambda=(2\bar{n}_E+1)(\sqrt{1+4X^2}-2X)=(2\bar{n}_E+1)e^{-{\rm arcsinh}\, 2X}$. Thus, the logarithmic negativity (\ref{eq:LN_Gaussian}) can be expressed analytically as
\bea
\boxed{
\mathrm{LN}^{\lambda,\text{out}}_{I,\text{sq+th}}=\max\left\{0,\,\frac{\operatorname{arcsinh}\left[2|\beta_{1I}^\lambda|\sqrt{1+|\beta_{1I}^\lambda |^{2}}\sqrt{1+\sinh ^{2}(2 \xi) \sin ^{2}(\arg \beta_{1I}^{\lambda}+\arg \alpha_{1I}^{\lambda}+\theta)}\right]}{\ln 2}-\log_2(2\bar{n}_E+1)\right\},} \label{finalnegativity}
\eea
which agrees with (\ref{eq:LN_beta}) in the vacuum limit $T_E=\xi=0$ after using the identity ${\rm arcsinh}(2x\sqrt{1+x^2}) = 2{\rm arcsinh}(x)$. In this expression we have already reincorporated the squeezing angle $\theta$  through (\ref{angle}).

For a fixed nonzero $|\beta^\lambda_{1I}|$, whether the OUT state contains entanglement depends on the competition between thermal noise $\bar n_E$ and initial squeezing $\xi$. To optimize the effect of initial squeezing, we choose the initial phase to be $\theta_I=\frac{\pi}{2}-\arg \alpha_{1I}^{\lambda}-\arg \beta_{1I}^{\lambda}$. Note that this choice is mode-dependent, i.e., one needs to adjust $\theta$ accordingly for each mode label $I$ at the state preparation stage. For this optimal initial squeezing phase, the logarithmic negativity increases monotonically with $\xi$ once the entanglement threshold is exceeded. Consequently, for any finite thermal occupation $\bar n_E$, sufficiently strong initial squeezing can restore entanglement in the OUT state.

\begin{figure}[p]
\centering
\includegraphics[width=0.34\linewidth]{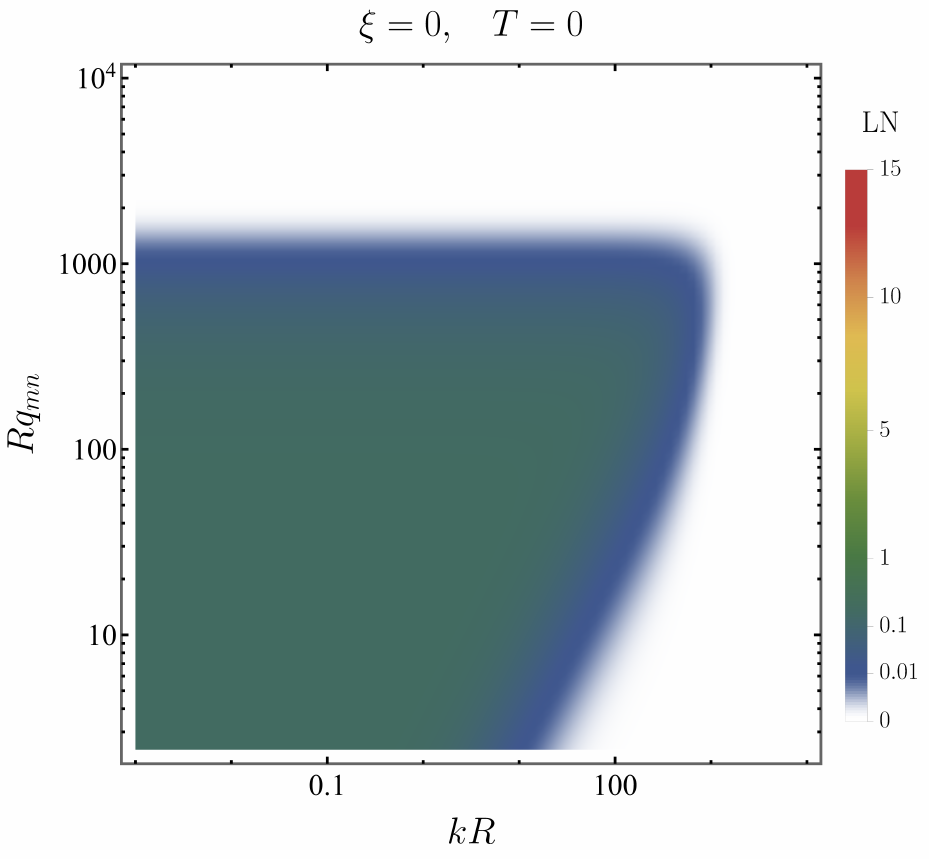} \includegraphics[width=0.34\linewidth]{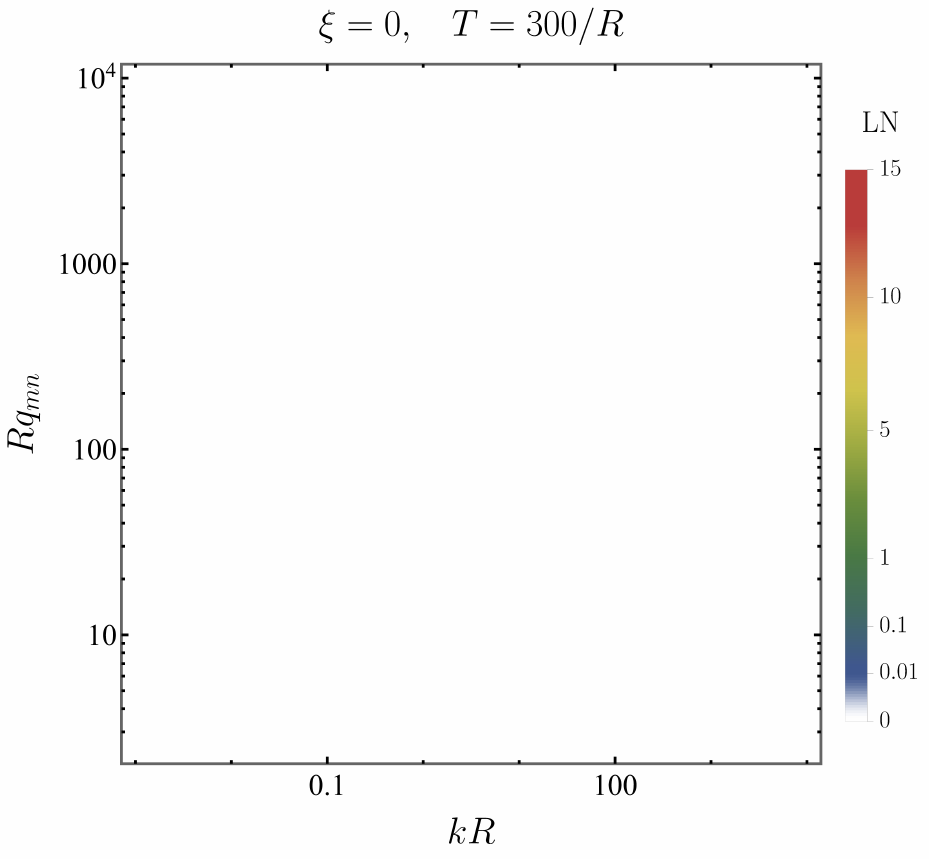} \\
\includegraphics[width=0.34\linewidth]{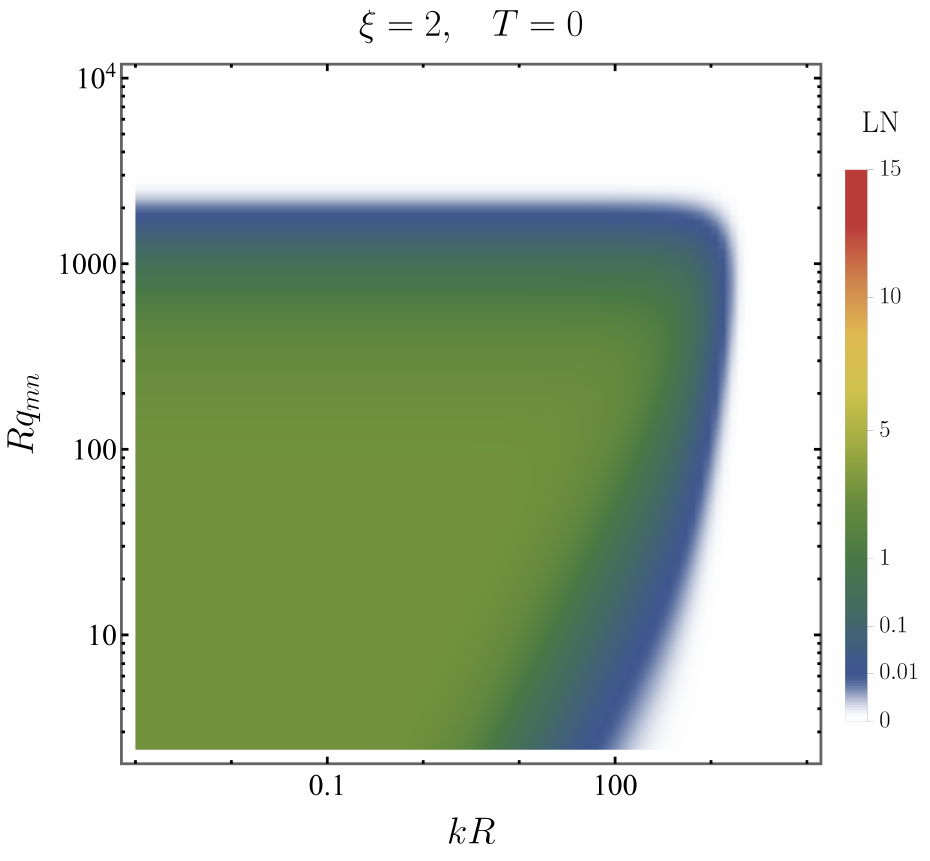} \includegraphics[width=0.34\linewidth]{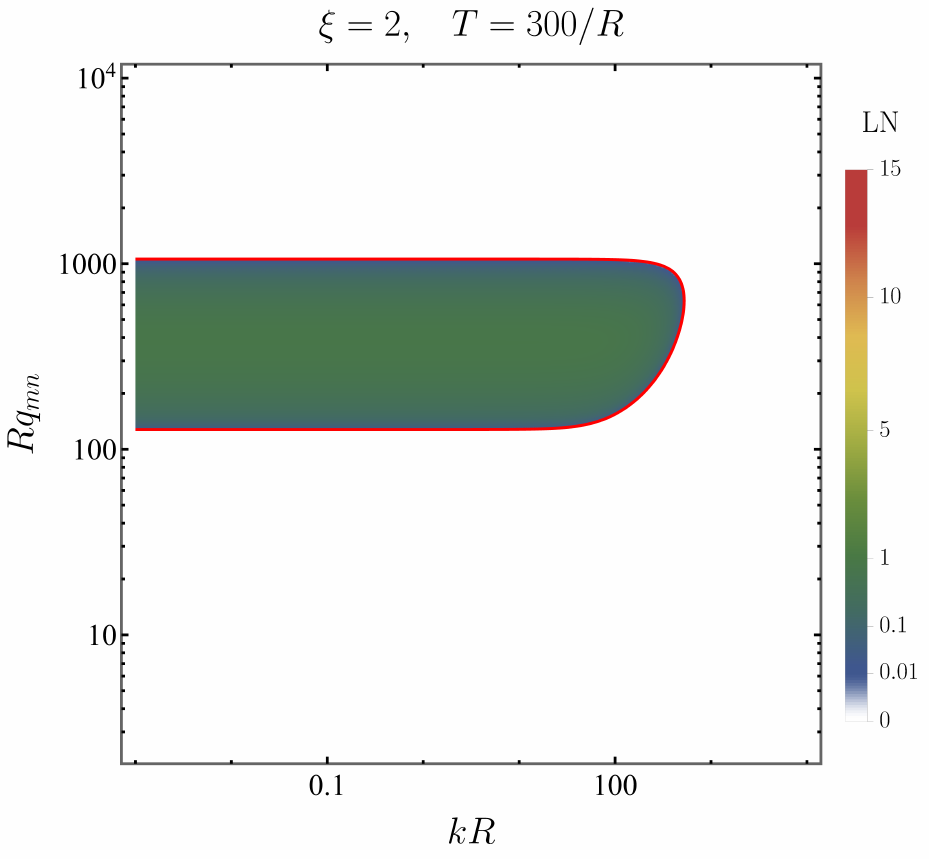}\\
\includegraphics[width=0.34\linewidth]{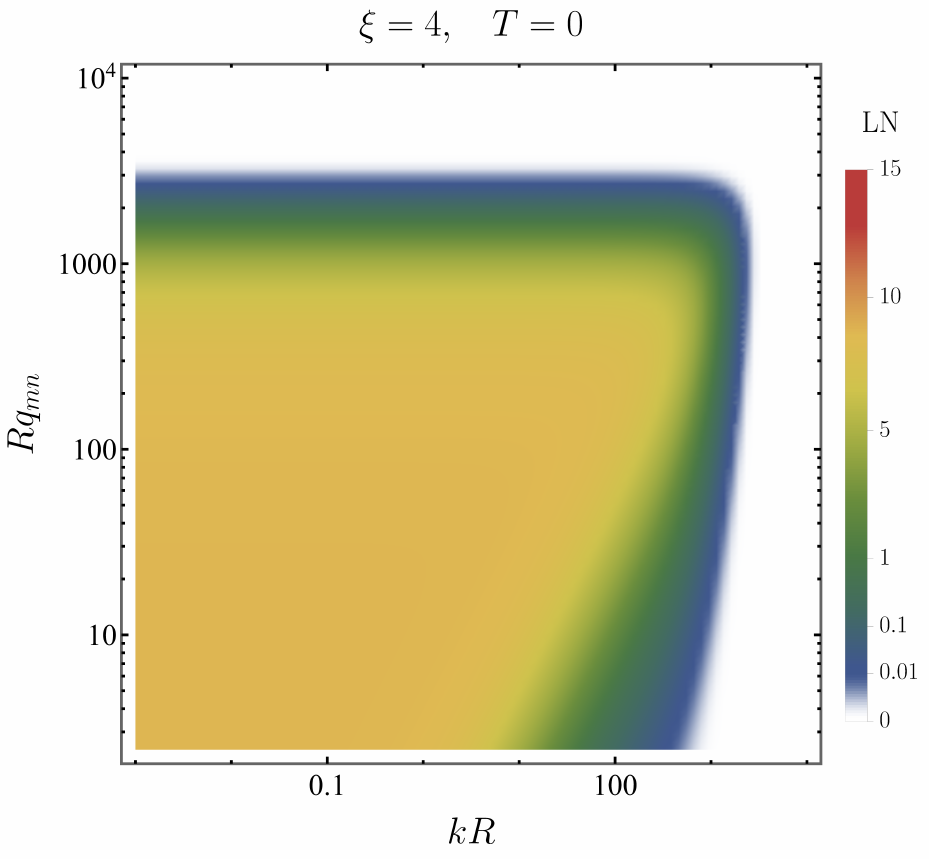}\includegraphics[width=0.34\linewidth]{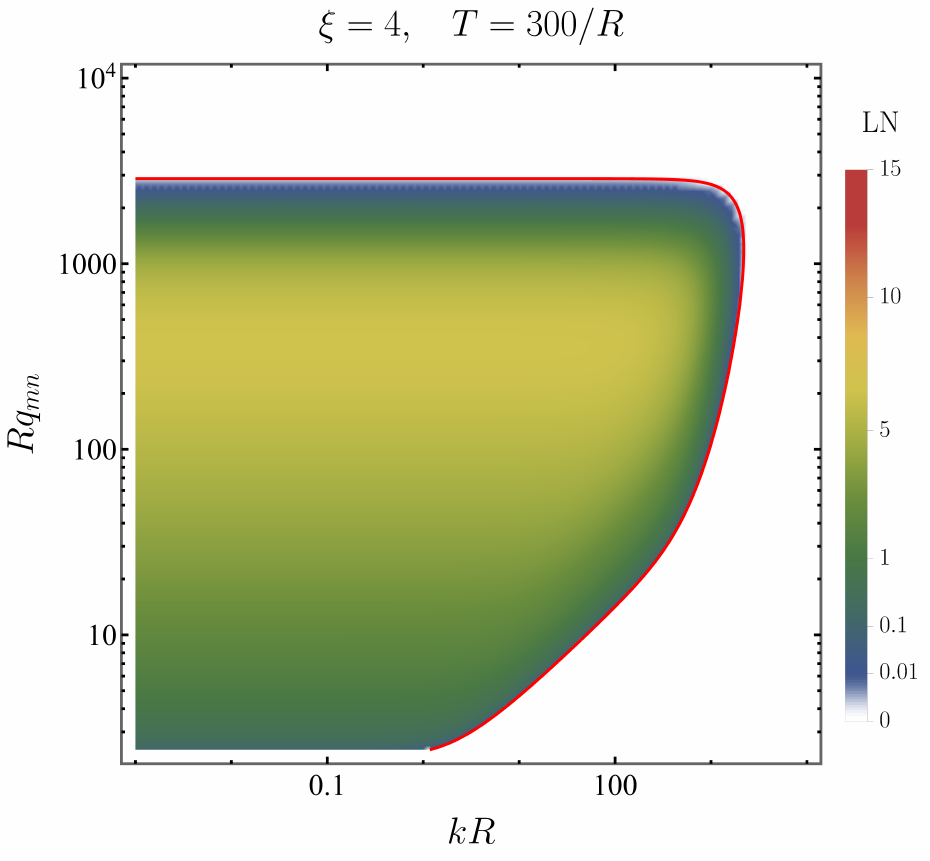}\\
\includegraphics[width=0.34\linewidth]{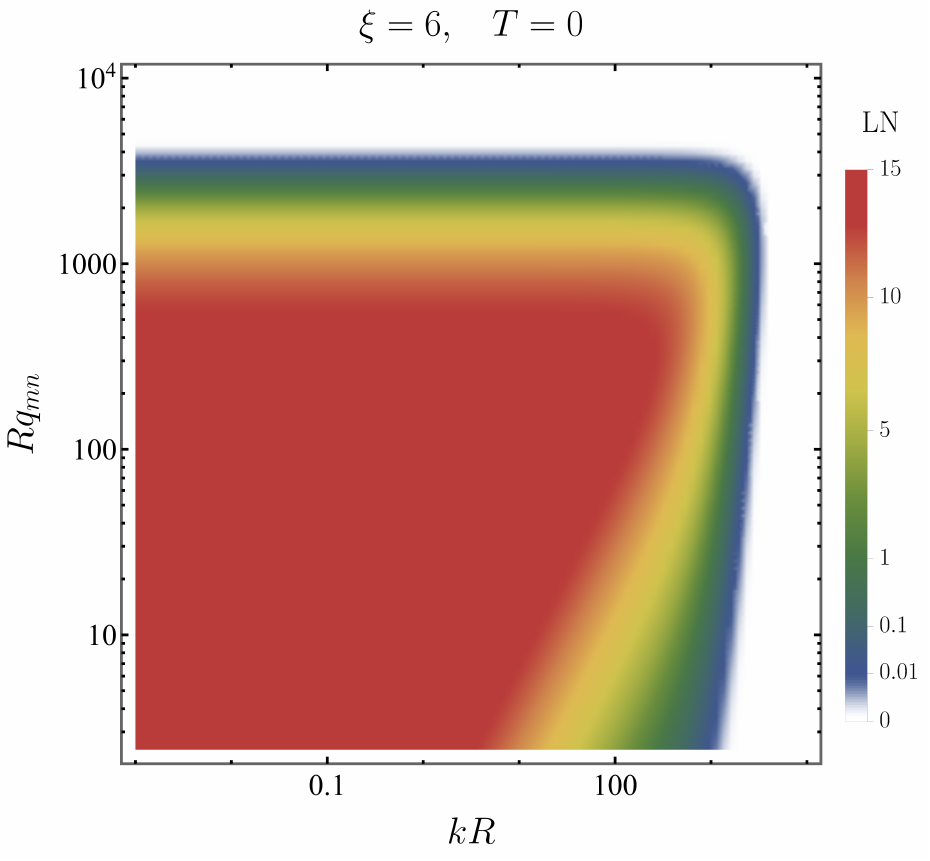}\includegraphics[width=0.34\linewidth]{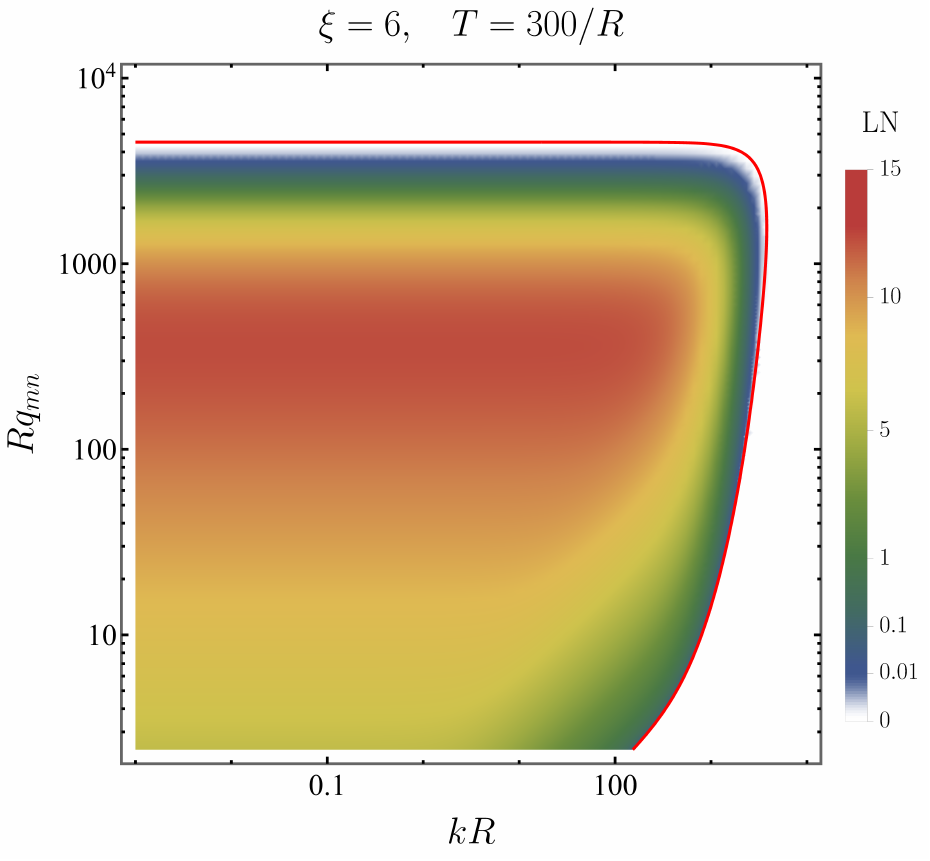}
\caption{Logarithmic negativity (\ref{finalnegativity}) as a function of the longitudinal and transverse momenta $(k,q_{mn})$ for the acceleration profile (\ref{eq:tanhA}), with  $N=1.5$, $v_1=0.6$ and $\sigma=1000R^{-1}$, and squeezing phase  $\theta=\theta_I$. The rows correspond to increasing values of the initial squeezing parameter, $\xi=0,2,4,6$, while the columns correspond to initial temperatures $T_E=0$ (left) and $T_E=300\hbar R^{-1}$ (right). The red contour  in the right panel marks the boundary between regions of non-vanishing and vanishing entanglement. Sufficiently strong initial squeezing can overcome thermal suppression and generate substantial entanglement even at finite temperature.
}
\label{fig:LNstimmax}
\end{figure}

Figure~\ref{fig:LNstimmax} illustrates the combined effects of initial squeezing and thermal fluctuations on the entanglement generated by the dielectric acceleration. In the absence of initial squeezing ($\xi=0$), entanglement is concentrated in a bounded region of momentum space for $T_E=0$, while it is completely suppressed at the finite temperature $T_E=300\hbar R^{-1}$. Introducing initial squeezing substantially enhances the logarithmic negativity, giving rise to a pronounced band of entangled modes that extends over a broader range of longitudinal momenta. As $\xi$ increases, this region also extends towards smaller transverse momenta, while the magnitude of the entanglement grows significantly. Although thermal fluctuations reduce the logarithmic negativity, sufficiently strong initial squeezing can compensate for this suppression, allowing entanglement to survive even at non-zero temperature.

An interesting feature of Fig.~\ref{fig:LNstimmax} is the emergence of a pronounced band of entanglement at transverse momenta of order $T_E/\hbar \lesssim q_{mn}\lesssim\sigma$ with $k\lesssim q_{mn}$. This behavior can be understood as the result of competing infrared and ultraviolet suppression mechanisms. While the dynamical generation of entanglement is suppressed at momenta much larger than the characteristic acceleration scale $\sigma$ (because particle creation does not take place), thermal fluctuations preferentially suppress low-frequency modes, effectively removing the infrared plateau present in the vacuum case. The competition between these effects favors an intermediate range of transverse momenta $T_E/\hbar \lesssim q_{mn}\lesssim\sigma$. Initial squeezing further enhances the entanglement and can extend this region towards lower transverse momenta, partially overcoming the suppression caused by thermal fluctuations.

\begin{figure}[p]
\centering
\includegraphics[width=0.6\linewidth]{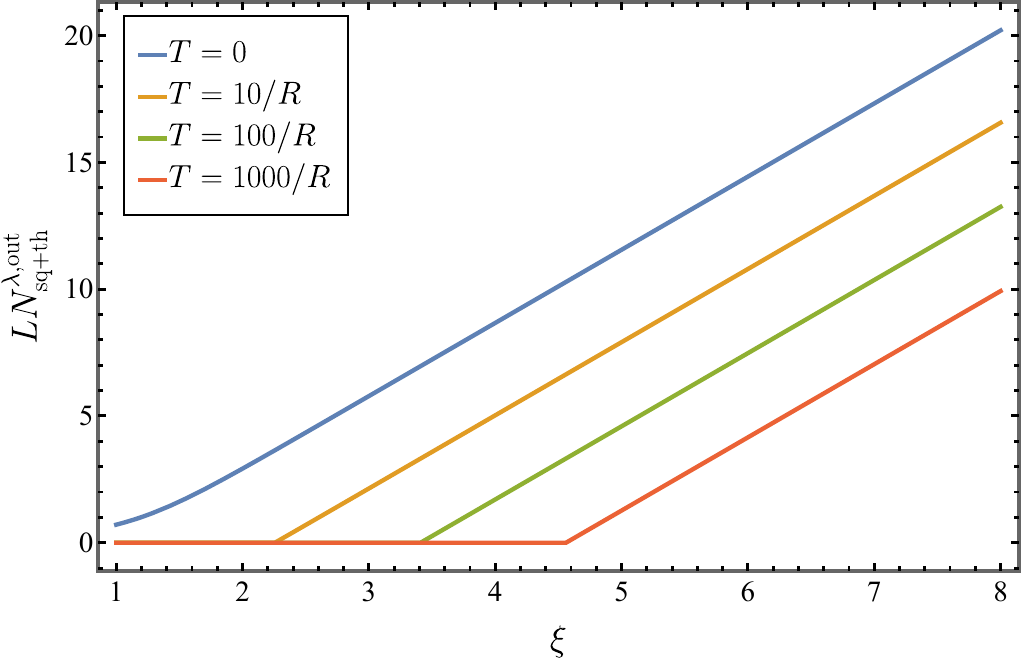} 
\caption{Logarithmic negativity (\ref{finalnegativity}) of the dominant mode ($k=10^{-2}$, $m=0$, $n=1$) as a function of the initial squeezing amplitude $\xi$, for different initial temperatures $T$. The remaining parameters are fixed at $N=1.5$, $v_1=0.6$, $\sigma=1000R^{-1}$, and $\theta=\theta_I$. Non-zero initial temperatures can introduce an entanglement threshold, which can be overcome by sufficiently strong initial squeezing. }
\label{fig:LN_sq_th_k_eq_0p01_q_01}
\end{figure}

%%%%%%%%%%%%%%%%%%%%%%%%%%%%
\section{Conclusions}
\label{conclusions}
%%%%%%%%%%%%%%%%%%%%%%%%%%%%

In this work, we have investigated  spontaneous photon creation and quantum entanglement in a cylindrical waveguide filled with an accelerating dielectric medium. Our central result is the identification of an optical analogue of an anisotropically expanding universe. Starting from the macroscopic Maxwell theory of a homogeneous, isotropic, nondispersive dielectric, we have shown that its dynamics admits an exact description in terms of the Gordon optical metric. For a time-dependent longitudinal velocity of the medium, this metric can be brought into the form of a locally rotationally-symmetric Bianchi type-I cosmological spacetime. Importantly, this correspondence holds at the level of the complete electromagnetic field theory, rather than merely within the geometrical-optics approximation.

To study the quantum dynamics of the confined electromagnetic field, we have developed a covariant variational formulation incorporating electric-magnetic duality-preserving boundary conditions. Working with self-dual  potentials, we have constructed the corresponding conserved symplectic structure and obtained the complete set of electromagnetic modes allowed inside the waveguide. Their dynamics can be reduced to a single second-order equation, which is equivalent to the mode equation of a massive scalar field in an effective (1+1)-dimensional expanding universe, with the transverse waveguide momentum acting as an effective mass. This correspondence provides a direct connection between the dielectric waveguide and the standard framework of cosmological particle creation.

Using the resulting symplectic structure, we have constructed the asymptotic IN and OUT quantizations and determined the Bogoliubov transformations induced by the acceleration of the dielectric. For a particular time dependence of the effective cosmological scale factor, these coefficients can be obtained analytically, providing an explicit characterization of the photon production spectrum. We have also shown that, although the evolution produces nontrivial mixing between positive- and negative-frequency modes, the total numbers of right- and left-handed photons created from the vacuum are equal. Thus, the time-dependent background considered here generates photon pairs without producing a net integrated helicity asymmetry.

We have further investigated the quantum correlations associated with this particle creation process using the Gaussian-state formalism. The Bogoliubov evolution couples electromagnetic modes of opposite helicity, giving rise to two-mode squeezed states when the initial state is the IN vacuum. We have characterized the resulting entanglement through the logarithmic negativity, obtaining an explicit analytical expression for the solvable acceleration profile. In particular, the entanglement is enhanced as the evolution approaches the sudden-interpolation regime, while it becomes suppressed at sufficiently large longitudinal and transverse momenta. These results illustrate how the familiar quantum correlations of cosmological particle creation emerge in a fully optical analogue-gravity setting.

An interesting direction for future research is the possibility of generating an asymmetric population of right- and left-handed photons, and the associated quantum entanglement. The Gordon geometry considered in this work has a vanishing gravitational Chern-Pontryagin integral, $\int_M d^4 x\sqrt{-g} R_{abcd}{^*R}^{abcd}=0$, and therefore does not possess this particular geometric source of chirality. More general choices of the dielectric four-velocity in Eq. (\ref{eq:Gordonmetric}) could lead to effective optical geometries with a nonvanishing Chern-Pontryagin, introducing an intrinsic chirality into the background. In view of the electromagnetic duality anomaly in curved spacetime \cite{PhysRevLett.118.111301, PhysRevD.98.125001, doi:10.1142/S0218271817420019, sym10120763, PhysRevLett.124.211301, PhysRevD.104.065012}, such configurations are natural candidates for investigating helicity-asymmetric photon production in analogue gravity systems. A complementary possibility is to introduce chirality through the boundary conditions rather than through the bulk geometry. In a parallel study, we investigate the implementation of quasiperiodic boundary conditions along the longitudinal direction of the waveguide, which provide an additional chiral structure and can lead to asymmetric photon creation even in otherwise parity-symmetric geometries.

Overall, our results establish a self-consistent framework for studying cosmological particle creation and Gaussian entanglement in an accelerating dielectric waveguide. Beyond the explicit solutions obtained here, the model offers a setting in which the interplay between effective spacetime geometry, electromagnetic helicity, boundary conditions, and quantum correlations can be explored systematically.

\appendix

%%%%%%%%%%%%%%%%%%%%%%%%%%%%%%%%%%%%%%%
\section{Residual gauge freedom in the Lorenz gauge}
\label{residualgauge}
%%%%%%%%%%%%%%%%%%%%%%%%%%%%%%%%%%%%%%%

The Lorenz condition $\nabla_a A^{R,a}=0$ does not completely fix the gauge freedom $A_a^R\to A_a^R +\nabla_a\chi$, since it still allows residual gauge transformations generated by scalar fields satisfying the massless Klein-Gordon equation, $\Box \chi=0$. For separable solutions of the form $\chi(t,\rho,\phi,z)\sim e^{-\ii(kz+m\phi)}\chi_1(t)\chi_2(\rho)$, the Klein-Gordon equation separates into the radial Bessel equation
\bea
\left(\frac{d^2}{d\rho^2}+\frac{1}{\rho}\frac{d}{d\rho}+q^2-\frac{m^2}{\rho^2}\right)\chi_2=0\, ,
\eea
and the temporal equation
\bea
\ddot\chi_1-\frac{2i(N^2-1)v \Big[k(v^2-1)-i\dot v\Big]}{(N^2-v^2)(v^2-1)}\dot\chi_1+ \small \frac{ik(N^2-1)(1+v^2)\dot v-(1-v^2)\big(k^2+q^2-(k^2N^2+q^2)v^2\big)}{(N^2-v^2)(v^2-1)}\chi_1=0 \, , \label{chievolution}
\eea
where $q$ is the separation constant. 

For $q\neq 0$ the regular solutions of the Bessel equations are $\chi_2(\rho)\sim J_m(q\rho)$. In this case, the residual gauge freedom can be completely fixed by imposing the additional condition $\bar m^aA_a^R=0$, as in Eq. (\ref{eq:gauges}) of the main text. Indeed, requiring this condition to be preserved under a residual gauge transformation gives
\bea
\bar m^a \nabla_a \chi =\frac{e^{-\ii(kz+m\phi)}}{\sqrt{2}} q \, J_{m-1}(q\rho)\chi_1(t)=0\, ,
\eea
which implies $\chi_1(t)=0$ and hence $\chi(t,\rho,\phi,z)=0$. This gauge condition can always be reached within the class of regular separable solutions considered here. From (\ref{eq:ansatz0}) and (\ref{eq:radial}) we get $\bar m^a A_a^R=e^{-\ii(kz+m\phi)}a_{+,1}^R(t)J_{m-1}(q\rho)$. The Maxwell equation (\ref{eq:Mperp}) implies that $a_{+,1}^R(t)$ satisfies  the same 2nd-order differential equation as $\chi_1(t)$ obtained from $\Box\chi=0$. Consequently, a residual gauge transformation with $\chi_1(t)\propto a_{+,1}^R(t)$ preserves the Lorenz condition and can be chosen to cancel this component identically. Thus, the condition $\bar m^aA_a^R=0$ is both attainable and sufficient to eliminate the residual gauge freedom for $q\neq0$.

The situation is different for $q=0$. In this case, the regular radial solutions are $\chi_2(\rho)\sim \rho^{|m|}$, and the requirement that $\bar m^aA_a^R=0$ be preserved becomes
\bea
(m+|m|)\rho^{|m|-1}\chi_1(t)=0\, . \label{residualq=0}
\eea
This condition eliminates the residual gauge freedom  for $m>0$, but imposes no restriction on $\chi_1(t)$ when $m\leq 0$. More importantly, Eqs.~(\ref{eq:ansatz0}) and (\ref{eq:radial}) give $\bar m^aA_a^R=e^{-\ii(kz+m\phi)} a_{+,1}^R(t)\rho^{|m-1|}$, whose radial dependence does not match that of the corresponding residual gauge variation for $m\leq0$. Consequently, an alternative gauge fixing is required for $q=0$.

In our problem, it is also convenient to choose a gauge in which $A_t^R=A_z^R=0$ at the cylindrical boundary, so that the reduced
symplectic structure (\ref{symplecticfundamental}) remains applicable. For the separable solutions (\ref{eq:ansatz0}), these conditions imply
$A_t^R=A_z^R=0$ throughout the bulk, which is equivalent to $n^aA_a^R=\ell^aA_a^R=0$. The electromagnetic boundary conditions, being formulated in terms of the field strength, are invariant under gauge transformations. However, the additional conditions imposed on the potential must be shown to be attainable through residual transformations $A_a^R\to A_a^R +\nabla_a\chi$ that preserve the Lorenz condition. We now establish this explicitly.

We first analyze the implications of the Lorenz condition $\nabla^aA_a^R=0$, together with the self-duality condition (\ref{eq:selfdual}) and the  boundary condition (\ref{eq:BC}). For $m>0$, the three independent constraints arising from self-duality, together with the Lorenz condition, imply
\bea
a_{n1}^R(t)&=&\frac{\ii k(Nv-1)a_{+1}^R(t)-(N-v)\dot a_{+1}^R(t)}{2m\sqrt{1-v^2}}\, ,\label{positivemn}\\ 
\dot a_{-1}^R(t)&=&\frac{\ii k(1+Nv)}{N+v}a_{-1}^R(t)\, ,\\ 
\dot a_{\ell1}^R(t) &=&\frac{ 2(1+m)(1-v^2)^{3/2}a_{-1}^R(t) +(Nv-1)\left[\ii k(v^2-1)+\dot v\right]a_{\ell1}^R(t)}{(N-v)(v^2-1)}\, .\label{positiveml}
\eea
Substituting these relations into the boundary condition (\ref{eq:BC}) yields
\bea
a_{-1}^R(t)&=&0\, , \label{positivemBC}
\eea
reducing the number of independent equations to just two. Similarly, for $m<0$ we obtain 
\bea
\dot a_{+1}^R(t) &=&\frac{\ii k(Nv-1)}{N-v}a_{+1}^R(t)\, ,\\
a_{\ell1}^R(t)&=&\frac{-\ii k(1+Nv)a_{-1}^R(t)+(N+v)\dot a_{-1}^R(t)}{2m\sqrt{1-v^2}}\, ,\label{negativeml}\\
\dot a_{n1}^R(t)&=&-\frac{-2(m-1)(v^2-1)^2a_{+1}^R(t)+(1+Nv)\sqrt{1-v^2}\left[\ii k(v^2-1)+\dot v\right]a_{n1}^R(t)}{(N+v)(1-v^2)^{3/2}}\, . \label{negativemn}
\eea
In this case, the boundary condition (\ref{eq:BC}) reduces to
\bea
a_{+1}^R(t)&=&0\, , \label{negativemBC}
\eea
leaving again two independent equations. Finally, for $m=0$, the Lorenz and self-duality conditions give
\bea
\dot a_{+1}^R(t)&=&\frac{\ii k(Nv-1)}{N-v}a_{+1}^R(t)\, ,\\
\dot a_{-1}^R(t)&=&\frac{\ii k(1+Nv)}{N+v}a_{-1}^R(t)\, ,\\
\dot a_{\ell1}^R(t)&=&\frac{2(1-v^2)^{3/2}a_{-1}^R(t)+(Nv-1)\left[\ii k(v^2-1)+\dot v\right]a_{\ell1}^R(t)}{(N-v)(v^2-1)}\, ,\label{zeroml}\\
\dot a_{n1}^R(t)&=&\frac{2(1-v^2)^{3/2}a_{+1}^R(t)+(1+Nv)\left[\ii k(v^2-1)+\dot v\right]a_{n1}^R(t)}{(N+v)(v^2-1)}\, . \label{zeromn}
\eea
With these equations, the boundary condition (\ref{eq:BC}) now implies
\bea
a_{+1}^R(t)&=&a_{-1}^R(t) \, . \label{zeromBC}
\eea
Combining this relation with the first two evolution equations shows that, for the parameters considered here,  $a_{+1}^R(t)=a_{-1}^R(t)=0$. Thus, only the two longitudinal amplitudes remain.

We are now in a position to determine whether residual gauge transformations preserving the Lorenz condition can be used to impose $n^aA_a^R=\ell^aA_a^R=0$. For $m>0$, the derivatives of the residual gauge parameter satisfy 
\bea
n^a\nabla_a \chi&\propto& \rho^{m}\left[ (N+v)\,\dot\chi_1 -ik(1+Nv)\,\chi_1\right]\, , \\
\ell^a\nabla_a \chi&\propto&\rho^{m}\left[(N-v)\,\dot\chi_1 +ik(1-Nv)\,\chi_1\right]\, ,\\
\bar m^a\nabla_a \chi&\propto&\rho^{m-1} m \chi_1\, ,\\
 m^a\nabla_a \chi&=& 0 \, . \label{mcomponentpositivem}
\eea
The last equation shows that the boundary condition (\ref{positivemBC}) is preserved under any residual gauge transformation of this form. Choosing now $\chi_1(t)=-\frac{1}{\sqrt{2}m}a_{+1}(t)$, and using (\ref{positivemn}), one finds that the transformed component $a_{n1}^R(t)=\ell^aA_a^R$ vanishes identically. Moreover, $a_{+1}^R(t)$ satisfies the same second-order differential equation (\ref{eq:Mperp}) as $\chi_1(t)$, namely Eq.~(\ref{chievolution}) with $q=0$. Therefore, this  transformation preserves the Lorenz condition $\nabla_a A^{R,a}=0$.

We can then exploit the remaining residual gauge freedom to eliminate $a_{\ell1}^R(t)=n^aA_a^R$ while maintaining the condition $a_{n1}^R(t)=0$. To this end, we require that the second transformation satisfies $\ell^a\nabla_a\chi=0$, so that the longitudinal component already eliminated remains unchanged. This determines $\dot\chi_1(t)$ in terms of $\chi_1(t)$ for this second transformation. Substituting this relation into the transformation law for the remaining longitudinal component and requiring it to vanish yields
\bea
\chi_1(t)&=&-\frac{\ii(v-N)\left[-\ii k(1+Nv)a_{+1}^R(t)+2m\sqrt{1-v^2}\,a_{\ell1}^R(t)+(N+v)\dot a_{+1}^R(t)\right]}{2kmN\sqrt{2-2v^2}\sqrt{1-v^2}}\, , \label{secondgaugepositivem}
\eea
for $k\neq 0$. Using Eqs.~(\ref{positivemn})-(\ref{positiveml}) together with the boundary condition (\ref{positivemBC}), one verifies that this gauge parameter (\ref{secondgaugepositivem}) satisfies Eq.~(\ref{chievolution}). Consequently, the second transformation preserves the Lorenz condition and yields a potential with $a_{n1}^R(t)=a_{\ell1}^R(t)=0$.

Similarly, for $m<0$, we have
\bea
n^a\nabla_a \chi&\propto& \rho^{-m}\left[ (N+v)\,\dot\chi_1 -ik(1+Nv)\,\chi_1\right]\, , \\
\ell^a\nabla_a \chi&\propto&\rho^{-m}\left[(N-v)\,\dot\chi_1 +ik(1-Nv)\,\chi_1\right]\, ,\\
 \bar m^a\nabla_a \chi&=& 0 \, ,\\ 
  m^a\nabla_a \chi&\propto&\rho^{-m-1} m \chi_1\, .
\eea
The third equation confirms that the boundary condition (\ref{negativemBC}) is preserved.  We first choose $\chi_1(t)=\frac{1}{\sqrt{2}m}a_{-1}(t)$. By virtue of Eq.~(\ref{negativeml}), this transformation eliminates the component $a_{\ell1}^R(t)=n^aA_a^R$ and, since $a_{-1}^R(t)$ satisfies Eq.~(\ref{chievolution}) with $q=0$, the Lorenz condition is preserved. We next eliminate the remaining component $a_{n1}^R(t)=\ell^aA_a^R$ by means of a second residual gauge transformation. Requiring that the previously imposed condition $a_{\ell1}^R(t)=0$ remain unchanged
amounts to imposing $n^a\nabla_a\chi=0$. This determines $\dot\chi_1(t)$ in terms of $\chi_1(t)$ for the second gauge parameter. Substituting the resulting
relation into the transformation law for $a_{n1}^R(t)$, and requiring this component to vanish, gives
\bea
\chi_1(t)&=&-\frac{\ii(N+v)\left[\ii k(Nv-1)a_{-1}^R(t)+2m\sqrt{1-v^2}\,a_{n1}^R(t)-(N-v)\dot a_{-1}^R(t)\right]}{2kmN\sqrt{2-2v^2}\sqrt{1-v^2}}\, . \label{secondgaugenegativem}
\eea
Using Eqs.~(\ref{negativeml})-(\ref{negativemn}) together with the boundary condition (\ref{negativemBC}), one verifies that this gauge parameter also satisfies Eq.~(\ref{chievolution}). Thus, the second transformation preserves the Lorenz condition and manages to yield $a_{n1}^R(t)=a_{\ell1}^R(t)=0$.

Finally, for $m=0$, the residual gauge transformations satisfy
\bea
n^a\nabla_a \chi&\propto& \left[ (N+v)\,\dot\chi_1 -ik(1+Nv)\,\chi_1\right]\, , \\
\ell^a\nabla_a \chi&\propto&\left[(N-v)\,\dot\chi_1 +ik(1-Nv)\,\chi_1\right]\, ,\\
 \bar m^a\nabla_a \chi&=& 0 \, ,\\ 
  m^a\nabla_a \chi&=&0\, .
\eea
The last two equations ensure that the boundary condition (\ref{zeromBC}) is unchanged.  In this sector, the boundary condition has already eliminated both transverse amplitudes, so that only $a_{\ell1}^R(t)$ and $a_{n1}^R(t)$ remain. Using Eq.~(\ref{chievolution}) with $q=0$, one verifies that $n^a\nabla_a\chi$ satisfies the same evolution equation as $a_{\ell1}^R(t)$ in Eq.~(\ref{zeroml}), while $\ell^a\nabla_a\chi$ satisfies the same evolution equation as $a_{n1}^R(t)$ in Eq.~(\ref{zeromn}). Consequently, the longitudinal components can be eliminated
by a residual gauge transformation $(n^a\nabla_a \chi,\ell^a\nabla_a \chi)\propto (a_{\ell 1}^R, a_{n1}^R)$ verifying the Lorenz condition (\ref{chievolution}), yielding $A_a^R=0$.

As a final remark, the gauge choices adopted above for $q>0$ and $q=0$ can both be recovered from a single set of gauge conditions, formulated without reference to any particular mode decomposition:
\bea
\nabla^a A_a^R=0, \qquad
\ell^a A_a^R=0, \qquad
\left.n^a A_a^R\right|_{\partial M}=0.   \label{eq:unified_gauge}
\eea
To see this, recall that, in terms of the mode decomposition (\ref{eq:ansatz0}), the condition $\ell^a A_a^R=0$ implies $a_{n1}^R=0$. When $q=0$ the radial profile (\ref{eq:radial2}) together with $\left.n^a A_a^R\right|_{\partial M}=0$,  implies $a_{\ell1}^R(t)=0$ for all $m\in\mathbb Z$, or equivalently, $n^a A_a^R=0$ throughout $M$.  On the other hand, when $q>0$ the self-duality condition (\ref{eq:SD3}) yields 
\bea
 (N-v)\dot{a}_{+1}^R +ik(Nv-1)a_{+1}^R=0.    \label{eq:gauge_first_order}
\eea
Differentiating this equation with respect to time and substituting the expressions for $\dot{a}_{+1}^R$ and $\ddot{a}_{+1}^R$ from (\ref{eq:gauge_first_order}) and (\ref{eq:Mperp}), respectively, into the resulting equation, we obtain
\bea
q^2\frac{v^2-1}{N^2-v^2}a_{+1}^R=0.
\eea
Since $|v|<1$ and $N\geq 1$, it follows that $q^2 a_{+1}^R=0$. Thus, for $q>0$, we recover  $a_{+1}^R=0$, or equivalently,   $\bar{m}^a A_a^R=0$.

%%%%%%%%%%%%%%%%%%%%%%%%%%%%
{\bf \em Acknowledgments.} 
%%%%%%%%%%%%%%%%%%%%%%%%%%%%
We thank Ivan Agullo, Alessandro Fabbri, Juan Margalef, Fabio Mele and Sergi Nadal for  useful discussions and feedback. 
We acknowledge support through {\it Plan GenT2 (DEGENT)} grant No CIDEXG/2026/54, funded by Generalitat Valenciana (Spain), as well as through {\it Atracci\'on de Talento Cesar Nombela} grant No 2023-T1/TEC-29023, funded by Comunidad de Madrid (Spain). 
DK also received support through the WOST (WithOut SpaceTime) project \cite{WOST}, led by the Center for
Spacetime and the Quantum (CSTQ), and supported by Grant ID 63683 from the John Templeton Foundation
(JTF). The opinions expressed in this publication are those of the authors and do not necessarily reflect the views
of the Center for Spacetime and the Quantum.
This work has also received   financial support  via the Spanish Grant  PID2023-149560NB-C21, funded by MCIU/AEI/10.13039/501100011033/FEDER, UE, as well as through the Severo Ochoa Excellence Grant CEX2023-001292-S.
We acknowledge the use of the xAct package for Mathematica in performing symbolic tensor calculations.

\appendix

\bibliography{references}

\end{document}